%% file: main.tex
\ifdefined\newcounteralias
  \makeatletter
  \AddToHook{package/thm-autoref/after}{%
    \def\thmt@autorefsetup{%
      \expandafter\let\csname\thmt@envname autorefname\endcsname\thmt@thmname}}
  \makeatother
\fi
\documentclass[a4paper,USenglish,thm-restate]{lipics-v2021}
\input{preamble}

\title{Subquadratic Vertex Kernels and Lower~Bounds for Feedback~Vertex~Set}
\titlerunning{Subquadratic Vertex Kernels and Lower Bounds for Feedback Vertex Set}
\author{Shivesh K. Roy}
  {Chennai Mathematical Institute, India \and \url{https://sites.google.com/view/shiveshroy}}
  {skroy@cmi.ac.in}
  {https://orcid.org/0000-0003-0896-3437}
  {}
\authorrunning{S. K. Roy}
\Copyright{Shivesh K. Roy}
\AtBeginDocument{\hypersetup{
  pdftitle={Subquadratic Vertex Kernels and Lower Bounds for Feedback Vertex Set},
  pdfauthor={Shivesh K. Roy},
  pdfsubject={Deterministic kernels and lower bounds for undirected Feedback Vertex Set},
  bookmarksopen=false,bookmarksdepth=2}}

\begin{document}
\nolinenumbers
\raggedbottom
\maketitle
\makeatletter\let\@oddfoot\@empty\makeatother

\input{sections/00-abstract}

\input{sections/01-introduction}

\input{sections/02-preliminaries}

\input{sections/03-edge-and-path-rule}

\input{sections/04-expressing-choices}

\input{sections/05-preparing-the-graph}

\input{sections/06-checking-the-labels}

\input{sections/07-linear-vertex-lower-bound}

\input{sections/08-conclusion}

\input{sections/history-and-ai-tools}

\Needspace{10\baselineskip}
\phantomsection
\addcontentsline{toc}{section}{References}
\bibliographystyle{plainurl}
\begingroup
\raggedright
\IfFileExists{FVS_Kernel.bib}
  {\bibliography{FVS_Kernel}}
  {\bibliography{FVS_Simplified_Vertex_Kernel}}
\endgroup

\clearpage
\appendix
\renewcommand{\thetheorem}{\thesection.\arabic{theorem}}
\providecommand{\theHtheorem}{}
\renewcommand{\theHtheorem}{appendix.\thesection.\arabic{theorem}}
\renewcommand{\thelemma}{\thetheorem}
\renewcommand{\theHlemma}{\theHtheorem}
\setcounter{theorem}{0}

\input{appendices/A-subgraph-kernels}

\input{appendices/B-region-replacements}

\input{appendices/C-simultaneous-bounds}

\end{document}

%% file: preamble.tex
\hideLIPIcs
\usepackage{microtype}
\usepackage{mathtools}
\usepackage{needspace}
\usepackage{booktabs}
\usepackage{tikz}
\usetikzlibrary{arrows.meta,calc,positioning}
\usepackage{xurl}

\newcommand{\FVS}{\textnormal{\textsc{Feedback Vertex Set}}}
\newcommand{\YES}{\textnormal{\texttt{YES}}}
\newcommand{\NO}{\textnormal{\texttt{NO}}}
\newcommand{\softO}{\widetilde O}
\newcommand{\stephead}[1]{\par\smallskip\noindent\textbf{#1}\enspace\ignorespaces}

\newcommand{\defproblemx}[6]{%
  \par\medskip\noindent
  \begingroup
  \setlength{\fboxsep}{5pt}%
  \renewcommand{\arraystretch}{1.13}%
  \fbox{\begin{minipage}{\dimexpr\linewidth-2\fboxsep-2\fboxrule\relax}
    \begin{tabularx}{\linewidth}{@{}>{\bfseries}l@{\hspace{1.15em}}>{\raggedright\arraybackslash}X@{}}
      \multicolumn{2}{@{}l@{}}{\makebox[\linewidth][l]{\textsc{#1}\hfill#3}}\\[2pt]
      #5 & #2\\
      #6 & #4
    \end{tabularx}
  \end{minipage}}%
  \endgroup\par\medskip}

\NewDocumentCommand{\defmyproblem}{O{Input} O{Task} m m m m}{%
  \defproblemx{#3}{#4}{\textbf{Parameter} #5}{#6}{#1}{#2}}

\definecolor{coreline}{HTML}{264E70}
\definecolor{corefill}{HTML}{E1EEF6}
\definecolor{treeline}{HTML}{865E28}
\definecolor{treefill}{HTML}{FFF2D5}
\definecolor{edgeink}{HTML}{233F52}
\definecolor{cutink}{HTML}{A32D20}
\definecolor{cutfill}{HTML}{FBE5DE}
\tikzset{
  vertex/.style={circle,inner sep=0pt,minimum size=15pt,line width=.65pt,
                 font=\small,text=black},
  core/.style={vertex,draw=coreline,fill=corefill},
  private/.style={vertex,draw=treeline,fill=treefill},
  erased/.style={vertex,draw=cutink,fill=cutfill},
  edge line/.style={draw=edgeink,line width=.75pt},
  missing/.style={edge line,dash pattern=on 2.6pt off 2pt},
  parent edge/.style={edge line,-{Stealth[length=4.7pt,width=4.4pt]}},
  edge label/.style={font=\small,inner sep=1.6pt,fill=white},
  panel title/.style={font=\sffamily\small\bfseries,text=coreline},
  cross out/.style={draw=cutink,line width=1.05pt,line cap=round}
}

%% file: sections/00-abstract.tex
\begin{abstract}
In \FVS, the input is an undirected graph~$G$ and a nonnegative
integer~$k$, and the task is to decide whether deleting at most~$k$
vertices can make~$G$ a forest. Thomass\'e [TALG, 2010] showed that
\FVS\ admits a kernel with $O(k^2)$ vertices. Since then, it has
frequently been asked whether this bound can be improved to
$O(k^{2-\varepsilon})$ vertices for some constant $\varepsilon>0$.
We answer this question affirmatively by giving two deterministic
polynomial kernels with $\softO(k^{5/3})$ vertices. Both kernels
return a simple graph~$G'$ and a parameter~$k'\le |V(G')|$ that
may exceed~$k$.

Our first kernel has $\softO(k^{7/3})$ edges. Koana and Kumabe
[Hexagon, 2026] independently obtained a deterministic kernel with
$O_\varepsilon(k^{5/3+\varepsilon})$ vertices and $O_\varepsilon(k^2)$
edges for every fixed $\varepsilon>0$. Our second kernel, which
builds on their work, has $O(k^2)$ edges and can be encoded in
$O(k^2\log k)$ bits. 
We prove a matching lower bound. Unless
$\mathsf{NP}\subseteq\mathsf{coNP}/\mathrm{poly}$,
\FVS\ admits no deterministic compression into $o(k^2\log k)$ bits.
Thus, no deterministic kernel has $o(k\sqrt{\log k})$ vertices
or $o(k^2)$ edges. In particular, this rules out a deterministic
\emph{linear-vertex kernel}, irrespective of how much the
output parameter~$k'$ is allowed to increase. 
Under the same assumption, no deterministic subgraph kernel has
$o(k^2)$ vertices, even on sparse bipartite graphs in which every
edge lies on a four-cycle.

We also establish unconditional lower bounds for region replacement,
where the change in the feedback vertex number must be independent
of the rest of the graph. For some regions of feedback vertex
number~$r$, every replacement requires $\Omega(r^2)$ vertices even
if the budget may increase by up to~$r/50$. 
\end{abstract}

%% file: sections/01-introduction.tex
\section{Introduction}\label{sec:intro}

\FVS\ is a fundamental problem in graph algorithms~\cite{festapr}.
It appears among the 21 $\mathsf{NP}$-complete problems identified in Karp's seminal
paper~\cite{karp}. The problem arises in deadlock recovery in
operating systems and database systems~\cite{chenllor}. A set
$X\subseteq V(G)$ is a \emph{feedback vertex set} of an undirected
graph~$G$ if $G-X$ is a forest. Equivalently, $X$ contains at
least one vertex of every cycle of~$G$. Feedback vertex sets
have applications in constraint satisfaction and Bayesian
inference~\cite{bgnr,beckergeiger}. We consider the following
parameterization of \FVS\ by the solution size.

\defmyproblem[Input:][Question:]{Feedback Vertex Set}
  {An undirected graph~$G$ and a nonnegative integer~$k$.}
  {$k$}
  {Is there a set $X\subseteq V(G)$ of size at most~$k$ such that
   $G-X$ is a forest?}

The parameterized complexity of \FVS~\cite{chenfllv,guo,lin}
has received considerable attention.
For every fixed $k$, \FVS\ can be solved in linear time on simple
graphs~\cite{bodcycles,downeyfellows}. Both iterative
compression~\cite{dehne,guo} and branching on a vertex
of maximum degree~\cite{cao,iwatakobayashi} give algorithms with
running time $2^{O(k)}|V(G)|^{O(1)}$.

Given an instance $(G,k)$ of \FVS, we would like to compute an
equivalent instance $(G',k')$ in polynomial time. In particular,
we are interested in bounding the number of vertices of~$G'$
in terms of~$k$. 
Two instances are \emph{equivalent} if both are \YES-instances or
both are \NO-instances. A \emph{polynomial kernel} for \FVS\ is a
polynomial-time algorithm that, given $(G,k)$, returns an equivalent
instance $(G',k')$ of \FVS\ whose encoding length and parameter are
bounded by a polynomial in~$k$.

Burrage et al.~\cite{burrage} gave the first polynomial kernel for
\FVS, with $O(k^{11})$ vertices. Subsequently,
Bodlaender~\cite{bodcubic} improved the bound to $O(k^3)$ vertices
(see also Bodlaender and van Dijk~\cite{bodvandijk}).
Thomass\'e~\cite{thomasse} used an expansion lemma to obtain
a kernel with at most $4k^2$ vertices. Dell and van Melkebeek~\cite[Section~5.2]{dellmelkebeek}
observed that the number of edges can also be bounded by $8k^2$.
Iwata~\cite{iwata} obtained a kernel with at most $2k^2+k$ vertices
and $4k^2$ edges, with $k'\le k$. 
It has frequently been asked whether we can improve the quadratic
vertex bound for \FVS\ to $O(k^{2-\varepsilon})$ for some constant
$\varepsilon>0$.

\subsection*{Our results}\label{sec:results}

We answer this question affirmatively when $k'$ is allowed to
exceed~$k$. We first prove the following result in
Sections~\ref{sec:labels}--\ref{sec:checking}. Here, $\softO$
suppresses powers of $\log k$.

\begin{restatable}{theorem}{FVSVertexKernel}\label{thm:first-kernel}
Given an instance $(G,k)$ of \FVS, we can compute in deterministic
polynomial time an equivalent instance $(G',k')$ with $G'$ simple and
\[
  |V(G')|=\softO(k^{5/3}),\qquad |E(G')|=\softO(k^{7/3}),
  \qquad 0\le k'\le |V(G')|.
\]
The parameter $k'$ may exceed~$k$. Given the input instance $(G,k)$
and any feedback vertex set of $G'$ of size at most~$k'$, we can
recover a feedback vertex set of $G$ of size at most~$k$ in
polynomial time.
\end{restatable}

Independently, Koana and Kumabe~\cite[Theorem~1]{koanakumabe}
obtained a deterministic kernel with
$O_\varepsilon(k^{5/3+\varepsilon})$ vertices and
$O_\varepsilon(k^2)$ edges for every fixed $\varepsilon>0$.
Their kernel also allows $k'>k$. Theorem~\ref{thm:first-kernel}
gives a smaller vertex bound, whereas their kernel retains a
quadratic edge bound. 
This motivated us to consider whether we could obtain both bounds
simultaneously. Using ideas of Koana and
Kumabe~\cite[Sections~3--5]{koanakumabe}, we prove the following
result in Appendix~\ref{app:simultaneous}.

\begin{restatable}{theorem}{FVSSimultaneousKernel}\label{thm:simultaneous}
Given an instance $(G,k)$ of \FVS, we can compute in deterministic
polynomial time an equivalent instance $(G',k')$ with $G'$ simple and
\[
  |V(G')|=\softO(k^{5/3}),\qquad |E(G')|=O(k^2),
  \qquad 0\le k'\le |V(G')|.
\]
The parameter $k'$ may exceed~$k$. Given the input instance $(G,k)$
and any feedback vertex set of $G'$ of size at most~$k'$, we can
recover a feedback vertex set of $G$ of size at most~$k$ in
polynomial time.
\end{restatable}

\stephead{Bounds on the size of a compression.}
A \emph{compression} may return an instance of any fixed decision
problem with the same answer. Since the graph $G'$ in
Theorem~\ref{thm:simultaneous} has $\softO(k^{5/3})$ vertices,
we can specify each endpoint of an edge using $O(\log k)$ bits.
As $G'$ has $O(k^2)$ edges and $k'\le |V(G')|$, we obtain the
following corollary.

\begin{restatable}{corollary}{FVSBitUpperBound}\label{cor:bit-upper}
\FVS\ admits a deterministic $O(k^2\log k)$-bit compression.
\end{restatable}

The same bound follows from Iwata's kernel~\cite{iwata}.
Dell and van Melkebeek~\cite[Section~5.2]{dellmelkebeek} ruled out
deterministic compressions into $O(k^{2-\varepsilon})$ bits for
any fixed $\varepsilon>0$, unless
$\mathsf{NP}\subseteq\mathsf{coNP}/\mathrm{poly}$.
For $n=|V(G)|$, Jansen~\cite[Theorem~3]{jansencross} ruled out
$O(n^{2-\varepsilon})$ bits under the same assumption.
These results leave open whether $O(k^2)$ bits suffice. We show
that the factor of $\log k$ in Corollary~\ref{cor:bit-upper} is
necessary unless $\mathsf{NP}\subseteq\mathsf{coNP}/\mathrm{poly}$.

\begin{restatable}{theorem}{FVSBitLowerBound}\label{thm:bit-compression}
Unless $\mathsf{NP}\subseteq\mathsf{coNP}/\mathrm{poly}$, \FVS\
admits no deterministic compression into $o(k^2\log k)$ bits.
This holds even on simple bipartite graphs with $O(k^2)$ vertices,
$O(k^2)$ edges and maximum degree $O(k)$.
\end{restatable}

\stephead{Lower bounds on the number of vertices and edges.}
After obtaining the kernel in Theorem~\ref{thm:first-kernel},
we next considered whether \FVS\ admits a deterministic kernel
with $O(k)$ vertices. Suppose that such a kernel returns an
instance $(G',k')$. We may retain one copy of each loop and at
most two copies of every other edge. Thus, a constant number of
bits per entry of the adjacency matrix of~$G'$ suffices. Since
we can cap $k'$ at $|V(G')|$, we can encode the entire instance
using $O(k^2)$ bits. By Theorem~\ref{thm:bit-compression}, this
would imply $\mathsf{NP}\subseteq\mathsf{coNP}/\mathrm{poly}$.
More generally, we obtain the following corollary.

\begin{restatable}{corollary}{FVSKernelSizes}\label{cor:kernel-sizes}
Unless $\mathsf{NP}\subseteq\mathsf{coNP}/\mathrm{poly}$, no
deterministic kernel for \FVS\ can guarantee any one of the following
bounds on its output $(G',k')$ for input $(G,k)$.
\begin{enumerate}
\item $|V(G')|=o(k\sqrt{\log k})$, with no restriction on $|E(G')|$.
\item $|V(G')|\le k^{1+o(1)}$ and $|E(G')|=O(k^2)$.
\item $|E(G')|=o(k^2)$, with no restriction on $|V(G')|$.
\end{enumerate}
In particular, this rules out a deterministic kernel with a linear
number of vertices even when $k'$ may exceed~$k$.
\end{restatable}

Thus, under the same assumption, the edge bound in
Theorem~\ref{thm:simultaneous} is tight. If we insist on $O(k^2)$
edges, even $O(k\log^c k)$ vertices are ruled out for every fixed
$c\ge 0$. We prove Theorem~\ref{thm:bit-compression} and derive
Corollary~\ref{cor:kernel-sizes} in Section~\ref{sec:bit-compression}.

\subsection*{Lower bounds for restricted reductions}\label{sec:restricted-results}

\stephead{Subgraph kernels.}
Both our kernels introduce new vertices and edges. We therefore
consider whether we can obtain a subquadratic vertex kernel for
\FVS\ by deleting vertices and edges alone.
A \emph{subgraph kernel} must return a subgraph of the input graph,
up to renaming vertices. We allow the algorithm to change the
budget or to return the answer directly.

For a simple graph $H$, let
$D(H)$ be obtained by replacing each edge $uv$ by two paths of length
two from $u$ to $v$ with fresh internal vertices. The resulting graph
is bipartite and every edge lies on a four-cycle. We prove the
following result in Appendix~\ref{app:subgraph}.

\begin{restatable}{theorem}{FVSSubgraphBound}\label{thm:subgraph}
Unless $\mathsf{NP}\subseteq\mathsf{coNP}/\mathrm{poly}$, no
deterministic subgraph kernel for \FVS\ guarantees at most $k^2/20$
vertices for all sufficiently large $k$, even on inputs of the form
$(D(H),k)$. In particular, there is no such kernel with $o(k^2)$ vertices.
\end{restatable}

\stephead{Replacing a region.}
Given a region~$G$ of a graph, we would like to replace it by a
smaller graph~$J$ without knowing what is attached to~$G$.
Let $B$ be the set of vertices of~$G$ at which the rest of the
graph is attached. We call $B$ the \emph{boundary} of~$G$.
We allow new vertices and edges, but require that the replacement
change the minimum size of a feedback vertex set by the same
integer $q$ for every attachment. Thus, a budget $\ell$ becomes
$\ell+q$.

In the next two theorems, $k=\tau(G)$ denotes the minimum size of
a feedback vertex set of the region $G$ itself. We give the formal
definition of a replacement in Section~\ref{sec:region-model}.

\Needspace{11\baselineskip}
\begin{restatable}{theorem}{FVSRegionExtremes}\label{thm:region-bounds}
For every integer $k\ge 3$, the following statements hold.
\begin{enumerate}
\item There is a simple bipartite region $G$ with $\tau(G)=k$ and
$|B|=5k+1$ for which every replacement $J$ has more than
$\sqrt{k(k+1)\log k/2}$ vertices, with no restriction on $q$.
\item There is a simple bipartite region $G$ with $\tau(G)=k$ for
which every replacement $J$ with $q\le 0$ has $q=0$ and contains
a subdivision of $G$ respecting all boundary names. Moreover,
$|V(J)|\ge |V(G)|=|B|+\binom{k+1}{2}$, where $|B|=2k+1$ if $k$
is odd and $|B|=2k+2$ otherwise.
\end{enumerate}
\end{restatable}

Thus, without any restriction on $q$, we may need
$\Omega(k\sqrt{\log k})$ vertices. For the regions in part~2,
we cannot save even one vertex if $q\le 0$. This led us to
consider whether allowing the budget to increase by a small
fraction of~$k$ would suffice to obtain a replacement with
$o(k^2)$ vertices. The following theorem rules this out for
increases of at most~$k/50$.

\Needspace{12\baselineskip}
\begin{restatable}{theorem}{FVSRegionTradeoff}\label{thm:region-bounded}
There is a constant $c>0$ such that for every sufficiently large
$k$ there is a simple bipartite region $G$ with $\tau(G)=k$ and
$|B|=3k$ for which every replacement $J$ satisfies
\[
 \begin{aligned}
       q\le k/50 &\quad\Longrightarrow\quad |V(J)|> k^2/50,\\
       q\le k    &\quad\Longrightarrow\quad |V(J)|\ge c k^{29/28}.
 \end{aligned}
\]
More generally, fix $C>0$ and $0<\alpha<1$ with
$\alpha C(4+3C)<1/4$. For all sufficiently large $k$, every
replacement of the same region with $q\le Ck$ has more than
$k^{1+\alpha}$ vertices.
\end{restatable}

Theorems~\ref{thm:region-bounds} and~\ref{thm:region-bounded}
are unconditional and are proved in Appendix~\ref{app:regions}.
An ordinary kernel need not preserve the optimum under every
attachment. Whether \FVS\ admits a subquadratic vertex kernel
with $k'\le k$ remains open.

\subsection*{An overview of the first kernel}\label{sec:kernel-overview}

We now explain how we obtain the bound of $\softO(k^{5/3})$
vertices in Theorem~\ref{thm:first-kernel}.
Suppose that Iwata's kernel~\cite{iwata} returns an instance $(G,t)$
with $O(k^2)$ vertices and edges and $t\le k$. For an integer $b\ge1$,
we either certify that we have a \NO-instance or find a set $S$ of
$O(k^2/b+kb)$ vertices such that $G-S$ is a forest. We call an edge
joining a tree $T$ of $G-S$ to $S$ an \emph{attachment} of~$T$.
The total number of vertices, internal edges and attachments of
each tree is at most~$b$.

Let $X$ be a feedback vertex set of $G$ of size at most~$t$.
If $X$ avoids $T$, any two surviving attachments of $T$ remain
connected through $T$. If $X$ intersects $T$, the path between them may
be broken. Since the trees are vertex-disjoint, $X$ intersects at most
$t$ of them.

Discard trees without attachments. For each vertex of $S$, list
its attachments, one record per edge. With one attachment of each
tree, store a record for each internal edge of that tree. End a
block as soon as it has at least $b$ records, keeping each attachment
with its records. Each block has fewer than $2b$ records. Only the
last block in a list can have fewer than $b$, so there are
$O(k^2/b+|S|)$ blocks.

For each tree that $X$ intersects, we request the blocks containing
its attachments. Each such tree has at most $b$ attachments, so
$tb\le kb$ requests suffice. We use labels to check paths through
the other trees.

We do not know~$X$. A solution of $(G',k')$ matches blocks to
$\softO(kb)$ slots, one block per slot (Section~\ref{sec:reading}).
One bit per block tells us whether it is read. The matching may
read extra blocks. We count all slots, even unused ones, in
Section~\ref{sec:size}.

Up to logarithmic factors, the two contributions to the vertex
bound are
\[
 \underbrace{k^2/b+kb}_{\text{vertices of }S\text{ and blocks}}
 \qquad\text{and}\qquad
 \underbrace{kb\cdot b}_{\text{space for all slots}}.
\]
Balancing $k^2/b$ and $kb^2$ gives $b^3=k$. For
$b=\lceil k^{1/3}\rceil$, we obtain $\softO(k^{5/3})$ vertices.

Each attachment pairs with fewer than $b$ others in its tree.
For each of the $O(k^2b)$ ordered pairs, we add $O(\log^2 k)$ edges
between existing vertices. Together with $\softO(k^2)$ other edges,
this gives $\softO(k^{7/3})$ edges.

\subsection*{Related work}\label{sec:related}

On planar graphs, \FVS\ admits a linear-vertex kernel. Bodlaender
and Penninkx~\cite{bodpenninkx} obtained a kernel with at most $112k$
vertices. Abu-Khzam and Bou Khuzam~\cite{abubou} improved this
bound to $97k$ and Xiao~\cite{xiao} to $29k$. Using a region
decomposition, Bonamy and Kowalik~\cite{bonamykowalik} obtained
a kernel with at most $13k$ vertices. 
Let $Z$ be a given set such that each component of $G-Z$ has at
most one cycle. Majumdar~\cite{majumdar} gave a polynomial kernel
for \FVS\ parameterized by $|Z|$. This parameter can be much smaller
than the optimum. For a disjoint union of $r$ cycles we can take
$Z=\emptyset$, although we must delete at least $r$ vertices.
More generally, let $\mathcal G$ be a minor-closed graph class
and let $Z$ be a given set of vertices such that $G-Z\in\mathcal G$.
Under the assumption that
$\mathsf{NP}\nsubseteq\mathsf{coNP}/\mathrm{poly}$, Dekker and
Jansen~\cite{dekkerjansen} characterized the classes $\mathcal G$
for which \FVS\ admits a polynomial kernel parameterized by $|Z|$.

%% file: sections/02-preliminaries.tex
\section{Preliminaries}\label{sec:preliminaries}

In this section, we introduce the notation used throughout the paper
and recall a few basic facts. For terminology on graph theory and
parameterized algorithms, we refer the reader to Diestel~\cite{diestel}
and Cygan et al.~\cite{cyganetal}, respectively. For an introduction
to kernelization, we refer the reader to Fomin et al.~\cite{kernelbook}.

All graphs considered in this paper are finite and undirected. For a
graph $G$, we use $V(G)$ and $E(G)$ to denote its vertex set and edge
set, respectively. A \emph{subgraph} of $G$ is obtained by deleting
vertices or edges from $G$. For $S\subseteq V(G)$, the \emph{induced subgraph}
$G[S]$ has vertex set $S$ and contains precisely the edges of $G$
with both endpoints in $S$. We write $G-S$ for $G[V(G)\setminus S]$ and $G-v$
for $G-\{v\}$.

A simple graph has no loops or parallel edges. We also work with
multigraphs. We give each edge occurrence a distinct name and count
parallel edges separately. We denote the degree of $v$ in
$G$ by $\deg_G(v)$, counting each loop at $v$ twice.
A loop forms a cycle of length one, and two distinct edges
joining the same two distinct vertices form a cycle of length two.
An edge is a \emph{bridge} if deleting it increases the number
of connected components. Equivalently, an edge is a bridge if and
only if it lies on no cycle.

A graph without a cycle is a \emph{forest}, and a connected forest
is a \emph{tree}. We denote by $\tau(G)$ the minimum size of a feedback
vertex set of $G$, also called the \emph{feedback vertex number} of
$G$. Thus $(G,k)$ is a \YES-instance of \FVS\ if $\tau(G)\le k$ and
a \NO-instance otherwise.

A set $S\subseteq V(G)$ is an \emph{independent set} if $G[S]$ has
no edges, and a \emph{clique} if every two distinct vertices of $S$
are adjacent. A \emph{vertex cover} of $G$ is a set containing at
least one endpoint of every edge of $G$. Thus $S$ is a vertex cover
of $G$ if and only if $V(G)\setminus S$ is an independent set.
A graph is \emph{bipartite} if its vertex set can be partitioned
into two independent sets. A \emph{matching} in a bipartite graph
is a set of edges no two of which share an endpoint. Thus matching a
set of vertices on one side to the other side amounts to choosing a
distinct neighbor for each of them.

\Needspace{8\baselineskip}
In both kernelizations, we contract trees to check whether a graph
is a forest. We first explain why these contractions preserve
acyclicity. Let $c(G)$ denote the number of connected components
of~$G$, including isolated vertices. A spanning forest of~$G$
consists of a spanning tree of each component. Since a tree on
$r$ vertices has $r-1$ edges, every spanning forest of $G$ has
$|V(G)|-c(G)$ edges. Hence the number of edges of $G$ outside a
spanning forest is
\[
       \rho(G)=|E(G)|-|V(G)|+c(G).
\]
In particular, $G$ is a forest if and only if $\rho(G)=0$. If we
choose one endpoint of every edge outside a spanning forest, deleting
the chosen vertices leaves a subgraph of the forest. Thus
$\tau(G)\le\rho(G)$.

To contract an edge with distinct endpoints, we identify its
endpoints and remove only that edge. Both $|V(G)|$ and $|E(G)|$
decrease by one, while $c(G)$ remains unchanged. Thus we can contract
the edges of a tree one at a time without changing $\rho(G)$. It is
important to retain parallel edges. For example, if a vertex outside
the tree has two edges to the tree, these edges form a cycle of
length two after the contraction. Subdividing a nonloop edge also
preserves $\rho(G)$, since replacing it by a path with $s$ new
internal vertices increases both $|V(G)|$ and $|E(G)|$ by $s$ and
leaves $c(G)$ unchanged.

Contracting an edge need not preserve $\tau(G)$. To see this,
consider two vertex-disjoint triangles joined by an edge.
We have to delete at least one vertex of each triangle, and
deleting one from each suffices. If we contract the joining edge,
the two triangles have a common vertex. Deleting this vertex
suffices. Thus the feedback vertex number decreases from two to
one, although $\rho$ remains two.

In both kernelizations, $k$ denotes the input budget. Unless we
decide the instance, the quadratic kernel of Iwata~\cite{iwata}
gives an equivalent instance with $O(k^2)$ vertices and edges and
a remaining budget $t\le k$. We use $k'$ for the budget of the final
instance $(G',k')$. Although $k'$ may exceed $k$, we bound the size
of the kernel in terms of $k$. Equivalence only requires that the two
instances have the same answer. We also show how to \emph{lift} a
solution. Given the input instance $(G,k)$ and any feedback vertex
set of $G'$ of size at most $k'$, we can recover a feedback vertex
set of $G$ of size at most $k$ in polynomial time.

A \emph{deterministic compression} for \FVS\ consists of a
deterministic polynomial-time algorithm and a fixed language $L$.
Given $(G,k)$, the algorithm returns a binary string $w$ such that
$w\in L$ if and only if $\tau(G)\le k$. Its \emph{bitsize} is at
most $f(k)$ if $|w|\le f(k)$ on every input. Encoding the output
$(G',k')$ of a deterministic kernelization gives a compression whose
target problem is \FVS\ itself.

We use $\log$ for the logarithm to base two and $\ln$ for the natural
logarithm. In our size bounds, $\softO$ suppresses powers of $\log k$.
A \emph{word} consists of $O(\log k)$ bits. For a statement
$P$, we write $[P]=1$ if $P$ is true and $[P]=0$ otherwise. In a
Boolean circuit, we evaluate the gates in an order in which each
gate receives only input bits or outputs of earlier gates. We use
gates of \emph{fan-in} at most two, that is, each gate receives at
most two bits. A \emph{literal} is a bit or its negation, and a
\emph{binary clause} is the disjunction of two literals. For example,
the clause
$\neg x\lor y$ forbids exactly the choice $x=1$ and $y=0$.

Finally, the lower bounds in Section~\ref{sec:bit-compression}
and Appendix~\ref{app:subgraph} assume that
$\mathsf{NP}\nsubseteq\mathsf{coNP}/\mathrm{poly}$.
A language belongs to $\mathsf{NP}$ if membership can be verified
in polynomial time using a certificate of polynomial length. The
class $\mathsf{coNP}$ consists of the complements of languages in
$\mathsf{NP}$.

A language $L$ belongs to $\mathsf{coNP}/\mathrm{poly}$ if we can
verify nonmembership in $L$ in polynomial time using a certificate
and an \emph{advice string}, both of polynomial length. The same
advice must work for all inputs of a given length. With this advice,
if $x\notin L$, some certificate is accepted. If $x\in L$, every
certificate is rejected. The certificate may depend on $x$. We do
not require an algorithm for finding the advice.

%% file: sections/03-edge-and-path-rule.tex
\section{One rule for an edge and a path}\label{sec:labels}

We begin the proof of Theorem~\ref{thm:first-kernel} by describing
how to certify that a graph is a forest. A standard way to do this
is to root each tree and give each vertex its distance from the root.
One can then check these distances locally at each vertex
(see, for example, Ostrovsky, Perry, and Rosenbaum~\cite{opr}).
Here we need to check the same path in two different ways,
depending on which of its edge records we have read.

Let $G$ be a loopless graph and let $S\subseteq V(G)$ be such that
$G-S$ is a forest. Given $X\subseteq V(G)$, we want to check whether
$J=G-X$ is a forest. Let $S_X=S\setminus X$ be the set of vertices
of $S$ that survive. Then $J-S_X$ is a subgraph of $G-S$ and hence
a forest. Call an edge of $J$ with exactly one endpoint in $S_X$ an
attachment. We show how to check for cycles for \emph{any} choice of
the attachments that we read.

Contract each tree of $J-S_X$ to a single vertex, keeping the names
of all remaining edges, including parallel edges. Call the resulting
graph $Q$. By Section~\ref{sec:preliminaries}, $J$ is a forest if and
only if $Q$ is a forest.

Give each edge of $Q$ length equal to the number of its endpoints
in~$S_X$. Thus an edge inside $S_X$ has length two and an attachment has
length one. Going from one vertex of $S_X$ to the next through a
contracted tree also has length two.

A label $L_v=(h_v,M_v)$ consists of a nonnegative integer $h_v$,
called the \emph{height}, and a \emph{mark} $M_v$. A mark is an edge
name or a null name. We also allow names of edges that have been
deleted. For a step from $v$ to $w$ of length $\ell$ starting with
edge $e$, require
\begin{equation}\label{eq:test}
         \boxed{\quad M_v=e\quad\text{or}\quad h_w=h_v+\ell.\quad}
\end{equation}
We use this rule in both directions for the following steps.
\begin{enumerate}
\item Test every edge inside $S_X$ and every read attachment separately.
\item For two distinct attachments at the same contracted vertex,
      if at least one is unread, test the step consisting of the two
      attachments. The two ends in $S_X$ may coincide. In each direction
      use the name of the first attachment in that direction.
\end{enumerate}
To give a label to a contracted vertex is to give the same label to
all vertices of the corresponding tree. Equivalently, we can require
equal labels at the ends of every edge of $J-S_X$.

\begin{lemma}\label{lem:forest}
For any choice of the read attachments, $J$ is a forest if and only
if there are labels satisfying the above tests. If $J$ is a forest,
one labeling with heights at most $2|S_X|$ works for every such choice.
\end{lemma}

\begin{figure}[!htbp]
\centering
\begin{tikzpicture}[x=2.43cm,y=1cm]
  \foreach \v/\i in {r/0,a/1,u/4}
    \node[core] (\v) at (\i,0) {$\v$};
  \foreach \v/\i in {x/2,y/3}
    \node[private] (\v) at (\i,0) {$\v$};
  \foreach \v/\w/\len in {a/r/2,x/a/1,y/x/0,u/y/1}
    \draw[parent edge] (\v) -- node[below=1pt,font=\small] {$\len$} (\w);
  \node[above=1pt of r,font=\small] {root};
  \foreach \v/\w/\name in {a/r/g,x/a/e,u/y/f}
    \node[font=\small,above=2pt] at ($(\v)!.5!(\w)$) {$\name$};
  \foreach \v/\lab in {r/{(0,0)},a/{(2,g)},x/{(3,e)},y/{(3,e)},u/{(4,f)}}
    \node[font=\small] at ($(\v)+(0,-.86)$) {$\lab$};
  \draw[draw=treeline,rounded corners=2pt]
    (1.71,-.60) rectangle (3.29,-1.11);
\end{tikzpicture}
\caption{The vertices $r,a,u$ belong to $S_X$. The arrows point toward
the root~$r$. The numbers below the edges give their lengths, with
zero for the edge contracted in $Q$. We use $0$ for the null name.
The vertices $x,y$ have the same label. From $a$ to $u$ we can
check two increases of one or a single increase of two.}
\label{fig:labels}
\end{figure}
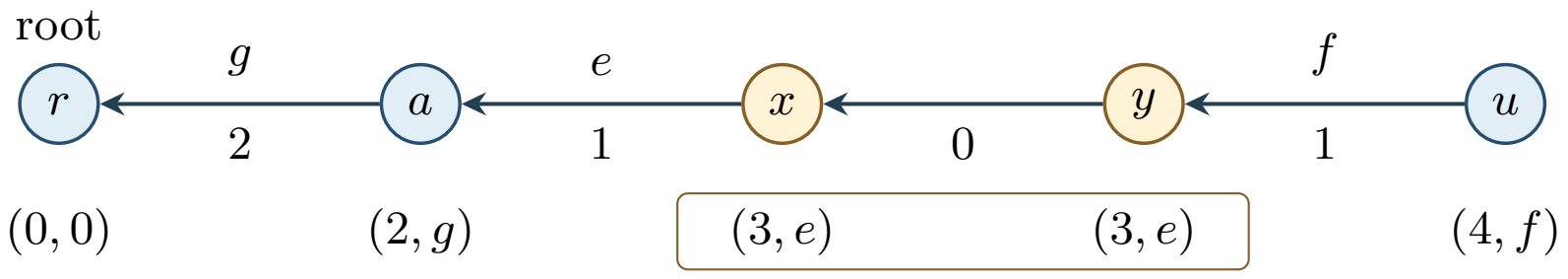

\begin{proof}
Suppose first that $J$ is a forest. Root each tree of $Q$ at any
vertex. Give a vertex its distance from the root using the above
lengths, and mark its parent edge. At a root use the null name.
Every vertex of $S_X$ contributes at most two to the length of any
root path, so all heights are at most $2|S_X|$.

Consider either direction of a step. If the first edge goes toward
the root, it is marked. Otherwise it goes to a child. If there is a
second edge, it is distinct from the first and hence also goes to
a child. Thus the height increases by the length of the step.
This proves~\eqref{eq:test} for every choice of the read attachments.
Figure~\ref{fig:labels} shows the labels before contraction.

Conversely, suppose the tests pass and $Q$ contains a cycle~$C$.
Since the contracted vertices are independent, $C$ meets~$S_X$.
Traverse $C$. At a contracted vertex, keep the two steps of length
one if both incident edges of $C$ are read. Otherwise skip this
vertex and use the single tested step of length two. Keep every
vertex of $S_X$ on~$C$.

Choose a remaining vertex of maximum height. The two directions
around $C$ start with distinct edges, even if the cycle consists of
two parallel edges. At most one of these edges is marked. In the
other direction, \eqref{eq:test} forces a strictly larger height at
the next remaining vertex, a contradiction. This argument also
applies when a step returns to its starting vertex. Hence $Q$, and
therefore $J$, is a forest.
\end{proof}

%% file: sections/04-expressing-choices.tex
\section{Expressing the choices as a graph}\label{sec:choices}

The algorithm of Theorem~\ref{thm:first-kernel} must construct the
output graph without knowing which vertices to delete or which
blocks to read. We show how a solution of the output instance
can specify these choices and certify that they pass the required
tests.

\subsection{Choices and forbidden pairs}\label{sec:pairs}

Suppose we are given $r$ nonempty groups with $D$ alternatives in
total. Some pairs of alternatives belonging to different groups are
forbidden. We want to choose exactly one alternative from each group
without choosing both members of any forbidden pair. We call such a
choice a \emph{legal choice}.

We now show how to encode a legal choice as a feedback vertex set.
For each alternative, we create two copies. We ensure that in each
group exactly one alternative has both its copies in the remaining
forest. To forbid a pair of alternatives, it suffices to add two edges.

\begin{lemma}\label{lem:pairs}
Given $r$ nonempty groups with $D$ alternatives in total and a list
of forbidden pairs, we can construct in polynomial time an equivalent
instance of \FVS\ on a simple graph with $2D+r$ vertices and budget
$2(D-r)$. From any solution within the budget we can recover a legal
choice in polynomial time.
\end{lemma}
\begin{proof}
For each alternative $a$, make two nonadjacent copies $a_0,a_1$.
We call these two copies a \emph{complete pair}.
Give each group one additional vertex, called its \emph{helper}.
Within a group join every two vertices except the two copies of
the same alternative.
For example, a group with two alternatives gives a four-cycle
and a fifth vertex adjacent to all four vertices of the cycle.

Fix an order of the groups. For each forbidden pair $a,b$, where
the group of $a$ comes first, add the edges $a_0b_0$ and $a_0b_1$.
Insert each edge only once.

Suppose first that we have a legal choice. In each group keep both
copies of the chosen alternative and the helper. These
three vertices induce a path. No edge between groups survives, since
no forbidden pair is chosen. We obtain a forest by deleting
$(2D+r)-3r=2(D-r)$ vertices.

Conversely, suppose that deleting at most $2(D-r)$ vertices leaves
a forest. We first show that exactly three vertices survive in
each group. For this purpose, regard the two copies of each
alternative as one part and the helper as a part by itself.
Three nonempty parts give a triangle, and two complete pairs give
a four-cycle. Thus at most three vertices survive in each group.
Since at least $3r$ vertices survive in total, exactly three survive
in every group.

Two of the three survivors must be the copies of one alternative.
Choose this alternative. The third survivor is adjacent to both
copies, even if it is a copy of another alternative. If both members
of a forbidden pair $a,b$ were chosen, let $w$ be the third survivor
in the group of $b$. Then $a_0,b_0,w,b_1,a_0$ would be a cycle.
Thus our choice is legal. Finding the surviving pair in each group
takes polynomial time.
\end{proof}

A bit has two alternatives. To check a Boolean operation on two bits,
make a group listing all correct triples of input and output values.
Forbid a triple together with each value of an underlying bit that
disagrees with the corresponding coordinate. This is the
\emph{hidden variable encoding} of a constraint
(see Samaras and Stergiou~\cite[Section~2.2.2]{samaras}).
In the same way, we can record a constant number of bits in a group
of tuples and require agreement with each of the underlying bits.
We can fix a bit by restricting its group to the desired value.
In particular, to require a Boolean condition to hold, fix its
output bit to one. An empty group gives a \NO-instance.

A group of $d$ alternatives has $2d+1$ vertices and
$\binom{2d+1}{2}-d=2d^2$ internal edges. Since our groups have
bounded size, a bit, a Boolean operation, or a tuple of a constant
number of bits costs $O(1)$ vertices and edges. \emph{A forbidden
pair between existing groups costs
at most two edges and no new vertices.}

\subsection{Sorting and scanning}\label{sec:sorting}

We will sort a list of $s$ entries, each consisting of a constant
number of words. Each entry carries an activity bit. We count all
positions, place the inactive entries last and ignore them in the
subsequent checks.

We can sort the entries, compare consecutive entries and count
designated entries using $\softO(s+1)$ bits and Boolean operations.
Indeed, comparing, adding or conditionally copying two words takes
$O(\log k)$ operations. All our lists have size polynomial in~$k$,
so the counters also fit in a word. For sorting, it suffices to
choose a permutation of the input entries and verify that consecutive
output entries are in order.

We use the network of Bene\v{s}~\cite{benes}. We recall the
routing argument (see also Ranade~\cite{ranade}). A switch either exchanges
two entries or leaves them in place. A single bit controls all fields
of both entries, including their activity bits. Use activity as the
first sorting key, with the active entries first. For $s\ge 2$, pad
the list to a power of two using inactive entries. Pair the inputs
and pair the outputs. Place a switch at each pair and put two networks
of half the size between the two layers. Each outside switch has one
connection to each smaller network. At size one we need no switch.

Every setting of the switches gives a permutation. Conversely, fix a
desired permutation. Form a bipartite multigraph with a vertex for
each input pair on one side and a vertex for each output pair on the
other. For every entry, join its input pair to its required output
pair. Every vertex has degree two. Thus every component is an even
cycle, possibly a pair of parallel edges. Color the edges of each
cycle alternately red and blue. Each color meets every input pair and
every output pair exactly once. Send the red entries through the
first smaller network and the blue entries through the second. Each
smaller network now has a permutation to realize, and induction proves
the claim. The network has $O(s\log s)$ switches for $s\ge 2$, giving
the required bound.

\subsection{Reading selected blocks}\label{sec:reading}

Let $W_1,\ldots,W_N$ be fixed blocks of $O(b)$ words each, padded to
the same length. Suppose first that we want to read just one block.
Reserve space for one block as the answer. Give each block one bit
and require exactly one of these bits to be one. For every $i$,
forbid setting the $i$th bit to one together with a wrong value of
any answer bit for $W_i$. Thus we can store the contents of the
table in the edges of the output graph.

\Needspace{5\baselineskip}
To read several blocks, we need several answer positions, which we
call \emph{slots}. We would like to give each block a short list of
slots so that any $q$ blocks can use distinct slots from their lists.
For example, give three blocks the lists $\{1,2\}$, $\{1\}$ and
$\{2\}$, respectively. We can read any two blocks together. Block~$1$
uses slot~$2$ when read with block~$2$ and slot~$1$ when read with
block~$3$.

By Hall's theorem~\cite{hall}, the required property is equivalent
to the following condition. For every $j\le q$, the lists of any
$j$ blocks together contain at least $j$ distinct slots. We need
both short lists and a small total number of slots.

\Needspace{9\baselineskip}
\begin{lemma}\label{lem:reading}
Let $1\le q\le N$, where $N$ and $b$ are polynomially bounded in~$k$.
We can express the choice and reading of blocks in $\softO(q)$ slots
with the following guarantees.
\begin{enumerate}
\item Every set of at most $q$ blocks can be chosen.
\item For every choice satisfying the tests, the active slots contain
exactly the chosen blocks, each once.
\end{enumerate}
The construction uses $\softO(N+qb)$ bits and Boolean operations and
$\softO(Nb)$ additional forbidden pairs.
\end{lemma}

\begin{proof}
We first construct a bipartite graph $B$ with the $N$ blocks on the
left, $\softO(q)$ slots on the right and $\softO(N)$ edges, such that
any set of at most $q$ blocks can be matched to distinct slots.
For this, we use the explicit construction of Bauwens and
Zimand~\cite[version~1, Section~3.3, Theorem~13]{bz}.

Let $P$ and $Q$ be the smallest powers of two at least $2N$ and $2q$,
respectively. Then $P<4N$, $Q<4q$ and $q<Q\le P$. Apply their
theorem with $P$ left vertices and matching parameter $Q$, and retain
the first $N$ left vertices. Presenting the requested vertices in
any order gives the desired matching. Indeed, $q\le Q-1$, so even
the guarantee for $Q-1$ requests in their construction suffices.
The left degree is polynomial in $\log P$ and the right side has
at most $Q\cdot\mathrm{poly}(\log P)$ vertices. This gives the stated
bounds. The construction is explicit, so we can list all neighbors
of the retained vertices in deterministic polynomial time.

Choose one bit for each edge of $B$. At each vertex, scan its
incident edge bits, starting with a flag set to zero. A zero leaves
the flag unchanged. On seeing a one, require that the flag is zero and
set it to one. Thus at most one incident edge is chosen at each vertex.
The chosen edges form a matching. The final flag is the \emph{read bit}
$z_i$ at a block~$i$ and the \emph{activity bit} at a slot.

Give each slot space for one block. For every edge $ij$ of $B$ and
every bit position, forbid choosing $ij$ together with the value of
the bit in slot $j$ that disagrees with $W_i$ at this position.

Consider a set of at most $q$ requested blocks. Choose the edges of
a matching of these blocks to distinct slots, and write the contents
of each matched block in its assigned slot. All tests pass.
Conversely, every active slot has exactly one matched block and the
forbidden pairs fix every bit of its contents. As each block is
matched at most once, the active slots contain precisely the chosen
blocks, each once.

Scanning each edge bit at both endpoints costs $\softO(N)$ bits and
operations in total. The slots cost $\softO(qb)$. Each edge of $B$
contributes $O(b\log k)$ forbidden pairs, giving $\softO(Nb)$ such
pairs in all.
\end{proof}

The bound $q$ guarantees that we can realize every request of size at
most~$q$. A matching may read more blocks. We will prove correctness
for every matching and count the space for all slots, including the
unused ones.

%% file: sections/05-preparing-the-graph.tex
\Needspace{8\baselineskip}
\section{Preparing the graph}\label{sec:prepare}

We are now ready to give the construction for
Theorem~\ref{thm:first-kernel}. We first recall its statement.

\FVSVertexKernel*

Let $(G,k)$ be the input. If
$k\ge |V(G)|$, delete all vertices. If $k\le 1$, try all sets of
size at most $k$. Whenever we decide the instance, return the empty
graph for \YES\ and a triangle for \NO, both with budget zero.
Retain a solution in the \YES\ case.

\Needspace{5\baselineskip}
Apply Iwata's quadratic kernel~\cite[Algorithm~1 and Lemma~5]{iwata}.
Unless it rejects, write $G$ for the resulting loopless graph and
$t\le k$ for the remaining budget. We have $|V(G)|\le 2k^2+k$ and
$m=|E(G)|\le 4k^2$. If $G$ is a forest, we have a \YES-instance.
If it has a cycle and $t=0$, we have a \NO-instance. Recall that
$b=\lceil k^{1/3}\rceil$. Thus $m=O(b^6)$ and $t\le k\le b^3$.

Number the vertices and edge occurrences from one in separate lists.
The edge names $1,\ldots,m$ remain fixed, even after we choose the
vertices to delete.

\stephead{Recovering a solution.}
We can repeat the deterministic construction on the original input
to recover the reduction steps and the vertex names. We undo the
reductions in reverse order. Add each forced
vertex to the solution. We can safely restore isolated vertices and
leaves. Undoing a degree-two suppression subdivides an edge or
restores a vertex of degree at most one in the surviving graph.
If both neighbors coincided, the resulting loop forced the deletion
of that neighbor. We can restore extra parallel edges since the two
retained copies force the deletion of an endpoint.

In the remaining reduction of Iwata~\cite[Lemma~3]{iwata}, double
edges join a vertex $s$ to a set $U$. If $s$ is deleted, no changed
edge survives. Otherwise every vertex of $U$ is deleted. Each edge
to be restored was a bridge in the graph just before the reduction
with $U$ removed. Further vertex deletions cannot put such an edge
on a cycle. Thus any solution within the remaining budget lifts to
a solution within the original budget.

\subsection{Finding the set \texorpdfstring{$S$}{S}}\label{sec:core}

Start with $S=\varnothing$. Moving a vertex to $S$ costs no deletion
budget. Give $v$ the fixed weight $1+\deg_G(v)$. We allow one
unit for the vertex and one for each incident edge occurrence.
We keep these weights even when neighbors move to~$S$.

\stephead{Making a forest.}
Put every vertex of degree greater than $b$ in~$S$. Let $H=G-S$ and
find a spanning forest $F$ of~$H$. If $|E(H)\setminus E(F)|>tb$,
return \NO. Indeed, deleting at most $t$ vertices removes at most
$tb$ edges of $H$. This would leave more than $|E(F)|$ edges,
whereas every forest in $H$ has at most $|E(F)|$ edges.

Otherwise, add to $S$ one endpoint of every edge of
$E(H)\setminus E(F)$. This adds at most $tb$ vertices. Every
remaining edge belongs to $F$, so $G-S$ is a forest.

\stephead{Making the trees small.}
We use the standard argument for splitting a weighted forest
(see Li and Nederlof~\cite[Lemma~3.1]{lin}). Our choice of weight
ensures that we also count the edges joining a tree to $S$.
Root each remaining tree and process its vertices from the leaves
up. At a vertex $v$, add its weight to the sums returned by its
children. If the sum exceeds $b$, put $v$ in $S$ and return zero.
Otherwise return the sum.

A vertex kept in the tree returns the weight of the part of its
subtree still connected to it. Indeed, every child moved to $S$
contributes zero and every remaining child contributes exactly the
weight of the part connected to it. Thus the vertex of a final
component nearest the root returned the weight of that component,
which is at most~$b$.

Every time we add a vertex to $S$ in this step, we set aside more
than $b$ units of weight. Returning zero ensures that none of these
units is counted again. Each high-degree vertex chosen at the start
also accounts for more than $b$ units, disjoint from all these sums.
The total weight is $n+2m$, where $n=|V(G)|$. Counting also
the at most $tb$ additional endpoints, we obtain for each tree
$T$ of $G-S$
\begin{equation}\label{eq:core}
 |S|\le (n+2m)/b+tb=O(b^5),\qquad
 w(T):=\sum_{v\in V(T)}(1+\deg_G(v))\le b.
\end{equation}

\Needspace{8\baselineskip}
\subsection{Storing the trees and their attachments}\label{sec:blocks}

Call the vertices outside $S$ \emph{private}. Number the trees of
$G-S$ starting at one and use tree number zero for the vertices of
$S$. Let $p_T$ be the number of attachments of a tree $T$. We call
$a\in S$ the \emph{owner} of an attachment $ax$ with $x\in V(T)$.
Each internal edge contributes twice to the degree sum of $T$ and
each attachment contributes once. By~\eqref{eq:core},
\begin{equation}\label{eq:weight}
        |V(T)|+2|E(T)|+p_T=w(T)\le b.
\end{equation}

Discard every tree $T$ with $p_T=0$. It is a whole component of
$G$ and contains no cycle. We may omit all its vertices from a
solution and put the tree back without paying for any deletion.
In the rest of the proof $G$ denotes the remaining graph. We keep
the original names and use $m$ as an upper bound on the edge names
and on the number of edges.

\stephead{One declaration for each vertex.}
A vertex may occur on several edges. We want just one occurrence
at which to decide whether to delete it and to pay for this deletion.
We call this occurrence the \emph{declaration} of the vertex.
All other occurrences are \emph{uses}. We keep a permanent declaration
for each vertex of~$S$.

For a tree $T$, choose the attachment $e_T=a_Tx_T$ with the smallest
edge name. Direct it from $a_T\in S$ to $x_T\in V(T)$. Root $T$ at
$x_T$ and direct its internal edges away from the root. Leave the
other attachments undirected. Now every private vertex has exactly
one entering edge. Declare the vertex at the head of this edge.
Even when $T$ has just one vertex, $e_T$ declares it. The directions
serve only to specify the declarations. The graph remains undirected.

\stephead{One record per edge.}
Test the edges of $G[S]$ directly. For every other edge make one
record giving its name, the names and tree numbers of its two
endpoints, and a bit telling us whether it is directed. In a directed
record the head comes second.

For each $T$, make one list consisting of $e_T$ and all internal
edges of~$T$. Give this list to $a_T$. Give each other attachment
as a one-record list to its own owner. Thus every list has length at
most $b$, since the list starting with $e_T$ has
$1+|E(T)|=|V(T)|$ records.

For each owner, append whole lists in a fixed order to a block
until its length reaches at least~$b$. Then start a new block if
needed. A block has at most $2b-1$ records. Pad it to $2b$ positions,
marking the unused positions. Each position takes $O(\log k)$ bits.
Two properties will be useful.
\begin{enumerate}
\item All attachments in one block have the same owner.
\item Reading the block of $e_T$ gives all declarations and all
      internal edges of $T$. Without this block we get none of them.
\end{enumerate}
Only the last block of an owner can have fewer than $b$ records.
Thus the number $N$ of blocks satisfies
\[
             N\le \frac{m-|E(G[S])|}{b}+|S|=O(b^5).
\]

\stephead{The blocks requested for a solution.}
Number the blocks from one and let $i(e)$ be the block of attachment
$e$. We say that $X$ \emph{intersects} $T$ if $X\cap V(T)\ne\varnothing$.
For each tree that $X$ intersects, request the blocks containing
its attachments. This
includes $i(e_T)$, so we can pay for every deletion in $T$ and
inspect the attachments separately if a path in $T$ is broken.
Let $D(X)$ be the union of the requested indices. Since a solution
$X$ of size at most $t$ intersects at most $t$ trees, \eqref{eq:weight} gives
\[
            |D(X)|\le\sum_{T:\,X\cap V(T)\ne\varnothing}p_T\le tb.
\]
A block may contain records of other trees. They require no further
requests since every tree avoided by $X$ remains intact.

Use Lemma~\ref{lem:reading} with $q=\min\{N,kb\}\le b^4$, so that
$|D(X)|\le q$. Use no slots if $N=0$. Let $R$ consist of the blocks
read by the matching. Thus $i\in R$ exactly when $z_i=1$. A record
is \emph{returned} if its slot is active and its position is not
padding. Every real record of a read block is returned exactly once,
irrespective of any deletions.

\begin{figure}[!htbp]
\centering
\begin{minipage}[c]{.51\linewidth}
\centering
\begin{tikzpicture}[x=1.40cm,y=1.20cm]
  \node[core] (a) at (0,0) {$a$};
  \node[private] (x) at (1,0) {$x$};
  \node[private] (y) at (2,0) {$y$};
  \node[private] (z) at (3,0) {$z$};
  \node[core] (u) at (4,0) {$u$};
  \node[core] (c) at (2,1) {$c$};
  \draw[edge line] (a)--node[above,edge label] {$e$} (x);
  \draw[parent edge] (y)--(x);
  \draw[parent edge] (y)--(z);
  \draw[edge line] (z)--node[above,edge label] {$f$} (u);
  \draw[parent edge] (c)--node[right,edge label] {$g$} (y);
\end{tikzpicture}
\end{minipage}\hfill
\begin{minipage}[c]{.46\linewidth}
\centering\small
\begin{tabular}{@{}ll@{}}
 \toprule
 \textbf{Block} & \textbf{Records for $T$}\\
 \midrule
 $i(e)$ & $ax$\\
 $i(g)$ & $c\to y,\ y\to x,\ y\to z$\\
 $i(f)$ & $uz$\\
 \bottomrule
\end{tabular}
\end{minipage}
\caption{We choose $e_T=g$. Each arrow declares the vertex at its
head. The three attachments have different owners, so they lie in
three different blocks. The block of $g$ contains the entire tree.}
\label{fig:blocks}
\end{figure}

\stephead{Running example.}
In Figure~\ref{fig:blocks}, fix $a,c,u\in S$ and let $T$ be the
path on $x,y,z$. We illustrate the construction for this given $S$,
without applying the initial reductions. We have
$w(T)=3+2\cdot2+3=10$, so take $b\ge10$. Give $g$ the smallest
attachment name. If $X=\{y\}$, then $D(X)=\{i(e),i(g),i(f)\}$.
The record of $g$ lets us pay for deleting $y$. We will see why
we may also need the other two blocks.

%% file: sections/06-checking-the-labels.tex
\section{Checking the labels}\label{sec:checking}

We now complete the proof of Theorem~\ref{thm:first-kernel}.
Given $(G,t)$ and the set $S$ of Section~\ref{sec:prepare},
we ask whether there is a set
$X$ of at most $t$ vertices such that $G-X$ is a forest. We apply
Lemma~\ref{lem:forest} to $J=G-X$ and $S_X=S\setminus X$. The read
attachments in the lemma are the surviving attachments whose blocks
are read.

The \emph{state} of a vertex $v$ is either \emph{deleted} or
\emph{live} with a label $L_v=(h_v,M_v)$. We use zero for the null
name. At a deleted vertex, set both unused fields to zero. At a live
vertex, require $0\le h_v\le 2|S|$ and $0\le M_v\le m$. Use
\[
 L_M=\lceil\log_2(m+1)\rceil,\qquad
 L_H=\lceil\log_2(2|S|+3)\rceil
\]
bits for names and heights, respectively. Since the height field
represents all integers through $2|S|+2$, both $h_v+1$ and $h_v+2$
are exact. A mark may use the original name of any edge, even one
that no longer survives.

\subsection{One place to pay for a deletion}\label{sec:copy}

We have a permanent declaration for each vertex of~$S$. However,
a private vertex may occur on a returned attachment even when its
entering edge is missing. We need to ensure that all occurrences
of such a vertex agree on its state and that we count every
deletion exactly once.

\stephead{Forming the list.}
Give each permanent declaration one active entry. Reserve two entries
for each record position in each slot. A returned edge activates both
entries, one per endpoint. The head of a directed record is a
declaration. Each other endpoint is a use. Every active entry gives
the vertex name, tree number, a declaration bit, and a proposed state.
All unused entries are inactive.

A deletion never deactivates an entry. For example, in
Figure~\ref{fig:blocks}, if we read $i(g)$ and delete $c$, the edge
$cy$ disappears but its record still declares $y$.

\stephead{Checking returned edges.}
Use the proposed states at the two endpoints. If either endpoint
is deleted, the edge does not survive. Otherwise, require equal
labels, including the marks, on an internal edge. On an attachment,
require~\eqref{eq:test} in both directions with $\ell=1$.

\stephead{Counting the deletions.}
Count the active declarations in the deleted state and require that
their number be at most~$t$. We can do this before sorting. For a list
of length~$s$, the counter needs $\lceil\log_2(s+1)\rceil$ bits.

\stephead{Checking that the entries agree.}
Sort copies of the entries by tree number and then by vertex name,
putting the declaration of a vertex before all its uses. As before,
vertices of $S$ have tree number zero. For each active entry that
is a use, make the following check.
\begin{enumerate}
\item If it is the first entry with its tree number, it must be live.
\item Otherwise, its state must equal that of the preceding entry.
\end{enumerate}

\stephead{Correctness of the two checks.}
Every vertex of $S$ and every vertex of a tree $T$ for which we
read $i(e_T)$ has exactly one declaration. Its uses immediately
follow that declaration and hence all have the declared state. A
new declaration can choose a different state.

Suppose now that we do not read $i(e_T)$.
Then we have no declarations or internal edges of $T$. All entries
of $T$ are uses. The first is live and every subsequent entry copies
its predecessor, even when the vertex name changes. Thus all entries
of $T$ have one common live label. Give this label to every vertex
of $T$. If there are no entries, use height zero and the null mark.

Consequently, the surviving ends of each internal edge have equal
labels, either by the edge check or by the common label of the tree.
If $X$ consists of the vertices whose declarations are deleted, we
have paid exactly $|X|$ units.

\stephead{Running example continued.}
In Figure~\ref{fig:blocks}, reading only $i(e)$ and $i(f)$ gives the
private entries $x,z$. They must have the same live label because
the path through $y$ is intact. If we also read $i(g)$, we may pay
one unit at the head of $g$ to delete $y$. The edges $xy,yz$ then
disappear and $x,z$ may receive different labels.

\subsection{Paths with a missing attachment}\label{sec:missing}

Consider two distinct attachments of a tree $T$. If both are read,
Section~\ref{sec:copy} checks each surviving attachment separately.
If either is missing, Lemma~\ref{lem:forest} asks for a length-two
test whenever the attachments survive and their private endpoints
are still connected. We can compare the owners' permanent labels
without reading the tree. The difficulty is that we know the trees
of $G-S$ when we construct the kernel, but we do not yet know $X$.

\Needspace{7\baselineskip}
\stephead{The test.}
For $a\in S$, let $\delta_a=[a\text{ is deleted}]$.
Consider an ordered pair of distinct attachments $e=ax$ and $f=uy$
of the same original tree~$T$. Write $i$ and $j$ for their block
indices. Require
\begin{equation}\label{eq:guard}
 \boxed{\quad \delta_a\lor\delta_u\lor(z_i\land z_j)
         \lor[M_a=e]\lor[h_u=h_a+2].\quad}
\end{equation}
If an owner is deleted, the path cannot survive. If both blocks are
read, we have already checked the surviving edges separately. In
every other case \eqref{eq:guard} requires precisely the length-two
test from $a$ to $u$ with first edge~$e$.

Write \eqref{eq:guard} for both orders. In the reverse order, the
last two terms become $[M_u=f]\lor[h_a=h_u+2]$. We include the pair
even if $x=y$, $a=u$ or $i=j$. For example, if $a=u$ survives and at
least one attachment is missing, the two orders force both $M_a=e$
and $M_a=f$, since $h_a=h_a+2$ is impossible. This also covers
two parallel attachments. For an edge $e=au$ of $G[S]$, use
\eqref{eq:guard} in both directions with the two read bits fixed to
zero and the same edge name $e$ in both directions.

\stephead{Paths broken by a deletion.}
We include the test for the original tree $T$, even if a private
endpoint is later deleted or the endpoints become disconnected.
This may rule out a particular choice of blocks. However, if we
read $D(X)$, an unread attachment can only belong to an intact
tree. Conversely, for any passing choice the tests include every
step required on the surviving graph. We make both arguments precise
in Section~\ref{sec:correctness}.

\begin{figure}[!htbp]
\centering
\newcommand{\fvspanel}[5]{%
  \begin{tikzpicture}[x=.93cm,y=.93cm,baseline=(a.base),
      vertex/.append style={minimum size=13pt,font=\footnotesize}]
    \node[panel title] at (2,1.54) {#4};
    \node[core] (a) at (0,0) {$a$};
    \node[private] (x) at (1,0) {$x$};
    \node[private] (y) at (2,0) {$y$};
    \node[private] (z) at (3,0) {$z$};
    \node[core] (u) at (4,0) {$u$};
    \node[core] (c) at (2,.90) {$c$};
    \draw[#1] (a)--node[above,edge label] {$e$} (x);
    \draw[parent edge] (y)--(x);
    \draw[parent edge] (y)--(z);
    \draw[#2] (z)--node[above,edge label] {$f$} (u);
    \draw[parent edge] (c)--node[right,edge label] {$g$} (y);
    \draw[edge line] (a) to[out=-48,in=-132]
        node[above=0pt,edge label] {$d$} (u);
    \node[erased] at (#3.center) {$#3$};
    \draw[cross out] ($(#3.center)+(-.22,-.22)$)
                  -- ($(#3.center)+(.22,.22)$);
    \node[font=\footnotesize] at (2,-1.31) {#5};
  \end{tikzpicture}%
}
\makebox[\linewidth][c]{%
  \fvspanel{missing}{missing}{y}{(a) Read $g$}{No labels work.}%
  \hspace{.55cm}%
  \fvspanel{edge line}{edge line}{y}{(b) Read $e,g,f$}{The tests pass.}%
  \hspace{.55cm}%
  \fvspanel{edge line}{missing}{c}{(c) Read $e,g$}{A cycle survives.}%
}
\caption{Add the edge $d=au$ to Figure~\ref{fig:blocks} and test it
directly. All three panels read $i(g)$, so all three declarations
are available. The headings list the attachments we read. Dashed
attachments are unread and the crossed vertex is deleted. In (c)
the test starting with $e$ is needed even though $e$ has been read.}
\label{fig:readings}
\end{figure}
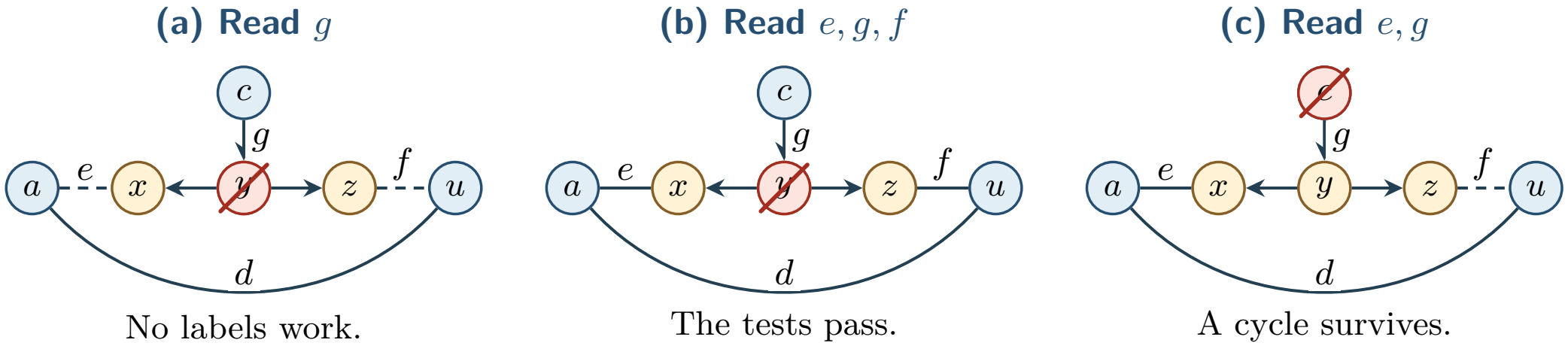

\Needspace{6\baselineskip}
\stephead{Running example continued.}
In Figure~\ref{fig:readings}(a), deleting $y$ leaves a forest.
We can pay for this deletion at its declaration. Nevertheless,
\eqref{eq:guard} still tests both the original path starting with
$e$ and the direct edge~$d$. Since $M_a$ cannot equal both $e$ and
$d$, one test forces $h_u=h_a+2$. Similarly the reverse tests force
$h_a=h_u+2$. Thus no labels work.

Reading all three attachments removes these extra tests, as in
Figure~\ref{fig:readings}(b). For example, root the surviving path
$x,a,u,z$ at $a$ and make $c$ an isolated root.
Lemma~\ref{lem:forest} gives
\[
   L_a=L_c=(0,0),\qquad L_x=(1,e),\qquad L_u=(2,d),
   \qquad L_z=(3,f).
\]
\Needspace{7\baselineskip}
\stephead{The need to check both read bits.}
If both owners survive, omitting the length-two test as soon as
we read one of the two attachments may leave a cycle undetected.
To see this, keep $y$ and delete only~$c$. Read $i(e)$ and $i(g)$
but omit $i(f)$, as in Figure~\ref{fig:readings}(c). The cycle
$a,x,y,z,u,a$ survives. Take $L_a=(2,d)$, $L_u=(0,f)$ and
$L_x=L_y=L_z=(3,e)$. Both tests on $d$ and all tests on returned
edges pass. The test starting with $f$ passes since $M_u=f$.
Only the test starting with $e$ fails, since $M_a\ne e$ and
$h_u\ne h_a+2$. Replacing $z_i\land z_j$ by $z_i\lor z_j$,
or checking only the first read bit, would miss it.

\stephead{Preventing uncounted deletions.}
We now show why the first use in a tree with no declarations
must be live. Keep the same cycle and delete~$c$, but read only
$i(e)$ and $i(f)$.
The private entries are $x,z$. If we only checked agreement, both
could claim a deletion without paying for it. The labels
$L_a=L_u=(0,d)$ would pass the test on $d$. Both $e$ and $f$ were
read, and all other attachment pairs involve the deleted owner~$c$.
Thus the cycle would escape every test.

\stephead{Checking \eqref{eq:guard} without adding a vertex for each test.}
Write $D=\delta_a\lor\delta_u\lor(z_i\land z_j)$ as an abbreviation.
We do not compute a bit for $D$. For a word $w$, write $w[p]$ for
its $p$-th bit. For each name position $p$ and height position $s$
require
\[
 D\ \lor\ [M_a[p]=e[p]]\ \lor\ [(h_a+2)[s]=h_u[s]].
\]
If \eqref{eq:guard} holds, all these conditions hold. Conversely,
if it fails, choose a bit $p$ where $M_a$ differs from $e$ and a
bit $s$ where $h_a+2$ differs from $h_u$. The condition for $(p,s)$
fails. This is why we choose the two positions independently.

Compute $h_a+2$ once for each $a\in S$. For every attachment block
$i$ with owner $a$, make the following groups as in
Section~\ref{sec:pairs}, for $1\le p\le L_M$ and $1\le s\le L_H$.
\begin{equation}\label{eq:groups}
 \begin{aligned}
 A_i(p,s)&=(\delta_a,z_i,M_a[p],(h_a+2)[s]),\\
 B_i(s)&=(\delta_a,z_i,h_a[s]).
 \end{aligned}
\end{equation}
For the edges of $G[S]$, give each $a\in S$ one more index with
read bit zero and the same two families of groups. Each coordinate
must agree with its underlying bit. An $A$ group has at most 16
alternatives and a $B$ group at most eight.

For the test from $a$ to $u$, forbid the pairs of alternatives in
$A_i(p,s)$ and $B_j(s)$ that fail the displayed condition. Both
deletion bits must be zero and the mark bit must be opposite to
$e[p]$. There are three choices of the read bits other than $(1,1)$
and two orders of the unequal height bits. This gives at most six
forbidden pairs. Even if $i=j$, the two groups are distinct and
use the same read bit. If $a=u$, they use the same vertex state.

Each index needs $L_ML_H$ groups of the first kind and $L_H$ of the
second. Thus \eqref{eq:groups} uses at most
$(N+|S|)(L_ML_H+L_H)$ groups in all.
The name of $e$ only determines which alternatives to forbid. Hence
each ordered test adds at most $6L_ML_H$ forbidden pairs and
\emph{no new vertices}.

\Needspace{9\baselineskip}
\subsection{Correctness}\label{sec:correctness}

We first fix the blocks we read. This separates the choice of
blocks that suffices for a solution from what we can conclude about
\emph{every} passing choice.

\begin{lemma}\label{lem:fixed}
Let $R$ be any set of blocks that can be matched to distinct slots
in Section~\ref{sec:reading}, including the empty set.
\begin{enumerate}
\item If $X$ is a feedback vertex set of $G$ of size at most $t$
      and $D(X)\subseteq R$, all tests can be satisfied by reading
      exactly $R$ and deleting exactly $X$.
\item If we read exactly $R$ and all tests pass, the vertices whose
      declarations are deleted form a feedback vertex set of $G$
      of size at most~$t$.
\end{enumerate}
\end{lemma}

\begin{proof}
For the first statement, match the blocks of $R$ to distinct slots.
Use the deleted state at every occurrence of a vertex in $X$. For
the other vertices take the labels given by Lemma~\ref{lem:forest}
for $J=G-X$ and $S_X=S\setminus X$. Their heights are at most
$2|S_X|\le 2|S|$. Every surviving internal edge has equal labels at
its ends, and each surviving read attachment passes both tests.

We next verify the two checks of Section~\ref{sec:copy}. Every
vertex of $X$ has a declaration since $D(X)\subseteq R$. Each use
following a declaration has the state specified there. If a tree
has no declarations, $X$ avoids it, so all its uses have the same
live label. Both checks pass and we pay exactly $|X|\le t$ units.

It remains to verify~\eqref{eq:guard}. The edges inside $S_X$ pass
by Lemma~\ref{lem:forest}. For a pair of attachments, suppose that
both owners survive and at least one attachment is unread. Its tree
is intact because $D(X)\subseteq R$. The attachments therefore meet
the same contracted vertex of $J-S_X$, and Lemma~\ref{lem:forest}
gives both required tests. In every other case a deletion bit or
the two read bits satisfy~\eqref{eq:guard}.

Conversely, suppose all tests pass. Section~\ref{sec:copy} gives a
set $X$ of at most $t$ deleted vertices. Set $J=G-X$ and
$S_X=S\setminus X$. Since $J-S_X$ is a
subgraph of the forest $G-S$, we can apply Lemma~\ref{lem:forest}.
The equalities on internal edges give a common label to every
component of $J-S_X$. All read attachments of $J$ passed their
length-one tests. The edges inside $S_X$ passed~\eqref{eq:guard}
with both read bits zero.

Finally, consider two attachments of $J$ at the same component of
$J-S_X$, at least one of them unread. They belong to the same original
tree of $G-S$ and both owners survive. The two orders
of~\eqref{eq:guard} therefore give both length-two tests. This
accounts for every test of Lemma~\ref{lem:forest}. Hence $G-X$ is
a forest. We did not assume $D(X)\subseteq R$ in this direction.
\end{proof}

\Needspace{8\baselineskip}
\stephead{Equivalence and recovery.}
Apply Lemma~\ref{lem:pairs} to the groups and forbidden pairs and
denote the output by $(G',k')$. If $(G,t)$ has a solution $X$,
choose $R=D(X)$. By Section~\ref{sec:blocks}, $|R|\le q$, so
Lemma~\ref{lem:reading} supplies a matching, with the empty matching
when $R=\varnothing$. The first part of Lemma~\ref{lem:fixed} gives
passing choices. Keep both copies of each chosen alternative and
the helper of each group. By Lemma~\ref{lem:pairs},
deleting the other vertices gives a solution of size $k'$.

Conversely, let $X'$ be a feedback vertex set of $G'$ of size at
most $k'$. In each group choose the alternative whose two copies
survive. Lemma~\ref{lem:pairs} gives passing choices. The second
part of Lemma~\ref{lem:fixed}
gives a feedback vertex set of $G$ of size at most~$t$. Undoing the
reductions of Section~\ref{sec:prepare} recovers a solution of the
original instance of size at most~$k$.

\subsection{Counting the vertices and edges}\label{sec:size}

Recall that $m=O(b^6)$, $|S|+N=O(b^5)$ and $q\le b^4$. We first
count the groups and then count the edges needed for the tests
between groups.

\stephead{Vertices.}
Let $R_0$ be the number of slots, taking $R_0=0$ if $N=0$.
By Lemma~\ref{lem:reading}, $R_0=\softO(q)$. The matching bits,
the flags and the contents of all slots cost $\softO(N+qb)$ bits
and operations. Each of the $R_0$ slots has $2b$ record positions,
each with two reserved entries, one per endpoint. Thus the
list in Section~\ref{sec:copy} has $|S|+4bR_0$ positions before
padding it to a power of two. This count includes unused slots as
well as padding within blocks. We store states only at these
positions. In particular, there is no separate list of states
indexed by all private vertices of~$G$.

Padding the list for sorting increases its size by a factor of less
than two. The states, the tests on returned edges, sorting, the
comparisons of consecutive entries and the deletion counter together
cost $\softO(|S|+qb+1)$ bits and operations. The additions $h_a+2$
and the groups in \eqref{eq:groups} cost $\softO(|S|+N+1)$. All
groups have bounded size. Since the ordered tests in \eqref{eq:guard}
use existing groups, Lemma~\ref{lem:pairs} gives
\[
 \begin{aligned}
 |V(G')|&=\softO(|S|+N+qb+1)\\
        &=\softO(b^5)=\softO(k^{5/3}).
 \end{aligned}
\]

\stephead{Edges.}
The edges within groups, Boolean operations, and agreement tests
use $\softO(b^5)$ edges. The forbidden pairs that fix the contents
of the slots in Lemma~\ref{lem:reading} contribute
$\softO(Nb)=\softO(b^6)$ further edges.

It remains to count the edges contributed by \eqref{eq:guard}. Each
edge of $G[S]$ gives two ordered tests. Each tree $T$ gives
$p_T(p_T-1)$ ordered tests, including both orders of a pair with
the same owner. Since $p_T\le b$ by \eqref{eq:weight} and every
attachment belongs to exactly one tree,
\[
       \sum_T p_T(p_T-1)\le (b-1)\sum_T p_T\le (b-1)m.
\]
\Needspace{6\baselineskip}
By Section~\ref{sec:missing}, each ordered test contributes at most
$6L_ML_H$ forbidden pairs. A forbidden pair adds at most two edges.
Thus the number of edges contributed by \eqref{eq:guard} is at most
\[
 12L_ML_H\left(2|E(G[S])|+\sum_T p_T(p_T-1)\right)
          \le 12L_ML_H(b+1)m.
\]
This counts even repeated instructions to insert an edge. Since
$L_M,L_H=O(\log k)$, $b=\Theta(k^{1/3})$ and $m=O(k^2)$, these
edges contribute $O(k^{7/3}\log^2 k)$. As every fixed power of
$\log k$ is $o(k^{1/3})$, we obtain
\[
 \begin{aligned}
 |E(G')|&=\softO(k^2)+O(k^{7/3}\log^2 k)\\
        &=O(k^{7/3}\log^2 k)=\softO(k^{7/3}).
 \end{aligned}
\]
\stephead{Budget and running time.}
Insert each graph edge only once. All edges join distinct vertices,
so $G'$ is simple. For $D$ alternatives in $r$ nonempty groups,
Lemma~\ref{lem:pairs} gives $k'=2(D-r)$. Hence
$0\le k'\le 2D+r=|V(G')|$. The budget may exceed~$k$.

All blocks, groups, switches and forbidden pairs can be listed
deterministically in polynomial time. In particular, we enumerate
the available edges of the bipartite graph of Lemma~\ref{lem:reading}.
The matching, the states and the permutation are choices in the output
instance. If the original graph has $n$ vertices, the initial check
in Section~\ref{sec:prepare} ensures $k<n$ whenever the main
construction is needed. The construction and the recovery procedure
therefore run in polynomial time in the input size. This completes
the proof of Theorem~\ref{thm:first-kernel}.\hfill\qedsymbol

%% file: sections/07-linear-vertex-lower-bound.tex
\Needspace{12\baselineskip}
\section{Ruling out a deterministic linear-vertex kernel}\label{sec:bit-compression}

In this section, we prove Theorem~\ref{thm:bit-compression} and
derive Corollary~\ref{cor:kernel-sizes}. We first show how to
encode the output of Theorem~\ref{thm:simultaneous}.

\subsection{Upper and lower bounds on the bitsize of a compression}\label{sec:record-rule}

\FVSBitUpperBound*

\begin{proof}
Let $(G',k')$ be the instance returned by
Theorem~\ref{thm:simultaneous}. Number the vertices of $G'$ from
one to $|V(G')|$. Since $|V(G')|$ is polynomial in $k$, each
endpoint of an edge takes $O(\log k)$ bits. We store $|V(G')|$,
$|E(G')|$ and $k'$ in a header, followed by the list of edges.
The header takes $O(\log k)$ bits, and there are $O(k^2)$ edges.
Thus the entire instance takes $O(k^2\log k)$ bits.
\end{proof}

In view of Corollary~\ref{cor:bit-upper}, we next consider whether
\FVS\ admits a deterministic compression of bitsize $o(k^2\log k)$.
We show that such a compression would imply
$\mathsf{NP}\subseteq\mathsf{coNP}/\mathrm{poly}$.

\FVSBitLowerBound*

A standard way to prove a kernelization lower bound is to combine
several instances into one that is a \YES-instance if and only if
at least one of them is a \YES-instance. See Bodlaender, Jansen,
and Kratsch~\cite{cross} for the cross-composition framework and
Fortnow and Santhanam~\cite{fortnowsanthanam} for the underlying
lower bound on compressing a disjunction of satisfiability instances.

Here we use an idea of Fomin and Golovach~\cite{fomingolovach}.
We fix a circuit and ask what we can learn from two different
tables that give the same compressed string.

\stephead{Reading an entry of a table.}
We give a common criterion for this proof and for the subgraph lower
bound of Appendix~\ref{app:subgraph}. We prove the criterion in
Sections~\ref{sec:sub-list} and~\ref{sec:sub-isolation}. Neither
proof assumes the existence of a subgraph kernel.

Let $P$ be a Boolean circuit of fan-in at most two with $d$ input
bits and one output bit. Write $N$ for its description length,
including the input wires. We call $y\in\{0,1\}^d$ a satisfying
assignment if $P(y)=1$.

Let $M=M(N)\ge2$ be a polynomially bounded power of two computable
in polynomial time. A table $T$ has $M$ bits indexed by strings of
length $\log M$. We may restrict ourselves to any family of
\emph{legal} tables whose membership we can check in polynomial
time. For a binary matrix $h$ with $\log M$ rows and $d$ columns
we ask whether
\begin{equation}\label{eq:compression-query}
    \text{there exists }y\in\{0,1\}^d
        \text{ such that } P(y)=1 \text{ and } T[hy]=1.
\end{equation}
We compute the address $hy$ modulo two. Thus each row of $h$ asks
for the parity of a specified set of input bits.

\stephead{Two properties of a record.}
Suppose a single deterministic polynomial-time algorithm, given
$P,h$ and a legal table $T$, computes a string $Y(T)$, called its
\emph{record}. For every sufficiently large $N$ and every fixed
$P,h$ we require the following.
\begin{enumerate}
\item Two legal tables with the same record give the same answer
      to~\eqref{eq:compression-query}.
\item Some two distinct legal tables have the same record.
\end{enumerate}
The threshold on $N$ must be common to all $P,h$. The two tables
may depend on $P,h$. By Lemma~\ref{lem:table-collapse}, these
properties imply $\mathsf{NP}\subseteq\mathsf{coNP}/\mathrm{poly}$.

To see the idea, suppose $P$ has a unique satisfying assignment $y$.
Two tables with the same record must agree at $hy$. Thus each entry
where the tables differ rules out a possible address. By setting
the last $d-i$ columns of $h$ to zero we can ask about the first
$i$ bits of $y$. Lemma~\ref{lem:sub-list} uses this observation to
keep a short list of possible prefixes. Lemma~\ref{lem:table-collapse}
then uses the Isolation Lemma to handle several satisfying assignments.

\stephead{Representing an edge by a four-cycle.}
In the standard reduction from \textsc{Vertex Cover} to \FVS,
each edge is made part of a triangle
(see Dell and van Melkebeek~\cite[Section~5.2]{dellmelkebeek}).
We use four-cycles so that the resulting graph is bipartite.
Given a simple graph $H$, replace each edge $uv$ by two paths
$u\,a_{uv}\,v$ and $u\,b_{uv}\,v$ with fresh internal vertices.
Denote the resulting graph by $D(H)$. The use of four-cycles is
motivated by Sheng and Xiao~\cite[Proposition~2.2]{shengxiao}.

Suppose the vertices of $H$ are partitioned into $g$ nonempty
cliques. There may be edges between different cliques. Put
$n=|V(H)|$. Let $J$ be any graph meeting $D(H)$ only in vertices
of $H$. We claim that
\begin{equation}\label{eq:clique-budget}
                       \tau(D(H)\cup J)\le n-g
\end{equation}
if and only if $H$ has an independent set $I$ meeting each clique
once such that $J-(V(H)\setminus I)$ is a forest.

Given such an $I$, delete $V(H)\setminus I$. This costs $n-g$.
Every internal vertex of $D(H)$ has degree at most one in the
remaining graph. Thus any remaining cycle would lie in
$J-(V(H)\setminus I)$, a contradiction.

Conversely, let $X$ be a feedback vertex set of $D(H)\cup J$ of
size at most $n-g$. If $X$ contains the internal vertex $a$ of
a path $uav$ of $D(H)$, replace $X$ by
$(X\setminus\{a\})\cup\{u\}$. This also works if $u\in X$.
The restored vertex $a$ has degree at most one and has no incident
edge in $J$. Hence the new set is feasible and its size has not
increased.

Repeat until every internal vertex of $D(H)$ survives. The
four-cycle for $uv$ now forces us to delete $u$ or $v$. Thus at
most one vertex survives in each clique. This already costs $n-g$
deletions. Exactly one vertex survives in each clique and every
vertex outside $V(H)$ survives. The surviving vertices of $H$
form the required independent set $I$, and $J-(V(H)\setminus I)$
is a subgraph of the remaining forest. This proves the claim.

The same exchange with $J$ empty applies to any $H$. The original
vertices deleted after the exchange form a vertex cover of $H$.
Conversely, deleting a vertex cover of $H$ leaves a forest in
$D(H)$. Thus $\tau(D(H))$ equals the minimum size of a vertex
cover of $H$.

\stephead{Choosing a row, a column, and a symbol.}
A $p\times p$ table of bits gives us $2^{p^2}$ possibilities.
To gain a factor of $\log p$ in the number of bits, we allow each
cell to store one of $p$ symbols. Thus, in addition to a row~$a$
and a column~$b$, we choose a symbol~$c$. We show how to check
whether cell $(a,b)$ contains~$c$ by keeping only the three
address vertices corresponding to $a,b,c$.

\begin{proof}[Proof of Theorem~\ref{thm:bit-compression}]
Suppose that a deterministic compression of bitsize $o(k^2\log k)$
exists for the stated inputs. Fix a circuit $P$ as above. Let $p$
be the least power of two at least $\max\{2,N^2\}$. Set $M=p^3$.
Take disjoint sets $A,B,C$ of $p$ vertices each. Index each set by
the strings of length $\log p$. Split an address into three equal parts specifying
a row $a\in A$, a column $b\in B$ and a symbol $c\in C$.

\stephead{Legal tables.}
For a string $T$ of $M$ bits, let
\[
       \mathcal T=\{(a,b,c)\in A\times B\times C:T[a,b,c]=1\}.
\]
We call $T$ legal if no pair of vertices occurs in two different
triples of $\mathcal T$. Equivalently, each cell contains at most
one symbol, and each symbol occurs at most once in each row and
each column. Thus the legal tables are precisely the \emph{partial
Latin squares} of order $p$ in their representation by triples
(see Kwan, Sah, and Sawhney~\cite[Definition~2.1]{kwan}).
We can check legality by listing the three pairs of each triple
and checking for repetitions.

\stephead{Counting the legal tables.}
Divide the rows into three parts as equally as possible. Divide
the columns into three parts of the same sizes $p_1,p_2,p_3$.
Fill just the three squares where the row and column belong to
corresponding parts. Leave all other cells empty.

Visit the chosen cells in any fixed order. In a square of side $p_i$,
the current row and column together exclude at most $2(p_i-1)$
symbols. Thus there are at least
\[
              p-2\lceil p/3\rceil+2\ge p/3
\]
choices. Every choice keeps all symbols in a row distinct, and
likewise in a column. Hence the resulting table is legal.

It remains to bound the number of cells we fill.
Since $p_1+p_2+p_3=p$,
\[
   3\sum_{i=1}^3p_i^2-p^2=\sum_{1\le i<j\le3}(p_i-p_j)^2\ge0.
\]
We fill at least $p^2/3$ cells. For $p\ge81$ we have $p/3\ge p^{3/4}$.
Different choices give different labeled tables, so their number
is at least
\begin{equation}\label{eq:bit-count}
             (p/3)^{p^2/3}\ge p^{p^2/4}.
\end{equation}
We used the three squares only for counting. We allow all legal
tables in the construction below.

\stephead{Reading an entry.}
Construct a graph $J_T$ on $A\cup B\cup C$ and the following private
vertices. For each triple of $\mathcal T$, add one private vertex
adjacent to its three members. For each pair from different sets
that occurs in no triple, add one private vertex adjacent to just
that pair. There are no other edges. Now every pair from different
sets has exactly one common neighbor.

Keep all private vertices and just $a,b,c$ from $A,B,C$, respectively.
Denote the resulting graph by $J_T(a,b,c)$. We claim that
\begin{equation}\label{eq:bit-read}
       J_T(a,b,c)\text{ is a forest}
                \quad\Longleftrightarrow\quad T[a,b,c]=1 .
\end{equation}
Suppose first that $(a,b,c)\in\mathcal T$. Its private vertex serves
all three pairs. By uniqueness, every other private vertex has
degree at most one. Ignoring these vertices leaves a star, so
$J_T(a,b,c)$ is a forest.

Conversely, suppose $(a,b,c)\notin\mathcal T$. The common neighbors
of the three pairs must be distinct. Indeed, a common neighbor for
two of the pairs would be adjacent to all three vertices and would
therefore represent the triple $(a,b,c)$. The three paths of length
two form a six-cycle. This proves~\eqref{eq:bit-read} and explains
why we add a private vertex even for a pair that occurs in no
triple. Figure~\ref{fig:region-triples} in Appendix~\ref{app:regions}
illustrates the two cases after we omit private vertices of degree
at most one.

\stephead{An example.}
For $p=2$, write $abc$ for $(a,b,c)$ and take
$\mathcal T=\{000,011,101\}$. At $000$ the three pairs use the same
private vertex. At $001$ they use the vertices of $000$, $011$ and
$101$, respectively, in the order $(a,b),(a,c),(b,c)$. At $110$
none of the three pairs occurs in a triple. The three extra private
vertices still give a six-cycle.

\stephead{Choosing the entry.}
Fix a binary matrix $h$ with $3\log p$ rows and $d$ columns.
Extend $P$ by gates computing $hy$ modulo two. A zero row can use
a constant zero gate. We construct a simple graph $H$ in which
an independent set chooses a satisfying assignment and its address.

We use the groups of Section~\ref{sec:pairs}, with one vertex
per alternative in $H$. Make each group a clique and join alternatives
of different groups if they are forbidden together. We specify the
groups and forbidden pairs.
\begin{enumerate}
\item Give each input and each gate output one group of wire values.
      Allow zero and one, fixing the output of $P$ to one.
      All uses of a wire share its group.
\item For each gate make a group listing its correct tuples of
      input and output values. Join each tuple to the wire values
      that disagree with it.
\item Use $A,B,C$ as three further groups. Join each address choice
      to every wire value that disagrees with a bit of its part of
      the address. There are no edges between these three groups.
\end{enumerate}
Insert each edge only once. Write $g$ for the number of groups and
$n=|V(H)|$. An independent set of size $g$ meets each group once.
The gate tuples enforce a computation, the fixed output enforces
$P(y)=1$, and the three address choices specify $hy$. Conversely,
a satisfying assignment gives such an independent set by choosing
its wire values, gate tuples and address. The graph $H$ is
independent of $T$.

\stephead{Reading the chosen entry within budget.}
Put
\[
               G_T=D(H)\cup J_T,\qquad k=n-g,
\]
where the two graphs share exactly $A\cup B\cup C$.
Suppose first that~\eqref{eq:compression-query} holds. Choose the
independent set for a witnessing assignment. At its address
$(a,b,c)$ we have $T[a,b,c]=1$, so $J_T(a,b,c)$ is a forest
by~\eqref{eq:bit-read}. By~\eqref{eq:clique-budget}, $(G_T,k)$
is a \YES-instance.

Conversely, if $(G_T,k)$ is a \YES-instance, the exchange proving
\eqref{eq:clique-budget} gives an independent set meeting every
group once. It specifies a satisfying assignment and its address
$(a,b,c)$. The budget leaves all private vertices of $J_T$ in
place, so $J_T(a,b,c)$ is a forest. By~\eqref{eq:bit-read} the
addressed bit is one. This proves~\eqref{eq:compression-query}.

\stephead{The budget and the size of the graph.}
Each address bit is a parity of at most $N$ bits. Computing all
$3\log p$ bits takes $O(N\log p)$ gates. Here $N$ is measured before
adding these gates. The three cliques contribute $3(p-1)$ to the
budget. Since $N\log p=o(p)$, we have
\[
     n=3p+O(N\log p),\qquad
     k=3(p-1)+O(N\log p)=(3+o(1))p .
\]
These bounds are uniform in $P,h$, and $k$ is independent of $T$.

Write $t=|\mathcal T|$ and $e=|E(H)|$. The $t$ triples account for
$3t$ distinct pairs. Of the $3p^2$ pairs between different sets,
$3p^2-3t$ therefore require a private vertex of degree two. Thus
\[
\begin{aligned}
 |V(G_T)|&=n+2e+t+(3p^2-3t)=n+2e+3p^2-2t,\\
 |E(G_T)|&=4e+3t+2(3p^2-3t)=4e+6p^2-3t .
\end{aligned}
\]
The graph is simple and bipartite, with $V(H)$ on one side. Each
vertex of $H$ has at most $2(n-1)$ neighbors in $D(H)$ and at most
$2p$ in $J_T$, since distinct private neighbors in $J_T$ account for
disjoint sets of pairs through that vertex. Every new vertex has
degree at most three. Since $e\le\binom n2$ and both $n$ and $k$
are $(3+o(1))p$, for all sufficiently large $N$ we have
\[
    |V(G_T)|\le n^2+3p^2\le 2k^2
    \qquad\text{and}\qquad
    |E(G_T)|\le 2n^2+6p^2\le 3k^2.
\]
The maximum degree is at most $2(n-1)+2p\le 3k$. The same threshold
works for every circuit $P$ of length $N$, every matrix $h$ and every
legal table $T$. The construction takes polynomial time since $p=O(N^2)$.

\Needspace{10\baselineskip}
\stephead{Why two tables must give the same string.}
Use the output of the compression on $(G_T,k)$ as the record $Y(T)$.
Equal strings have the same membership in $L$. By the two directions
proved above, they give the same answer to~\eqref{eq:compression-query}.
This proves the first property. The verifier only compares strings
and never needs to decide $L$.

Let $f(k)=o(k^2\log k)$ be an integer upper bound on the output
length on the promised inputs. Since
$k^2\log k=(9+o(1))p^2\log p$, we have $f(k)+1<(p^2/4)\log p$
for all sufficiently large $N$, with one threshold for all $P,h$.
Even allowing different lengths, the number of records is at most
\[
              \sum_{j=0}^{f(k)}2^j
                   =2^{f(k)+1}-1 < p^{p^2/4}.
\]
By~\eqref{eq:bit-count}, two distinct legal tables have the same
record. This proves the second property for every fixed $P,h$.

Finally, $M=p^3=O(N^6)$ is a power of two. The verifier of
Lemma~\ref{lem:sub-list} checks legality of both guessed tables
by the pair test above. Its list has at most $M^2=O(N^{12})$
entries. The two record properties hold, so
Lemma~\ref{lem:table-collapse} gives
$\mathsf{NP}\subseteq\mathsf{coNP}/\mathrm{poly}$.
\end{proof}

\Needspace{16\baselineskip}
\subsection{From bits to vertices and edges}\label{sec:kernel-consequences}

We now derive Corollary~\ref{cor:kernel-sizes} from
Theorem~\ref{thm:bit-compression}.

\FVSKernelSizes*

\begin{proof}
By Theorem~\ref{thm:bit-compression}, it suffices to give a
compression of bitsize $o(k^2\log k)$ in each case. We use one
encoding for all three cases. We use a variant of the Elias--Fano
representation of a nondecreasing sequence~\cite{elias,fano}.
For a description of the representation, see
Vigna~\cite[Section~4]{vigna}. We sort the edge names and divide
each name by the same integer. We store the remainders explicitly.
For the quotients, we store only the successive increases.

\stephead{Preparing the edge list.}
For $k\le1$ try all sets of size at most~$k$. Otherwise run the
kernel, discard isolated vertices and number the remaining vertices
from zero. Retain at most one loop per vertex and at most two copies
of any other edge. After any vertex deletions, a surviving loop or
parallel pair still gives a cycle, and all longer cycles are preserved.

Let $n$ and $m$ be the resulting numbers of vertices and edges.
If $m=0$, the answer is \YES. For a directly decided instance return
the single bit $1$ for \YES\ and $0$ for \NO. Otherwise, cap $k'$ at
$n$ and record $n,m,k'$ in a header. We have $n\le2m$ and $m\le n^2$.
Thus $n$ and $m$ are polynomial in $k$ under each of the three
hypotheses. For a nonnegative integer with $t$ binary digits, write
$t$ ones, a zero and the $t$ digits, using one digit for zero. The
header takes $O(\log k)$ bits.

\stephead{Encoding the edge names.}
Give edge $uv$, where $u\le v$, the name $un+v$. Sort the names,
keeping repetitions, to obtain $a_1\le\cdots\le a_m$. Put
\[
 B=\lceil n^2/m\rceil,\qquad
 a_i=Bq_i+r_i,\quad 0\le r_i<B,\qquad q_0=0.
\]
For each $i$ in order, write $q_i-q_{i-1}$ ones followed by a zero.
Then write $r_i$ in exactly $\lceil\log B\rceil$ bits. When $B=1$
the remainder is zero and requires no bits.

To decode, start with quotient zero. At each step add the number
of ones preceding the next zero to the current quotient. Read the
remainder in the prescribed number of bits. This recovers $a_i$,
even when $a_i=a_{i-1}$. Division by $n$ now gives its two endpoints.
Our target language consists of the string $1$ and all valid
encodings of \YES-instances of \FVS.

\stephead{Length of the encoding.}
The quotients are nondecreasing. Since $a_m<n^2\le mB$, we have
$q_m<m$. Hence all the runs of ones together have length
$\sum_{i=1}^m(q_i-q_{i-1})=q_m<m$. Including the $m$ zeros, the
length after the header is at most
\[
 2m+m\lceil\log B\rceil\le 3m+m\log(1+n^2/m).
\]
We apply this estimate in each of the three cases.

\stephead{A bound on the number of vertices.}
Since $\log(1+x)\le x\log e$ for $x\ge0$ and $m\le n^2$, the
length after the header is $O(n^2)$. This is $o(k^2\log k)$ when
$n=o(k\sqrt{\log k})$.

\stephead{A quadratic number of edges.}
Let $n\le k^{1+\delta}$, where $\delta=\delta(k)\ge0$ tends to
zero, and let $m=O(k^2)$. Since
$1+n^2/m\le k^{2\delta}(1+k^2/m)$, we have
\[
 \begin{aligned}
   m\log(1+n^2/m)
     &\le 2m\delta\log k + m\log(1+k^2/m)\\
     &\le 2m\delta\log k + k^2\log e = o(k^2\log k).
 \end{aligned}
\]
Thus the entire encoding has the desired size.

\stephead{A subquadratic number of edges.}
If $m=o(k^2)$, then $n\le2m$ gives $\log(1+n^2/m)=O(\log k)$.
Hence the length after the header is $O(m\log k)=o(k^2\log k)$.

In all three cases the header takes only $O(\log k)$ bits. The
kernel writes its graph explicitly, and $n\le2m$. Sorting, division,
and writing the encoding therefore take polynomial time in the input
size, even when $k$ is given in binary. This proves the corollary.
\end{proof}

%% file: sections/08-conclusion.tex
\section{Conclusion}\label{sec:conclusion}

We gave two deterministic kernels for \FVS\ with $\softO(k^{5/3})$
vertices, improving the quadratic vertex bound of
Thomass\'e~\cite{thomasse}. Our first kernel has $\softO(k^{7/3})$ edges, whereas the second kernel has $O(k^2)$ edges
which can be encoded using $O(k^2\log k)$ bits. We showed that,
unless $\mathsf{NP}\subseteq\mathsf{coNP}/\mathrm{poly}$, \FVS\
admits neither a deterministic kernel with $o(k^2)$ edges nor a
deterministic compression into $o(k^2\log k)$ bits. Under the same
assumption, we also ruled out deterministic subgraph kernels with
$o(k^2)$ vertices. Furthermore, we showed unconditionally that
replacing a region of feedback vertex number~$r$ may require
$\Omega(r^2)$ vertices even if we allow the budget to increase
by up to~$r/50$. An interesting direction for future research is to determine
whether \FVS\ admits a deterministic kernel with $O(k\sqrt{\log k})$
vertices. Both our constructions allow the output parameter~$k'$ to
exceed~$k$. Iwata~\cite{iwata} gave a kernel for
\FVS\ with at most $2k^2+k$ vertices and $k'\le k$. It would be
interesting to determine whether we can improve this bound to
$O(k^{2-\varepsilon})$ vertices for some constant $\varepsilon>0$
while retaining the guarantee that $k'\le k$.

%% file: sections/history-and-ai-tools.tex
\Needspace{25\baselineskip}
\section*{History of the result and use of AI tools}
\addcontentsline{toc}{section}{History of the result and use of AI tools}

On October~13, 2026, ChatGPT (GPT-6.2 Astra) obtained the original
deterministic $\softO(k^{5/3})$-vertex kernel for \FVS. It encoded
the input as a binary constraint satisfaction problem (CSP),
compressed the CSP to a total domain size of $\softO(k^{5/3})$,
and reduced the resulting CSP back to \FVS. On October~22, 2026, after a preliminary check of the proof, we
emailed Saket Saurabh about this result and our goal of obtaining
a purely combinatorial kernel for \FVS\ with a subquadratic number
of vertices. We thank Saket for suggesting that we investigate
lower bounds and for drawing our attention to the work of Sheng
and Xiao~\cite{shengxiao} on \mbox{$d$-\textsc{Hitting Set}}.
Proposition~2.2 of their paper motivated our use of four-cycles
in the proof of Theorem~\ref{thm:subgraph}.

At our request, GPT-6.2 Astra obtained two lower bounds.
The first showed that, unless
$\mathsf{NP}\subseteq\mathsf{coNP}/\mathrm{poly}$, \FVS\ admits
no deterministic subgraph kernel with $\softO(k^{2-\varepsilon})$
vertices for any fixed $\varepsilon\in(0,2)$. The second showed
unconditionally that replacing a region with feedback vertex
number~$k$ without increasing the budget may require
$\Omega(k^2)$ vertices. GPT-6.2 Astra subsequently strengthened
both bounds and showed how the lower bound for region replacement
depends on the extent to which the budget is allowed to increase
(Appendices~\ref{app:subgraph} and~\ref{app:regions}). 
Our next goal was to obtain a linear-vertex kernel for \FVS.
GPT-6.2 Astra proved that, unless
$\mathsf{NP}\subseteq\mathsf{coNP}/\mathrm{poly}$, \FVS\ admits
no deterministic compression into $o(k^2\log k)$ bits
(Theorem~\ref{thm:bit-compression}). Since a kernel with $O(k)$
vertices can be encoded in $O(k^2)$ bits, this rules out a
deterministic linear-vertex kernel under the same assumption,
even when $k'$ is allowed to exceed~$k$
(Corollary~\ref{cor:kernel-sizes}).

While we were verifying and simplifying our proofs, Koana and
Kumabe~\cite{koanakumabe} independently obtained a subquadratic
vertex kernel for \FVS. Their preprint appeared on Hexagon on
December~17, 2026. On December~20, 2026, with the help of
GPT-6.3 Astra, we obtained a kernel with $\softO(k^{5/3})$
vertices and $O(k^2)$ edges. We present this construction
separately in Appendix~\ref{app:simultaneous}, where we explain
which ideas we drew from the work of Koana and Kumabe.

With the help of ChatGPT, we simplified the arguments and rewrote
the proofs to make them easier to follow and verify. In particular,
we preferred a simpler construction even when this meant allowing
a slightly larger power of $\log k$ in the vertex bound.

%% file: appendices/A-subgraph-kernels.tex
\section{A lower bound for subgraph kernels}\label{app:subgraph}

In this appendix, we prove Theorem~\ref{thm:subgraph}. We also
prove the two lemmas on tables used in the proof of
Theorem~\ref{thm:bit-compression}.

A \emph{subgraph kernel} for \FVS\ is a polynomial-time algorithm
that, given $(G,k)$, returns an equivalent instance $(J,k')$ in which
$J$ is isomorphic to a subgraph of $G$. We allow the algorithm to rename the vertices,
to choose any nonnegative budget $k'$, and even to return the correct
answer \YES\ or \NO\ directly. We count vertices only for outputs
that are graphs. Recall that $\tau(L)$ denotes the minimum size
of a feedback vertex set of $L$.

\defmyproblem[Input:][Question:]{Vertex Cover}
  {A simple undirected graph~$H$ and a nonnegative integer~$k$.}
  {$k$}
  {Is there a set $X\subseteq V(H)$ of size at most~$k$ such that
   every edge of~$H$ has at least one endpoint in~$X$?}

Recall the graph $D(H)$ of Section~\ref{sec:record-rule}, obtained
by replacing each edge of $H$ by a four-cycle. It is bipartite and
every nonempty subgraph has a vertex of degree at most two.
The exchange in Section~\ref{sec:record-rule} gives that
$\tau(D(H))$ is the minimum size of a vertex cover of~$H$.

\FVSSubgraphBound*

\stephead{The role of four-cycles.}
On general inputs there is a simpler obstruction. Suppose a
subgraph kernel returns at most $p(k)$ vertices for an integer-valued
polynomial $p$. Given a \textsc{Vertex Cover} instance with $k<|V(H)|$,
replace each edge of $D(H)$ by a path of length $p(k)+1$. This takes
polynomial time and preserves $\tau$. Indeed, any solution on the
original vertices still works,
and we can replace each deletion inside a path by one of its endpoints
without increasing the size of a solution. Any surviving original
cycle would then give a surviving subdivided cycle. Every cycle in
the subdivided graph has more than $p(k)$ vertices. Hence any graph
returned by the kernel is a forest and gives the answer \YES. We
could decide \textsc{Vertex Cover} in polynomial time, implying
$\mathsf{P}=\mathsf{NP}$~\cite{karp}. Theorem~\ref{thm:subgraph}
applies to $D(H)$ itself, where every edge lies on a four-cycle.

\stephead{The common idea.}
We use the criterion of Section~\ref{sec:record-rule}. Here a row
and a column specify a bit of the table. The third choice in
Theorem~\ref{thm:bit-compression} gave the extra factor of $\log k$.
The use of collisions in Section~\ref{sec:sub-list} is inspired by
Fomin and Golovach~\cite{fomingolovach}.

\input{appendices/A/01-counting-outputs}

\input{appendices/A/02-reading-a-table-entry}

\input{appendices/A/03-short-lists-of-assignments}

\input{appendices/A/04-certifying-unsatisfiability}

%% file: appendices/A/01-counting-outputs.tex
\subsection{Counting the possible outputs}\label{sec:sub-count}

In this section and Section~\ref{sec:sub-table}, suppose that the
algorithm excluded by Theorem~\ref{thm:subgraph} exists. Fix
$n=|V(H)|$ and $n/2\le k\le n$, with $n$ sufficiently large for the
size bound to apply. We associate a record with each output. Equal
records must give the same answer. Isomorphic graphs may give
different records.

\stephead{Counting nondecreasing lists.}
We first give a count that we will also use in
Section~\ref{sec:region-count}. Consider a nondecreasing list of at
most $s$ symbols from $\{1,\ldots,U\}$, where $s,U\ge1$. Repetitions
are allowed. Pad on the left with zeros to obtain
$0\le a_1\le\cdots\le a_s\le U$. Adding the position to each symbol
gives
\[
           1\le a_1+1<a_2+2<\cdots<a_s+s\le U+s.
\]
Thus the list specifies an $s$-element subset of $\{1,\ldots,U+s\}$.
Subtracting the positions and removing zeros recovers the list.
For example, with $s=4$ the list $1,1,3$ gives $0,1,1,3$ and then
the subset $\{1,3,4,7\}$. The number of lists is at most
\begin{equation}\label{eq:list-bound}
             \binom{U+s}{s}\le \bigl(e(1+U/s)\bigr)^s.
\end{equation}
Indeed, $\binom{U+s}{s}(s/U)^s$ is one term in the expansion of
$(1+s/U)^{U+s}$ and $(1+s/U)^U\le e^s$.

\begin{lemma}\label{lem:sub-count}
The records can be computed deterministically in polynomial time.
For fixed $n,k$ as above, the number $R(n,k)$ of distinct records
satisfies
\[
              \log R(n,k)\le \frac{\log(11e)}{20}\,n^2+O(\log n).
\]
\end{lemma}
\begin{proof}
Give the two terminal answers separate records. Otherwise, repeatedly
delete vertices of degree at most one from $J$. Such vertices lie on
no cycle, so these deletions preserve $\tau(J)$. Cap the budget at
the number of remaining vertices.

Consider one remaining connected component. It is bipartite, and in
an embedding into $D(H)$ one side consists entirely of new vertices.
Every vertex on this side now has degree exactly two. We can find a
side with this property just by examining the two sides. If both
qualify, they have the same size by counting edges. Choose either
one, breaking ties by the vertex order in the output. Consequently,
over all components the unchosen sides together have at most $n$
vertices, even though we are given no embedding.

Number the vertices on the unchosen sides from $1$ to $a$ in their
order in the output. For every vertex on a chosen side, record the
unordered pair of numbers of its neighbors. Store $a$, the capped
budget and the sorted list of pairs, retaining repetitions. We can
reconstruct the remaining graph up to isomorphism by adding a new
common neighbor for each occurrence of a pair. Thus the record
determines the answer.

It remains to count the lists. Apply~\eqref{eq:list-bound} with
$s=\lceil n^2/20\rceil$ and $U=\binom n2$. The list has length at
most $s$ since $k\le n$, and $U\le10s$. Hence the logarithm of the
number of lists is at most
$s\log(11e)=(n^2/20)\log(11e)+O(1)$. The two integers $a$ and the
capped budget have polynomially many possible values. Including
them and the terminal answers adds only $O(\log n)$ bits.
\end{proof}

We count the possible records. Writing a record down pair by pair
may cost an extra factor of $\log n$. This causes no problem since
we only compare records for equality.

%% file: appendices/A/02-reading-a-table-entry.tex
\subsection{Reading an entry of a table}\label{sec:sub-table}

Use the circuit $P$, its description length $N$, and the query
\eqref{eq:compression-query} of Section~\ref{sec:record-rule}.
Let $p$ be the least power of two at least $\max\{2,N^2\}$ and put
$M=p^2$. Every $p\times p$ bit table $T$ is legal. For an assignment
$y$, the first $\log p$ bits of $hy$ specify the row and the other
$\log p$ bits specify the column.

\begin{lemma}\label{lem:sub-table}
For fixed $P,h$ we can compute a record $Y(T)$ in deterministic
polynomial time such that equal records give the same answer
to~\eqref{eq:compression-query}. For all sufficiently large $N$, two
different tables have the same record.
\end{lemma}
\begin{proof}
Construct $H$ as in the proof of Theorem~\ref{thm:bit-compression}.
Use the same wire and gate groups, fixing the output of $P$ to one.
Computing the $2\log p$ address bits takes $O(N\log p)$ gates.
This time we have just two address groups, one for
the $p$ rows and one for the $p$ columns. Make each a clique and
join each choice to all wire choices that disagree with one of
its address bits. Finally, join row $u$ to column $v$ precisely
when $T[u,v]=0$. Only these last edges depend on~$T$. The number
$g$ of groups and $n=|V(H)|$ are fixed.

If~\eqref{eq:compression-query} holds, the choices for a witnessing
computation and its address form an independent set of size $g$,
since its row and column are nonadjacent. Conversely, an independent
set of size $g$ meets every group once. It specifies an accepting
computation, and the nonadjacency of its row and column implies
that the addressed bit is one.

Set $k=n-g$. By~\eqref{eq:clique-budget} with $J$ empty, the
answer to~\eqref{eq:compression-query} is \YES\ exactly when
$\tau(D(H))\le k$.
The two address groups alone contribute $2p-2$ to $k$. Since
\[
        n=2p+O(N\log p)=2p+o(p)
        \quad\text{and}\quad 2p-2\le k\le n,
\]
we have $k\ge n/2$ for all sufficiently large $N$. Apply the assumed
kernel to $(D(H),k)$ and use the record of Lemma~\ref{lem:sub-count}
as $Y(T)$. Recall that $M=p^2$. Since $n^2=(4+o(1))M$,
\[
 \log R(n,k)
   \le \frac{\log(11e)}{20}\,n^2+O(\log n)
   =\left(\frac{\log(11e)}5+o(1)\right)M.
\]
The choice of $1/20$ now follows from $11e<32$. Thus the coefficient
of $M$ is strictly less than one for all sufficiently large $N$.
There are $2^M$ tables, so two distinct tables give the same record.
The threshold on $N$ is uniform in $P,h$, although the two tables
may depend on these choices.
\end{proof}

%% file: appendices/A/03-short-lists-of-assignments.tex
\Needspace{11\baselineskip}
\subsection{Keeping a short list of assignments}\label{sec:sub-list}

We now prove the criterion of Section~\ref{sec:record-rule}.
We use only the two record properties with their common threshold
on $N$. Recall that $P$ has $d$ input bits and the table has $M$
entries, where $M$ is polynomially bounded in $N$.

Suppose $y$ is the unique satisfying assignment of $P$. If two
legal tables have the same record and differ at address $j$, then
$hy\ne j$. Indeed, otherwise exactly one table would give the answer
\YES\ to~\eqref{eq:compression-query}. We will use this fact to
discard prefixes of possible assignments. We need only verify a
proposed pair of tables with the same record.

\begin{lemma}\label{lem:sub-list}
Under the above conditions, there is a polynomial-time verifier
that, given $P$ and a certificate of polynomial length, either
rejects or returns a list of at most $M^2$ strings of length $d$.
For every $P$ some certificate passes. If $P$ has a unique satisfying
assignment $y$, every passing certificate gives a list containing $y$.
\end{lemma}
\begin{proof}
Let $N_0$ be the common threshold for the record properties. We can
hardwire $N_0$ into the verifier since it is independent of $P,h$.
If $N<N_0$, try all $2^d\le 2^{N_0}$ assignments. Return the unique
satisfying assignment if it exists and the empty list otherwise.

Suppose $N\ge N_0$. Start with the empty prefix. For $i=1,\ldots,d$,
extend each retained prefix by both bits. Let $S$ be the resulting
set of length-$i$ strings. For a prefix $z\in S$, let $\bar z$
be $z$ followed by $d-i$ zeros. While $|S|>M^2$, do the following.
\begin{enumerate}
\item Read a binary matrix $h$ with $\log M$ rows and $d$ columns.
      Check that its last $d-i$ columns are zero and that
      $\{h\bar z:z\in S\}$ contains all $M$ addresses.
\item Read two different legal tables $T,T'$ and check that
      $Y(T)=Y(T')$ for this $P,h$. Take the first address $j$ in
      lexicographic order where they differ. Discard all $z\in S$
      with $h\bar z=j$.
\end{enumerate}
Reject if any check fails, including the checks of legality and
distinctness. After the last bit return the remaining list.
The first step checks coverage on the \emph{current} set $S$.

\stephead{Discarding at least one prefix.}
We first show that whenever $|S|>M^2$, we can choose a matrix
that maps the prefixes in~$S$ to all $M$ addresses. For this
purpose, we use the idea of universal hashing introduced by
Carter and Wegman~\cite{carterwegman}.
Put $s=|S|>M^2$. Choose the entries of the first $i$ columns
independently and uniformly from $\{0,1\}$. Two distinct prefixes
have the same address with probability $1/M$. In each row, a bit
at a position where the prefixes differ decides whether the two
parities agree. This holds even if one prefix is all zeros.

Let $s_j$ be the number of prefixes mapped to address $j$.
If an address is missing, its count differs from the average $s/M$
by $s/M$. We show that for some matrix even the sum of the squared
differences is smaller than $(s/M)^2$.

The sum $\sum_j s_j^2$ counts ordered pairs of prefixes with the
same address. There are $s$ pairs of a prefix with itself and
$s(s-1)$ other pairs. Since $\sum_j s_j=s$,
\[
 \begin{aligned}
   \mathbb E\sum_j(s_j-s/M)^2
    &=\mathbb E\sum_j s_j^2-s^2/M\\
    &=s+\frac{s(s-1)}M-\frac{s^2}M
      =s(1-1/M)<s.
 \end{aligned}
\]
But a missing address alone contributes $s^2/M^2>s$, since $s>M^2$.
Thus some matrix covers all addresses. For this matrix the second
record property gives two different legal tables with the same
record. Wherever they differ, at least one prefix can be discarded.
Hence some certificate passes.

\stephead{Retaining the unique satisfying assignment.}
Suppose $P$ has a unique satisfying assignment $y$. For its
length-$i$ prefix $z$ we have $h\bar z=hy$, since the remaining
columns are zero. By the observation preceding the lemma, the two
tables agree at $hy$. Hence no passing step discards $z$.
Induction on $i$ shows that $y$ is on the final list.

At each length we start with at most $2M^2$ prefixes and discard
a nonempty set at each step. Thus we need at most $M^2$ steps per
length. Each step reads $d\log M+2M$ bits. The certificate length
is $O(dM^2(d\log M+M))$ and all checks take polynomial time in $N$.
\end{proof}

%% file: appendices/A/04-certifying-unsatisfiability.tex
\subsection{Certifying unsatisfiability}\label{sec:sub-isolation}

If a circuit has a unique satisfying assignment, we can find it
by testing every entry of a passing list in
Lemma~\ref{lem:sub-list}. To handle circuits with several satisfying
assignments, we use the Isolation Lemma to assign weights so that
exactly one satisfying assignment has minimum weight.

\begin{lemma}\label{lem:table-collapse}
Under the two record properties of Section~\ref{sec:record-rule},
$\mathsf{NP}\subseteq\mathsf{coNP}/\mathrm{poly}$.
\end{lemma}
\begin{proof}
Fix a language $L\in\mathsf{NP}$. We give a polynomial-time
verifier for nonmembership in $L$ with one polynomial-length advice
string for all inputs of each length~$r$. If $x\notin L$, some
certificate must be accepted. If $x\in L$, every certificate must
be rejected.

The reduction to Boolean satisfiability~\cite{cook,karp} gives, in
polynomial time, a circuit $C_x$ that is satisfiable if and only if
$x\in L$. Use gates of
fan-in at most two, adding a variable forced to zero if necessary
to ensure at least one input bit. Fix a polynomial bound $n=p(r)\ge2$
on the description lengths and the numbers of input bits of these
circuits for all $x$ of length $r$.

\stephead{One advice string for the inputs of length $r$.}
Let $m\le n$ be the number of input bits of $C_x$. Identify each
assignment $y$ with its set of one positions in $\{1,\ldots,n\}$.
Choose $w_1,\ldots,w_n$ independently and uniformly from
$\{1,\ldots,2n\}$ and put $w(y)=\sum_{j=1}^m w_j y_j$.
If $C_x$ is satisfiable, the Isolation Lemma of Mulmuley, Vazirani,
and Vazirani~\cite[Lemma~1]{mvv} gives probability at least $1/2$
that exactly one satisfying assignment has minimum weight.

\Needspace{8\baselineskip}
We need a single family of weight vectors that works for all
inputs of length~$r$. For this purpose, we fix the random choices
as advice, as in Adleman's proof~\cite{adleman}.
Choose $r+1$ independent vectors. For a fixed $x\in L$ of
length~$r$, the probability that none of them isolates a satisfying
assignment of $C_x$ is at most $2^{-(r+1)}$.
There are at most $2^r$ strings of length $r$ in $L$. By the union
bound, the probability that the family fails for at least one of
them is at most
\[
                    2^r\,2^{-(r+1)}=1/2<1.
\]
Thus one family works for all $x\in L$ of this length, even
though the circuits may have different lengths. Fix it as the
advice for~$r$. Writing each $w_j-1$ takes
$\lceil\log(2n)\rceil$ bits, for a total of
$(r+1)n\lceil\log(2n)\rceil$ bits. Randomness is used only to
prove existence. The verifier receives this fixed family as advice.
It neither guesses the family nor checks its success on other inputs.

\stephead{Trying all possible weights.}
We do not know the minimum weight of a satisfying assignment.
For each advice vector $w$ and each integer $0\le t\le2n^2$,
construct a circuit $P_{w,t}$ that accepts $y$ exactly when
\[
                      C_x(y)=1\quad\text{and}\quad w(y)=t.
\]
This covers every possible weight, including zero, since
$w(y)\le2nm\le2n^2$. For every such circuit guess a certificate
and run the verifier of Lemma~\ref{lem:sub-list}. Reject if any
check fails or if a circuit accepts an entry of its own list.
Accept once all checks pass.

\stephead{Correctness.}
Suppose first that $x\notin L$. No circuit $P_{w,t}$ accepts any
input. For each circuit some certificate passes by
Lemma~\ref{lem:sub-list}. The lists may be nonempty, but none of
their entries can cause rejection. Together these certificates
give an accepting computation.

Conversely, suppose $x\in L$. Some advice vector $w$ isolates
a satisfying assignment $y^*$. Put $t^*=w(y^*)$. The circuit
$P_{w,t^*}$ has $y^*$ as its unique satisfying assignment. Every
passing certificate for this circuit gives a list containing $y^*$.
The circuit accepts $y^*$, so every choice of certificates leads
to rejection.

\stephead{Running time.}
There are $(r+1)(2n^2+1)$ calls. Each circuit needs $O(m\log n)$
additional gates for the sum and the comparison. We apply
Lemma~\ref{lem:sub-list} using each circuit's own description
length, which is polynomial in~$r$. Thus the total certificate
length and verification time are polynomial in~$r$. This proves
$L\in\mathsf{coNP}/\mathrm{poly}$ for every $L\in\mathsf{NP}$.
\end{proof}

\begin{proof}[Proof of Theorem~\ref{thm:subgraph}]
Suppose the stated subgraph kernel exists. Take $M=p^2$ and allow
all tables. Lemma~\ref{lem:sub-table} gives both properties of the
records in Section~\ref{sec:record-rule}. Lemma~\ref{lem:table-collapse}
now gives $\mathsf{NP}\subseteq\mathsf{coNP}/\mathrm{poly}$.
\end{proof}

%% file: appendices/B-region-replacements.tex
\clearpage
\setcounter{theorem}{0}
\section{Lower bounds for replacing a region}\label{app:regions}

In this appendix, we study whether we can replace a region by a
smaller graph without knowing which graph will be attached to it.
We allow new vertices and edges and require the same replacement
to work for every attachment. This requirement also
arises in protrusion replacement~\cite{metakernel}.
We use the terminology of boundaried graphs from Antipov and
Kratsch~\cite[Section~3.1]{antipovkratsch}. In their general
definition of gluing, an edge joining two distinct boundary vertices
appears only once even if it is present in both graphs. We retain
both copies, so that they form a cycle of length two. We also allow
a replacement to omit or identify boundary vertices.
We prove Theorem~\ref{thm:region-bounds} in
Sections~\ref{sec:region-model}--\ref{sec:region-rigid} and
Theorem~\ref{thm:region-bounded} in
Sections~\ref{sec:region-bounded}--\ref{sec:region-count}.
All bounds in this appendix are unconditional.

\input{appendices/B/01-model-and-extreme-cases}

\input{appendices/B/02-three-boundary-vertices}

\input{appendices/B/03-arbitrary-budget-increase}

\input{appendices/B/04-nonincreasing-budget}

\input{appendices/B/05-bounded-budget-increase}
\input{appendices/B/06-private-neighbors}

\input{appendices/B/07-counting-test-answers}

%% file: appendices/B/01-model-and-extreme-cases.tex
\subsection{The model and the two extreme cases}\label{sec:region-model}

Let $G$ be a graph with a set $B$ of named vertices, called its
\emph{boundary}. The other vertices are private. An \emph{exterior}
$F$ contains $B$ and otherwise uses fresh vertices. Write $G\oplus_B F$
for the graph obtained by identifying vertices with the same boundary
name. We retain all edge occurrences. In particular, if $G$ and $F$
each contain an edge between the same two boundary vertices, the two
edges form a cycle in $G\oplus_B F$.

A replacement consists of a finite unweighted multigraph $J$, a map
$\phi$ assigning each $v\in B$ either a vertex of $J$ or the symbol
$\bot$, and an integer $\Delta$. Thus boundary vertices may initially
be omitted or identified. Put $I=\phi(B)\setminus\{\bot\}$. To obtain
$\phi_*F$, delete the omitted boundary vertices from $F$ and identify
the others according to $\phi$, again retaining all edge occurrences.
We require the same $J,\phi,\Delta$ to satisfy
\begin{equation}\label{eq:region}
     \tau(G\oplus_B F)=\Delta+\tau(J\oplus_I\phi_*F)
                       \qquad\text{for every exterior }F.
\end{equation}
For an input budget $\ell$ on the glued graph, the new budget is
$\ell'=\ell-\Delta$. Write $q=\ell'-\ell=-\Delta$ for the change
in the budget. In the size bounds below, $k=\tau(G)$ is the optimum
of the region itself. An ordinary kernel has access to the entire instance and
its budget and need not satisfy~\eqref{eq:region}.

We first recall Theorem~\ref{thm:region-bounds}.

\FVSRegionExtremes*

We prove a slightly stronger statement. In part~1, we can prescribe
any boundary size at least $5k+1$. In both parts, it suffices to
require~\eqref{eq:region} for a fixed collection of $O((|B|+1)^3)$
simple bipartite exteriors, each with $O(|B|+1)$ vertices, depending
only on the named boundary.

%% file: appendices/B/02-three-boundary-vertices.tex
\subsection{Tests on at most three boundary vertices}
\label{sec:region-tests}

A family $\mathcal T$ of triples on a set $B_0$ is \emph{linear}
if distinct triples share at most one vertex. Its incidence graph
has the vertices of $B_0$ and a private vertex $c_T$ for each
$T\in\mathcal T$, adjacent precisely to the members of~$T$.
A pair in $B_0$ is \emph{supported} if some triple contains it.

We use the vertices of $B_0$ to record information. Sometimes we
need a few more boundary vertices to ensure that the optimum is
exactly $k$. At each vertex $v$ of a specified subset of $B_0$ we
may attach a four-cycle
\[
                       v\,x_v\,d_v\,y_v\,v,
\]
where $d_v$ is a new boundary vertex and $x_v,y_v$ are new private
vertices. Use fresh vertices for each such cycle. We may also add
isolated boundary vertices. Denote the resulting region by $G$ and
its full boundary by $B$. The graph is simple and bipartite, with
all vertices of $B$ on one side.

We put $d_v$ on the boundary so that we can delete it when we
want to recover the triples. Indeed, if we keep only boundary
vertices from $B_0$, then $x_v$ and $y_v$ become leaves or
isolated vertices. Thus the added cycles do not affect the tests
we use to recover the triples from the incidence graph.

For a graph $L$ with boundary $B$ and a set $R\subseteq B$, let
$L_R=L-(B\setminus R)$. In particular, we keep all private vertices.
To determine $\tau(L_R)$ by attaching a graph to~$L$, it suffices
to simulate the deletion of $B\setminus R$. The following lemma
allows us to do so.

\begin{lemma}\label{lem:region-pin}
Let $D\subseteq V(L)$. At each $v\in D$ attach one four-cycle whose
other three vertices are fresh and used only on that cycle. The
resulting graph has feedback vertex number $|D|+\tau(L-D)$.
The same formula holds if we attach several such cycles at some
of the vertices of $D$.
\end{lemma}
\begin{proof}
Deleting $D$ leaves $L-D$ and disjoint paths. This gives the upper
bound. For the reverse inequality, choose one attached cycle at each
vertex of $D$. These $|D|$ cycles are pairwise vertex-disjoint and
disjoint from $L-D$. A solution must meet every chosen cycle and
must also meet every cycle in $L-D$. This gives the lower bound.
\end{proof}

The formula holds even if some optimum avoids a root of an attached cycle.

\stephead{The exteriors.}
For each $R\subseteq B$ of size at most three, start with $B$ and
attach one four-cycle at every vertex in $B\setminus R$. For
$R=\{a,b\}$ also take a second exterior with the additional path
$a z b$ through a fresh vertex $z$. Write $L_R+azb$ for the addition
of this path to $L_R$. All the boundary vertices can be placed on
the same side of a bipartition. For $b_0=|B|$, we have
$1+b_0+2\binom{b_0}2+\binom{b_0}3$ exteriors, each on at most
$4b_0+1$ vertices.

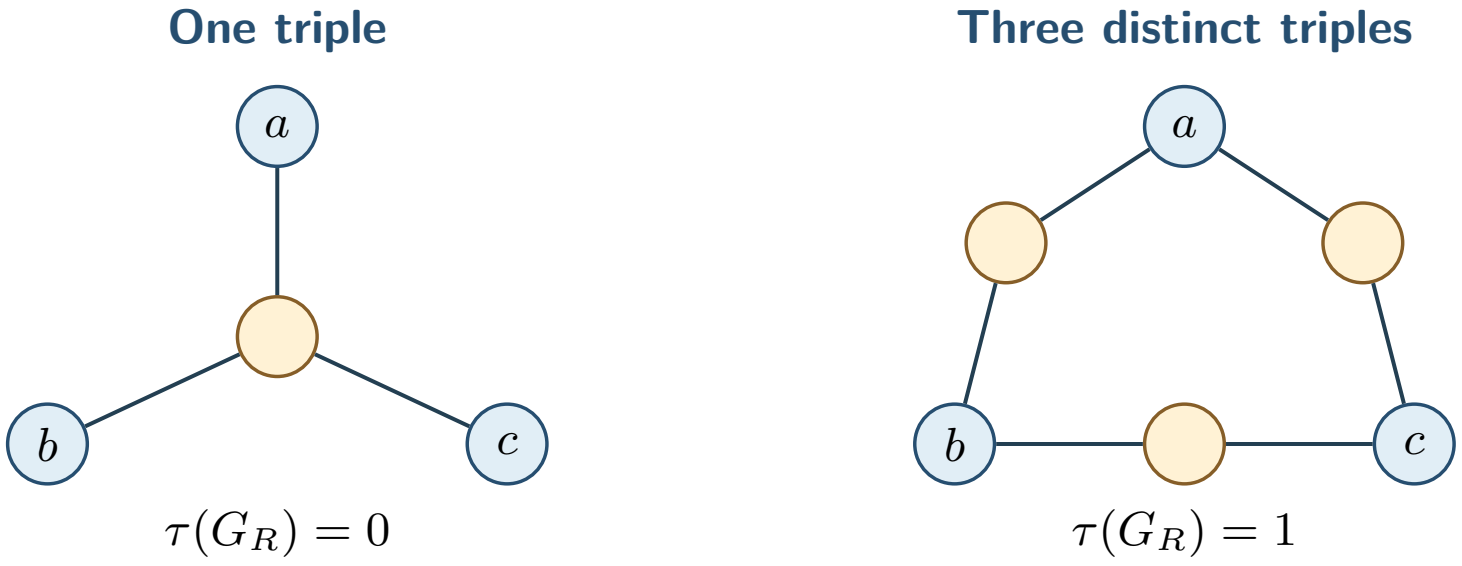
\begin{figure}[tbp]
\centering
\begin{tikzpicture}[x=1cm,y=1cm]
  \foreach \s/\titletext in {0/{One triple},6/{Three distinct triples}}{
    \begin{scope}[xshift=\s cm]
      \node[panel title] at (0,2.73) {\titletext};
      \node[core] (a) at (0,2.1) {$a$};
      \node[core] (b) at (-1.52,0) {$b$};
      \node[core] (c) at (1.52,0) {$c$};
      \ifnum\s=0
        \node[private] (t) at (0,.71) {};
        \draw[edge line] (a)--(t)--(b) (c)--(t);
        \node[font=\small] at (0,-.59) {$\tau(G_R)=0$};
      \else
        \node[private] (u) at (-1.18,1.33) {};
        \node[private] (v) at (1.18,1.33) {};
        \node[private] (w) at (0,0) {};
        \draw[edge line] (a)--(u)--(b)--(w)--(c)--(v)--(a);
        \node[font=\small] at (0,-.59) {$\tau(G_R)=1$};
      \fi
    \end{scope}
  }
\end{tikzpicture}
\caption{In both graphs every pair in $R=\{a,b,c\}$ is supported.
The unlabeled vertices are private. We omit private vertices of
degree at most one. Only the graph on the left comes from a family
containing the triple $\{a,b,c\}$.}\label{fig:region-triples}
\end{figure}

\begin{lemma}\label{lem:region-recover}
Let $G$ be constructed as above, with fixed named sets $B_0\subseteq B$.
Suppose~\eqref{eq:region} holds for the exteriors just described.
Then $\phi$ omits no vertex and is injective. Rename the vertices
of $I$ by their boundary names. Then $q=-\Delta=\tau(J-B)$ and
\begin{align}
     \tau(J_R)&=q+\tau(G_R) && (|R|\le 3),\label{eq:region-small}\\
     \tau(J_R+azb)&=q+\tau(G_R+azb) && (R=\{a,b\}).
                                           \label{eq:region-path}
\end{align}
The answers for sets $R\subseteq B_0$, together with $q$, determine
$\mathcal T$, even when $q>0$.
\end{lemma}
\begin{proof}
\stephead{Recovering the boundary.}
First take $R=\emptyset$. On the source side, $G-B$ consists of
isolated vertices. On the target side, an omitted boundary vertex
leaves a separate path, and images shared by several vertices
receive several cycles at the same root. Lemma~\ref{lem:region-pin}
therefore gives
\[
                  |B|=\Delta+|I|+\tau(J-I).
\]
Now take $R=\{v\}$ for any $v\in B$. Since each private vertex
has at most one edge to $v$ and the private vertices are independent,
$G_{\{v\}}$ is a forest. The source optimum drops to $|B|-1$.
If $v$ were omitted or shared its image with any other boundary vertex,
every vertex of $I$ would still have an attached cycle. The
right-hand side would be unchanged, a contradiction. This proves
the assertion about $\phi$. Since $|I|=|B|$, we have
$q=-\Delta=\tau(J-B)\ge 0$.

\stephead{Recovering the small optima.}
For an arbitrary test, the roots on both sides are now exactly
$B\setminus R$. Apply Lemma~\ref{lem:region-pin} on both sides
of~\eqref{eq:region} and cancel $|B\setminus R|$. This gives
\eqref{eq:region-small} and~\eqref{eq:region-path}, including the
case where the fresh path is present.

\stephead{Recovering the pairs.}
From now on keep only sets $R\subseteq B_0$. Each $d_v$ is absent,
so the added four-cycles cannot supply a path between two remaining
boundary vertices. This restriction is important since $v$ and
$d_v$ themselves have two common neighbors.

Take $R=\{a,b\}\subseteq B_0$. By linearity, $G_R$ is a forest.
It contains a path from $a$ to $b$ precisely when a triple contains
both. In this case adding $azb$ creates a cycle and deleting $z$
breaks it. Otherwise the graph remains a forest.
By~\eqref{eq:region-path}, the pair is supported precisely when
$\tau(J_R+azb)=q+1$.

\Needspace{6\baselineskip}
\stephead{Recovering the triples.}
Consider $R=\{a,b,c\}\subseteq B_0$. An unsupported pair excludes $R$
as a triple. In this case $G_R$ is a forest, since at most two
pairs are joined through private vertices. If all three pairs are
supported, we are in the two cases of~\eqref{eq:bit-read}. Each
pair has a unique common neighbor. The three neighbors coincide
when $R$ is a triple and are distinct otherwise. After omitting
private vertices of degree at most one, we obtain a star or a
six-cycle, respectively, as in Figure~\ref{fig:region-triples}.
Thus~\eqref{eq:region-small} gives $\tau(J_R)=q$ in the first case
and $\tau(J_R)=q+1$ in the second. This recovers every triple.
\end{proof}

%% file: appendices/B/03-arbitrary-budget-increase.tex
\subsection{An arbitrary increase in the budget}\label{sec:region-signed}

We first prove part~1 of Theorem~\ref{thm:region-bounds}.
For \textsc{Independent Set}, Jansen and Wulms~\cite{jansenwulms}
proved lower bounds for protrusion replacement by counting how
many boundaried graphs can be distinguished by attaching other
graphs. For \FVS, we construct
many different triple families on the same named boundary.
By Lemma~\ref{lem:region-recover}, our tests distinguish any two
such families. Hence they cannot have the same replacement graph
with the same boundary names.

\stephead{From a proper edge coloring to triples.}
We use the following construction here and in
Section~\ref{sec:region-bounded}. Let $F$ be a simple graph and
let $P$ be a palette disjoint from $V(F)$. For each edge $uv$ of
color $c$, take the triple $\{u,v,c\}$. If the coloring is proper,
the family is linear. Indeed, a vertex pair occurs at most once,
a vertex and a color occur together at most once, and two colors
never occur together.

Different proper colorings give different triple families, since the
unique triple containing the endpoints of an edge gives its color.

\stephead{Many regions with optimum exactly $k$.}
Take the complete graph on a set $A$ of $k+1$ vertices. Let $P$ be
a set of $3k$ colors and put $B_0=A\cup P$. Color the edges in a
fixed order. At an edge $uv$, at most $k-1$ colors have been used
at each endpoint. We have at least $3k-2(k-1)=k+2$ choices.
With $t=\binom{k+1}2$, this gives at least $(k+2)^t$ different
linear families.

Fix $a_0\in A$. In the incidence graph attach a four-cycle as in
Section~\ref{sec:region-tests} at each vertex of $A\setminus\{a_0\}$,
using the same new names for all families. This adds just one
boundary vertex per cycle. Thus $|B|=(k+1)+3k+k=5k+1$.
For a larger prescribed boundary, add isolated boundary vertices.

The $k$ disjoint cycles give $\tau(G)\ge k$. Conversely, delete
$A\setminus\{a_0\}$. The edges incident to $a_0$ in the complete
graph give paths from $a_0$ to distinct colors through private
vertices, by properness. Every other triple gives a leaf at its
color. Each added cycle leaves a separate path. Thus the remaining
graph is a forest and $\tau(G)=k$.

\stephead{Counting the replacements.}
Put $s=\lfloor\sqrt{t\log k}\rfloor$. Suppose that every family has
a replacement on at most $s$ vertices. By Lemma~\ref{lem:region-recover}
all boundary names are present and distinct. If $s<|B|$, we already
have a contradiction. Otherwise, number the boundary vertices first
in a fixed order, pad with isolated private vertices to order $s$,
and number the remaining vertices arbitrarily.

Keep at most one loop at each vertex and at most two edges between
any two distinct vertices. For any gluing and any deletion set,
a surviving loop or a surviving parallel pair still gives a cycle.
If neither occurs, the surviving edges are unchanged. Thus this
operation preserves the feedback vertex number after every gluing.
Padding has no effect either. The resulting labeled graph determines
$q=\tau(J-B)$ and hence the offset. By Lemma~\ref{lem:region-recover}
it also determines the source family. No description of an additional
map or integer is needed.

There are two choices for each loop and three choices for the
multiplicity of each pair. The number of such graphs is at most
\[
         2^s3^{\binom s2}\le 2^{s^2}\le k^t < (k+2)^t .
\]
This is a contradiction. Some region therefore needs at least
$s+1>\sqrt{\binom{k+1}2\log k}$ vertices. This proves part~1.

%% file: appendices/B/04-nonincreasing-budget.tex
\subsection{When the budget cannot increase}\label{sec:region-rigid}

We now prove part~2 of Theorem~\ref{thm:region-bounds}. The additional
assumption $\Delta\ge 0$ has a direct consequence. Since
$\Delta=-\tau(J-B)$ after renaming, the private part of $J$ is a
forest. We first show that this determines how every triple must be
represented.

\begin{lemma}\label{lem:region-rigid}
Let $G$ be the incidence graph of any linear family of triples.
If a replacement satisfies the tests of
Lemma~\ref{lem:region-recover} and $\Delta\ge 0$, then $\Delta=0$
and $J$ contains a subdivision of $G$ in which each boundary vertex
is mapped to its prescribed image.
\end{lemma}
\begin{proof}
Rename the boundary as in Lemma~\ref{lem:region-recover}.
Since $0\le\tau(J-B)=-\Delta\le0$, we have $\Delta=0$ and $J-B$
is a forest. By~\eqref{eq:region-small}, $J_R$ is a forest whenever
$|R|\le2$.

\stephead{Recovering the supported pairs.}
Contract each tree of $J-B$ to a vertex, keeping all its attachments.
Subdivide each edge with both ends in $B$ once, using a fresh vertex.
These operations preserve acyclicity for every restriction to $R$.
Indeed, the contracted trees are entirely private. If a boundary
edge loses an endpoint, its subdivision vertex is a leaf or an
isolated vertex.

We now have an incidence graph of subsets of $B$, one set for each
vertex outside $B$. Each one-vertex restriction was a forest. Thus
there is no boundary loop and no private tree has two edges to the
same boundary vertex. Since every two-vertex restriction was also a
forest, no pair belongs to two sets. In particular, the additional
path $azb$ creates a cycle in the restriction to $\{a,b\}$ precisely
when a set contains $a,b$. By~\eqref{eq:region-path}, these are
exactly the supported pairs of $G$.

\stephead{Recovering the triples.}
Take three boundary vertices whose three pairs are supported. If
one set contains all three, every other set meets them at most once,
so the restriction is a forest. Otherwise the three pairs use three
distinct sets and we obtain the six-cycle of
Figure~\ref{fig:region-triples}. Applying the same test in $G$ and
using~\eqref{eq:region-small}, we get
\[
  \{R\subseteq B: |R|=3\text{ and some set contains }R\}
       =\mathcal T.
\]
A set of size at least four would give two different triples sharing
a pair, contradicting linearity. Hence the sets of size three are
precisely the members of $\mathcal T$, each occurring once.

\Needspace{7\baselineskip}
\stephead{Constructing the subdivision.}
A vertex inserted on a boundary edge has only two neighbors.
Thus each $T=\{a,b,c\}\in\mathcal T$ comes from a different tree
$U_T$ of $J-B$. In $U_T$ together with its three attachment edges
take the minimal subtree containing $a,b,c$. Its only leaves are
$a,b,c$, so it has a single vertex of
degree three, which is private. Indeed, for a tree with three
leaves the sum of $\deg(v)-2$ over vertices of degree at least
three is one. Map $c_T$ to this vertex and use its
three paths to the leaves for the three edges incident to $c_T$.
For different triples the interiors are disjoint. Including all
boundary vertices, even the isolated ones, gives the claimed
subdivision.
\end{proof}

\stephead{An explicit region for every $k\ge 3$.}
Return to the complete graph construction in
Section~\ref{sec:region-signed}, this time with $B=B_0$ and no
added four-cycles. Use $m=k+\eta$ colors, where $\eta=0$ for odd
$k$ and $\eta=1$ for even $k$. In particular, $m$ is odd. Take
$P=\{c_i:i\in\mathbb Z_m\}$. Let $A=\mathbb Z_m$ when $k$ is even,
and add one vertex $\infty$ when $k$ is odd. Thus $|A|=k+1$.
Color the edges by
\[
    \chi(uv)=c_{(u+v)/2}\quad(u,v\in\mathbb Z_m,\ u\ne v),
          \qquad
    \chi(\infty u)=c_u\quad\text{when $\infty$ is present}.
\]
Division by two is modulo $m$. At a finite vertex $u$, the edges
to the other finite vertices use every color except $c_u$ exactly
once. The edges at $\infty$, when present, use distinct colors.
Hence this is a proper coloring.

The incidence graph has $b_0=2k+1+\eta$ boundary vertices,
$t=\binom{k+1}2$ private vertices and $3t$ edges. Its maximum degree
is $k$. Indeed, a vertex of $A$ has degree $k$, a color class is a
matching, and each private vertex has degree three. Deleting all
but one vertex of $A$ shows $\tau(G)\le k$. Conversely, put
$d=\tau(G)$. Deleting $d$ vertices removes at most $kd$ edges and
leaves a nonempty forest on $b_0+t-d$ vertices. Therefore
\[
    3t-kd\le b_0+t-d-1,
    \qquad
    (k-1)d\ge 2t-b_0+1=k(k-1)-\eta .
\]
Since $k\ge3$ and $\eta\le1$, integrality gives $d\ge k$. Thus
$\tau(G)=k$. Lemma~\ref{lem:region-rigid} now gives
\[
       |V(J)|\ge b_0+t=\frac{k^2+5k+2+2\eta}{2}.
\]
This proves part~2 of Theorem~\ref{thm:region-bounds}. In particular,
even a replacement chosen with unlimited computation cannot save a
single vertex on these regions when the budget cannot increase.

%% file: appendices/B/05-bounded-budget-increase.tex
\subsection{Allowing a small increase in the budget}\label{sec:region-bounded}

In Section~\ref{sec:region-rigid}, we used the fact that $J-B$ is a
forest. Even an increase of one can invalidate this argument. For
example, take the disjoint union of $G$ and a four-cycle on fresh
private vertices. Every exterior now requires exactly one additional
deletion, and $J-B$ contains a cycle.

This motivates us to consider whether a small increase in the
budget always suffices to obtain a subquadratic replacement.
We show that for some regions of feedback vertex number~$k$,
every replacement still requires more than $k^2/50$ vertices
if the budget increases by at most $k/50$.

Recall that $k=\tau(G)$ is the feedback vertex number of the region
and that $q=\ell'-\ell$ is the increase in the budget of the glued
instance. For the regions considered here, Lemma~\ref{lem:region-recover}
gives $q=\tau(J-B)$.

The count in Section~\ref{sec:region-signed} allows a separate
choice for every pair of vertices of $J$. For a graph on
$\Theta(k^2)$ vertices this uses $\Theta(k^4)$ bits. To get a
better estimate, we will use the fact that deleting just $q$
private vertices makes $J-B$ a forest.

\Needspace{13\baselineskip}
We now prove Theorem~\ref{thm:region-bounded}, which we restate below.

\FVSRegionTradeoff*

In fact, we may prescribe any boundary size at least $3k$. It suffices
to require~\eqref{eq:region} for the exteriors of
Section~\ref{sec:region-tests} and three further simple bipartite
exteriors of order $O(|B|)$.

\stephead{Proof idea.}
We construct many regions on a common boundary. For each region,
the answers to the tests specify an edge coloring. We will describe
the same answers using three forests and a few lists of neighbors.
If the replacement is small and $q$ is small, these descriptions
cannot distinguish all our colorings.

\stephead{Constructing the regions.}
Take disjoint sets $A,D,P$ of sizes $a=\lfloor k/2\rfloor$,
$d=\lceil k/2\rceil$, and $k$, respectively. Put $B_0=A\cup D\cup P$,
so $|B_0|=2k$. Properly color the edges of the complete bipartite
graph between $A$ and $D$ using the palette $P$. As in
Section~\ref{sec:region-signed}, an edge and its color give a triple.

We first give a lower bound on the number of proper edge colorings
with colors from~$P$. Write the colors in an $a$ by $d$ table, with
rows indexed by $A$ and columns by $D$. Number the rows and columns
from zero. Fill the table row by row and each row from left to right.
At cell $(i,j)$, at most $i$ colors have been used in its column
and at most $j$ in its row. Thus at least
\[
                       k-i-j\ge d-j
\]
colors are available. Every row gives at least $d!$ choices, so we
obtain at least $(d!)^a$ distinct colorings. Since
$\ln(d!)\ge\int_1^d\ln x\,dx\ge d\ln d-d$ and
$ad=\lfloor k^2/4\rfloor$, we have
\begin{equation}\label{eq:many-regions}
 \log((d!)^a)\ge ad\log(d/e)
      \ge \frac14 k^2\log k-O(k^2).
\end{equation}

At each vertex of $A\cup D$ attach a four-cycle as in
Section~\ref{sec:region-tests}. This gives $|B|=2k+k=3k$.
Use the same boundary names in every region. We can add isolated
boundary vertices to reach any larger prescribed size.
The $k$ disjoint four-cycles give $\tau(G)\ge k$. Deleting $A\cup D$
leaves each original private vertex as a leaf at its color and
each added cycle as a separate path. Hence $\tau(G)=k$.

\stephead{Restricting the boundary to $B_0$.}
By Lemma~\ref{lem:region-recover}, all boundary images are present
and distinct. Rename them, and put $J_0=J-(B\setminus B_0)$.
We retain every private vertex. Thus $J_0-B_0=J-B$ and, for
$R\subseteq B_0$, restricting $J_0$ to $R$ gives exactly $J_R$.
The same holds with the extra path $azb$. These tests on $B_0$
already determine all the triples and hence the entire coloring.
This is why only $2k$ names will enter our count.

\stephead{Three further tests.}
Put $C_1=A$, $C_2=D$ and $C_3=P$. For each $i$ take the exterior
with one four-cycle at every vertex of $B\setminus C_i$.
Every triple meets $C_i$ exactly once. The private vertices of
the added cycles in the region have degree at most one in $G_{C_i}$.
Hence $G_{C_i}$ is a forest. Applying Lemma~\ref{lem:region-pin}
to both sides of~\eqref{eq:region} gives
\begin{equation}\label{eq:three-forests}
           \tau((J_0)_{C_i})=\tau(J_0-B_0)=q
                        \qquad(i=1,2,3).
\end{equation}
We next bound the number of private neighbors needed in a graph
giving the same test answers. In Section~\ref{sec:region-count}
we use this bound and~\eqref{eq:three-forests} to finish the proof.

%% file: appendices/B/06-private-neighbors.tex
\Needspace{12\baselineskip}
\subsection{Bounding the number of private neighbors}
\label{sec:region-degree}

We have to be careful about what we count. For example, take the
disjoint union of $G$ with $q$ looped vertices and any number of
isolated vertices. Add arbitrary edges between these two new sets.
Every solution must delete the looped vertices. Thus all these
choices give the same increase $q$ for every exterior, even though
the extra edges can describe a large amount of information.

\stephead{The tests that determine the coloring.}
Let $L$ be a graph with boundary $B_0$ and $\tau(L-B_0)=q$.
Our test graphs are $L_R$ for $R\subseteq B_0$ with $|R|\le3$,
the graphs $L_{\{a,b\}}+azb$ for pairs in $B_0$, and the three
graphs $L_{C_i}$. Each contains $L-B_0$, so its optimum is at
least~$q$. For each test we retain just one bit telling us whether
the optimum equals~$q$.

For $L=J_0$ these bits determine the coloring. Indeed, a pair is
supported precisely when the test with the extra path has optimum
greater than $q$. If all three pairs of $R$ are supported, $R$ is
a triple precisely when $\tau((J_0)_R)=q$. Both statements follow
from Lemma~\ref{lem:region-recover}.

Fix $n=|V(J)|$. Add isolated private vertices to $J_0$ until it has
$n$ vertices. This preserves $q$ and all the answers. Among all
graphs $H$ on these $n$ vertices, with boundary $B_0$, private
optimum $q$, and the same test answers, choose one with the fewest
edge occurrences. Such a graph exists since the padded $J_0$ is
a candidate. We use $H$ only for counting. It need not be a
replacement for arbitrary exteriors. It has at most one loop at a
vertex and at most two edges between distinct vertices, since
deleting extra copies preserves every test.

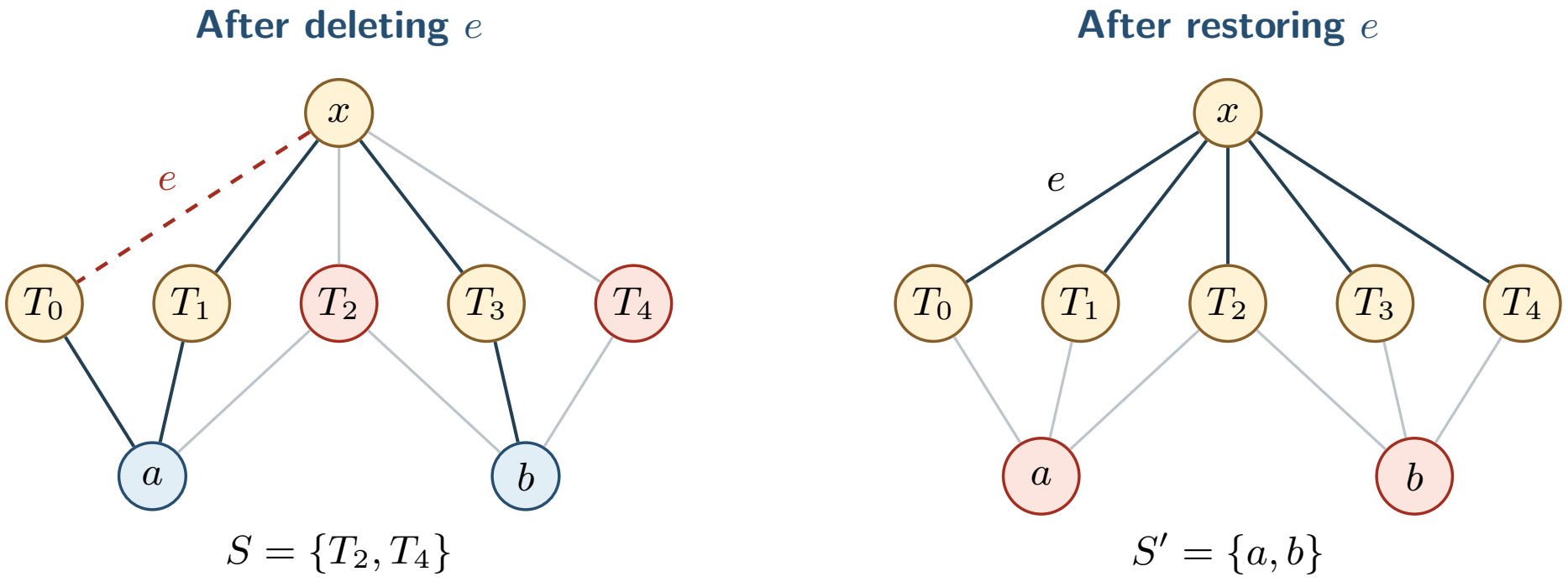
\begin{figure}[!htbp]
\centering
\begin{tikzpicture}[x=1cm,y=1cm]
  \tikzset{inactive/.style={draw=edgeink!30,line width=.6pt},
           dropped/.style={draw=cutink,dashed,line width=.85pt},
           gone/.style={erased,minimum size=17pt},
           piece/.style={private,minimum size=17pt}}
  \foreach \s in {0,7}{
    \begin{scope}[xshift=\s cm]
      \ifnum\s=0
         \node[panel title] at (0,3.53) {After deleting $e$};
      \else
         \node[panel title] at (0,3.53) {After restoring $e$};
      \fi
      \node[private] (x) at (0,2.86) {$x$};
      \foreach \i in {0,...,4}{
        \ifnum\s=0
          \ifnum\i=2
            \node[gone] (t\i) at ({1.16*(\i-2)},1.36) {$T_{\i}$};
          \else\ifnum\i=4
            \node[gone] (t\i) at ({1.16*(\i-2)},1.36) {$T_{\i}$};
          \else
            \node[piece] (t\i) at ({1.16*(\i-2)},1.36) {$T_{\i}$};
          \fi\fi
        \else
          \node[piece] (t\i) at ({1.16*(\i-2)},1.36) {$T_{\i}$};
        \fi
      }
      \ifnum\s=0
        \node[core] (a) at (-1.47,0) {$a$};
        \node[core] (b) at (1.47,0) {$b$};
        \draw[dropped] (x)--node[above left,font=\small,text=cutink]{$e$}(t0);
        \draw[edge line] (t0)--(a)--(t1)--(x)--(t3)--(b);
        \draw[inactive] (x)--(t2)--(a) (t2)--(b)--(t4)--(x);
        \node[font=\small] at (0,-.61) {$S=\{T_2,T_4\}$};
      \else
        \node[gone] (a) at (-1.47,0) {$a$};
        \node[gone] (b) at (1.47,0) {$b$};
        \draw[edge line] (x)--node[above left,font=\small]{$e$}(t0);
        \foreach \i in {1,...,4}\draw[edge line] (x)--(t\i);
        \draw[inactive] (t0)--(a)--(t1) (a)--(t2)--(b)--(t3) (b)--(t4);
        \node[font=\small] at (0,-.61) {$S'=\{a,b\}$};
      \fi
    \end{scope}
  }
\end{tikzpicture}
\caption{Here $Z=W=\{a,b\}$ and the five branches are single
vertices. Just two have all their neighbors in $\{a\}$ apart from
$x$, and likewise for $\{b\}$. Hence $Z$ is minimal. On the left
$e$ is absent. We restore $e,T_2,T_4$ and delete $a,b$ instead.}
\label{fig:region-exchange}
\end{figure}

\begin{lemma}\label{lem:private-degree}
Every private vertex of $H$ has at most $2|B_0|+3q=4k+3q$ distinct
private neighbors other than itself.
\end{lemma}
\begin{proof}
Fix a private vertex $x$. Suppose first that every minimum feedback
vertex set of $H-B_0$ contains $x$. Every solution of size $q$ in
a test graph uses all its deletions on $H-B_0$, so it also contains
$x$. Replace all edges incident to $x$ by one loop at $x$. Every old
solution of size $q$ still works. Conversely, the loop forces every
new solution to delete $x$, after which the two graphs coincide.
This preserves the private optimum and every test answer. Minimality
implies that $x$ had at most one incident edge occurrence.

We may therefore take a minimum feedback vertex set $S_x$ of
$H-B_0$ avoiding $x$. Put $X=B_0\cup S_x$. The graph $H-X$ is a
forest containing $x$. Delete $x$ from this forest and call the
components adjacent to $x$ the \emph{branches} at $x$. Each branch
has exactly one edge to $x$, since two such edges would give a cycle
in $H-X$. We show that there are at most $2|X|$ branches.

\stephead{Choosing an edge to delete.}
Suppose there are more than $2|X|$ branches. For $Z\subseteq X$
let $\mathcal D(Z)$ consist of the branches whose neighbors in $X$
all belong to $Z$. Choose an inclusion-minimal $Z$ satisfying
\[
                         |\mathcal D(Z)|>2|Z|.
\]
Such a set exists since $X$ satisfies the inequality. Take any
$T_0\in\mathcal D(Z)$ and let $e$ be its edge to $x$.
We show that we can remove $e$. The exchange is motivated by
the degree reduction of Thomass\'e~\cite{thomasse} and its use
for boundaried graphs by Antipov and
Kratsch~\cite[Section~4.3, Reduction Rule~12]{antipovkratsch}.

For any nonempty $W\subseteq Z$, minimality gives
\begin{align*}
 |\mathcal D(Z)|-|\mathcal D(Z\setminus W)|
   &\ge 2|Z|+1-2|Z\setminus W|\\
   &=2|W|+1.
\end{align*}
The left side counts branches in $\mathcal D(Z)$ with a neighbor in
$W$. Even after setting aside $T_0$, at least $2|W|$ such branches
remain.
This is the expansion condition used in the degree reduction for
\FVS\ (see Jacob, Majumdar, and Raman~\cite[Section~4.2]{expansion}).
We use the inequality directly.

\stephead{Putting the edge back.}
Fix any test graph, including $H-B_0$ itself, and let $S$ be a
feedback vertex set after removing $e$. If $x\in S$, we may restore
$e$ immediately. Otherwise let $W$ be the vertices of $Z$ that are
present in this test graph and outside $S$.

Suppose $W\ne\varnothing$. Of the at least $2|W|$ branches just
counted other than $T_0$, at most $|W|$ can be disjoint from $S$.
Indeed, choose for each untouched branch one neighbor in $W$.
If two choose the same $z$, the two paths from $x$ to $z$ through
these branches form a cycle avoiding both $S$ and $e$. Hence $S$
intersects at least $|W|$ disjoint branches.

Put $U=\bigcup_{T\in\mathcal D(Z)}V(T)$. We have
$|S\cap U|\ge|W|$, also when $W=\varnothing$. Restore $e$ and all
vertices of $U$, and delete $W$ instead. The new set satisfies
\[
             S'=(S\setminus U)\cup W,\qquad |S'|\le |S|.
\]
Outside $U$ the surviving graph is a subgraph of the forest left by
$S$ after removing $e$. Every vertex of $Z$ is now absent or
deleted. Each restored branch therefore attaches only by its edge
to $x$, including the restored edge $e$ of $T_0$. The extra test
path, if present, is disjoint from $U$. Thus $S'$ is a feedback
vertex set with $e$ present. Figure~\ref{fig:region-exchange}
illustrates the exchange.

Deleting an edge cannot increase the optimum. The reverse inequality
just proved shows that removing $e$ preserves all the test optima,
including $\tau(H-B_0)$. This contradicts minimality. Hence there
are at most $2|X|$ branches. The private neighbors of $x$ consist
of at most $q$ vertices in $S_x$ and one vertex from each branch.
Their number is at most $q+2(|B_0|+q)=4k+3q$.
\end{proof}

\stephead{The role of minimality.}
The following example illustrates why we choose an inclusion-minimal
set~$Z$. Take two paths of length two from $x$ to a boundary vertex $a$
and three from $x$ to another boundary vertex $b$, all with distinct
internal vertices. We have five branches and $X=\{a,b\}$. Deleting
an edge on a path to $a$ destroys the only cycle in the test keeping
just $a$. However, $Z=\{b\}$ already has three branches and is
minimal. Our argument chooses an edge on a path to $b$.

%% file: appendices/B/07-counting-test-answers.tex
\Needspace{14\baselineskip}
\subsection{Counting the possible test answers}\label{sec:region-count}

We now complete the proof of Theorem~\ref{thm:region-bounded}.
It suffices to describe one graph giving the answers of a replacement,
since these answers determine the coloring. We only need to consider
$n=|V(J)|\le k^2$. A larger replacement already satisfies all the
claimed bounds.

\begin{lemma}\label{lem:region-count}
For fixed $k$ and fixed boundary names, the coloring determined by
a replacement with $n\le k^2$ vertices and budget increase $q$ admits
a binary description of length at most
\[
 3n\log(n+1)+q(4k+3q)\log(1+n/k)+O((k+q)^2).
\]
The description includes $n$ and $q$. The constant in the bound
is independent of $n,k,q$.
\end{lemma}
\begin{proof}
Use the graph $H$ chosen in Section~\ref{sec:region-degree}.
Number the $2k$ vertices of $B_0$ first in a common order, then
number the private vertices arbitrarily. Record $n,q$ in a header
of $O(\log k)$ bits, since $0\le q\le n\le k^2$.

\stephead{Three forests.}
For each $i\in\{1,2,3\}$ the class test in~\eqref{eq:three-forests}
gave the answer that the optimum equals $q$. Hence
$\tau(H_{C_i})=\tau(H-B_0)=q$. Choose a feedback vertex set $D_i$
of $H_{C_i}$ of size $q$. Every deletion is private, since we need
all $q$ deletions in $H-B_0$. Put $F_i=H_{C_i}-D_i$.

The three sets $D_i$ may differ. Record each set by one bit per
vertex. Root each tree of $F_i$ and record at each of the $n$
positions the parent or zero for a root or an absent vertex. The
absent vertices are known from $(B_0\setminus C_i)\cup D_i$.
The three forests and the sets together cost
$3n\log(n+1)+O(n)$ bits, including rounding.

\stephead{Edges incident to the boundary.}
Store a loop flag at each vertex. Store the multiplicity, zero, one,
or two, for each pair in $B_0$ and for each pair with one endpoint
in $C_i$ and the other in $D_i$. For $v\in C_i$, every edge from
$v$ to a private vertex outside $D_i$ is already in $F_i$. Thus
$O(n+k^2+kq)$ additional bits account for all boundary edges.

\stephead{Edges between private vertices.}
Each private edge avoiding $D_1$ occurs in $F_1$. For each $x\in D_1$
list its distinct private neighbors other than itself in increasing
order. By Lemma~\ref{lem:private-degree} each list has length at most
$L=4k+3q$. For each of the $q$ lists, use a fixed-length index
from~\eqref{eq:list-bound} and $L$ multiplicity bits, padding as
needed. Since $L\ge k$, the number of bits per list is at most
\[
 \left\lceil\log\binom{n+L}{L}\right\rceil+L
 \le L\log(1+n/k)+O(L).
\]

If an edge occurs in several descriptions, use its recorded
multiplicity just once. We can now recover $H$, the answer to each
test, and hence the coloring. We only count descriptions, so no
efficient procedure for solving the tests is needed. Adding the
three costs and using $n\le k^2$ proves the lemma.
\end{proof}

\begin{proof}[Proof of Theorem~\ref{thm:region-bounded}]
We first choose one region for all budget increases.
Put $\ell_0=\lfloor\log((d!)^a)\rfloor$. There are fewer than
$2^{\ell_0}$ binary strings of length less than $\ell_0$, whereas
we have at least $(d!)^a$ colorings. Every valid description in
Lemma~\ref{lem:region-count} determines just one coloring. Choose
a coloring with no description of length less than $\ell_0$ and
take its region. Since the description includes $n$ and $q$, the
same choice works for all orders and all increases in the budget.

By~\eqref{eq:many-regions} and Lemma~\ref{lem:region-count}, every
replacement of this region with $n\le k^2$ satisfies
\begin{equation}\label{eq:region-tradeoff}
 \frac14 k^2\log k
 \le 3n\log(n+1)+q(4k+3q)\log(1+n/k)+O((k+q)^2).
\end{equation}

\stephead{An increase of at most $k/50$.}
Suppose that $q\le k/50$ and $n\le k^2/50$. Then
$\log(n+1)\le2\log k+O(1)$ and $\log(1+n/k)\le\log k+O(1)$.
Dividing~\eqref{eq:region-tradeoff} by $k^2\log k$ gives
\[
  \frac14\le \frac6{50}+\frac1{50}\left(4+\frac3{50}\right)+o(1)
            =\frac{503}{2500}+o(1).
\]
Since $503/2500<1/4$, this is impossible for sufficiently large $k$.
More generally, for fixed $C,\beta>0$, the same calculation with
$q\le Ck$ and $n\le\beta k^2$ gives
$1/4\le6\beta+C(4+3C)+o(1)$. Thus $q\le Ck$ forces $n>\beta k^2$
whenever $6\beta+C(4+3C)<1/4$ and $k$ is sufficiently large.

\stephead{An increase of at most $k$.}
If $n>k^2/\log k$, we already have $n\ge k^{29/28}$ for
sufficiently large $k$. Otherwise $3n\log(n+1)=O(k^2)$.
Since $q(4k+3q)\le7k^2$, \eqref{eq:region-tradeoff} gives
\[
 \frac14\log k\le 7\log(1+n/k)+O(1).
\]
It follows that $1+n/k\ge c_0 k^{1/28}$ for some absolute constant
$c_0>0$. Thus $n\ge (c_0/2)k^{29/28}$ for sufficiently large $k$.

\stephead{An increase of at most $Ck$.}
Fix $C>0$ and $0<\alpha<1$. If $q\le Ck$ and $n\le k^{1+\alpha}$,
then $3n\log(n+1)=o(k^2\log k)$ and
$\log(1+n/k)\le\alpha\log k+1$. Thus~\eqref{eq:region-tradeoff}
implies
\[
                   \frac14\le\alpha C(4+3C)+o(1).
\]
This is impossible when $\alpha C(4+3C)<1/4$.
\end{proof}

For a positive increase we have bounded the number of vertices.
The subdivision conclusion in Lemma~\ref{lem:region-rigid} uses
the additional assumption that the budget cannot increase.
These arguments concern replacements satisfying~\eqref{eq:region}
for the specified exteriors.

%% file: appendices/C-simultaneous-bounds.tex
\clearpage
\setcounter{theorem}{0}
\setcounter{secnumdepth}{3}
\hypersetup{bookmarksdepth=3}
\section{A subquadratic vertex kernel with a quadratic number of edges}
\label{app:simultaneous}
\setcounter{equation}{0}
\renewcommand{\theequation}{\thesection.\arabic{equation}}
\renewcommand{\theHequation}{simultaneous.\arabic{equation}}

In this appendix, we prove Theorem~\ref{thm:simultaneous}. We
retain the vertex bound of Theorem~\ref{thm:first-kernel} and
reduce the number of edges to $O(k^2)$.

\FVSSimultaneousKernel*

\stephead{Relation to the first construction.}
We obtained the result in this appendix after reading the paper of
Koana and Kumabe~\cite[Sections~3--5]{koanakumabe}. We use their
ideas of counting pairs of neighbors, checking whether a graph on
conditionally present vertices is a forest, and storing information
about a block at several positions. As in Koana and
Kumabe~\cite[Section~3.1]{koanakumabe}, the two attachments may
have the same owner. For a fixed pair of owners, their construction
counts each tree at most once. At each ordinary tree
(Section~\ref{sec:joint-marking}), we count every unordered pair of
distinct attachments with these owners. For example, an ordinary
tree with owners $a,a,c$, where $a\ne c$, contributes two to the
multiplicity of $ac$. We use a greedy rule to store each multiplicity
at a single tree. To read the
tables, we check an answer by taking XORs of successively shorter
lists. Each requested block is returned in exactly one pass.
We developed the first proof, in Sections~\ref{sec:labels}--\ref{sec:checking},
independently of their work.

\input{appendices/C/01-what-to-check}

\input{appendices/C/02-cutting-the-forest}

\input{appendices/C/03-counting-pairs}

\input{appendices/C/04-checking-for-cycles}

\input{appendices/C/05-constructing-the-graph}

\input{appendices/C/06-one-clause-per-digit}

\input{appendices/C/07-choosing-boxes}

\input{appendices/C/08-missing-digits}

\input{appendices/C/09-reading-requested-blocks}

\input{appendices/C/10-small-feedback-vertex-set}

%% file: appendices/C/01-what-to-check.tex
\subsection{Identifying the trees we can leave out}\label{sec:joint-start}

Let $(G,k)$ be the input instance. We want to decide whether there is
a set $X$ of at most $k$ vertices such that $G-X$ is a forest.
Suppose that we have a feedback vertex set $B$ of size $O(k)$.
Consider a tree of $G-B$ that is disjoint from $X$. If at most one
edge joins the tree to $B\setminus X$, no cycle of $G-X$ can use a
vertex of the tree. We would like to leave such trees out of the
graph in which we check for cycles. For this purpose, we need to
verify that each tree we leave out has at most one edge to
$B\setminus X$.

Let $r$ be the number of edges joining such a tree to $B\setminus X$.
Since $\binom r2=0$ if and only if $r\le1$, it suffices to count
pairs of distinct edges. The two edges may have the same endpoint
in~$B$. Moreover, different pairs of edges may give the same pair
of endpoints in~$B$. We therefore carry out two checks. We first
check that we have accounted for every relevant pair of endpoints.
We then check that we have counted all occurrences of these pairs.
For the first check, we use one bit per possible pair of endpoints.
For the second, we store the multiplicity of each pair only once.

There is a second difficulty. We have to make the description of
every tree available, since we do not know~$X$. We store the
descriptions in the edges of the output graph. We reserve space for
the answers to the requests made by a solution.

\stephead{Our choice of the block size.}
Suppose a block holds $b$ entries. Storing a quadratic number of
entries requires $O(k^2/b)$ blocks. We will read $O(k)$ blocks of
tree descriptions. Each tree that requires inspection accounts for
at most $b$ marked pairs of owners, so we may also need $O(kb)$
blocks of $b$ bits each. As in the first proof, we balance $k^2/b$
and $kb^2$. We round $b$ slightly differently here. Let $b$ be the least positive
integer power of~$32$ for which $b^3\ge 256k$. Put $L=\log_2 b$.
Then $L/5$ is an integer, $b=\Theta(k^{1/3})$, and our target is
$\softO(b^5)$ vertices and $O(b^6)$ edges. The factor $256$ leaves
room for the request bounds in Section~\ref{sec:joint-schedule}.

We may assume that $k$ is sufficiently large and $k<|V(G)|$.
For bounded $k$, try all sets of at most $k$ vertices. If
$k\ge |V(G)|$, take all vertices. Whenever we decide an instance,
we return the empty graph for \YES\ or a triangle for \NO, with
budget zero. In the \YES\ case we retain a solution.

\Needspace{9\baselineskip}
\stephead{How we describe the kernel.}
We use bits to specify the choices, Boolean gates to check conditions,
and a graph in which each vertex has a bit indicating whether it is
present. We require that the graph induced by the present vertices
be a forest. We prove the following accounting rule in
Section~\ref{sec:joint-graph}.

\begin{itemize}
\item A bit, a gate, or a possible vertex of the graph costs $O(1)$
      vertices and edges.
\item A binary clause on existing bits or an edge with fixed
      endpoints costs $O(1)$ edges and no new vertices.
\end{itemize}

The kernelization algorithm writes down all these tests
deterministically. The choices describe a possible solution of the
output instance. A word consists of $O(\log k)$ bits, enough for
every name or count used in the tests. We use enough bits to hold
the full result of every arithmetic operation. The larger integers
in Section~\ref{sec:joint-greedy} are used only by the algorithm
constructing the kernel.

We first give the graph argument assuming the following lemma.
A block is a consecutive list of entries of a fixed table. A request
bit equal to one means that we want to read the block. We return
its index and length in bits along with its contents. This convention
also covers empty blocks.

\begin{lemma}[Reading a table]\label{lem:joint-table}
Suppose that a fixed table has $O(b^5)$ blocks, with one request bit
per block. For either of the following two tables, we can check the
request bound and return each requested block exactly once with its
index.
\begin{center}
\normalfont
\begin{tabular}{@{}llr@{}}
\toprule
Table & Size of a block & Maximum number of requests\\
\midrule
Pairs & $O(b)$ bits  & $5kb$\\
Trees & $O(b)$ words & $5k$\\
\bottomrule
\end{tabular}
\end{center}
For every allowed set of requests there are choices passing the
tests. For any choices passing the tests all answers are correct.
The tests use $\softO(b^5)$ bits and gates and $O(b^6)$ additional
binary clauses. We can construct them deterministically in time
polynomial in~$b$ and the size of the table.
\end{lemma}

The distinction between a bit and a word is important here. The tree
table may contain $O(k^2\log k)$ bits. Spending one edge on each bit
would already exceed the edge bound. We prove
Lemma~\ref{lem:joint-table} in
Sections~\ref{sec:joint-digit}--\ref{sec:joint-passes}.

%% file: appendices/C/02-cutting-the-forest.tex
\subsection{Cutting the forest into small trees}\label{sec:joint-cut}

By Lemma~\ref{lem:joint-prep} in Section~\ref{sec:joint-prep}, we
may either decide the instance or obtain a loopless multigraph,
again denoted by $G$, a remaining budget $t\le k$, and a feedback
vertex set $B$ such that
\[
       |V(G)|+|E(G)|=O(k^2),\qquad |B|\le 4t .
\]
We number the vertices and the edge occurrences consecutively in
separate lists and retain the inverse maps for lifting a solution.

We use the following observation several times. Suppose that in a
bipartite forest each of $j$ vertices on one side has at least two
edges to the other side~$U$. Retaining just these vertices and their
edges to $U$, we get $2j\le j+|U|$. Thus $j\le |U|$.

We may first contract vertex-disjoint trees, since these contractions
preserve $\rho$ and hence acyclicity by Section~\ref{sec:preliminaries}.

\subsubsection{A small boundary}\label{sec:joint-boundary}

Apply the bottom-up procedure of Section~\ref{sec:core} to the
forest $G-B$, using the fixed weight $1+\deg_G(v)$. Let $S$ be
the set of vertices moved out of the forest. Every such move
accounts for more than $b$ units of weight, and the sets of units
are disjoint. Hence
\[
       |S|\le (|V(G)|+2|E(G)|)/b=O(k^2/b)=O(b^5).
\]
Put $K=B\cup S$. By the same argument as in~\eqref{eq:weight},
each tree $T$ of $G-K$, together with its attachments, has a
description of $O(b)$ words. As before, the endpoint in $K$ of
an attachment is its \emph{owner}. Discard trees with no attachment
to $K$. They can be put back as separate components without using
any deletion budget.

\subsubsection{Assigning centers to trees}
\label{sec:joint-marking}

First give a separate vertex, called a \emph{center}, to each tree
with at least two attachments to $S$. There are at most $|S|$ such
trees. To see this, contract them in the forest $G-B$ and retain just
their edges to~$S$.

Two distinct attachments of a tree to $B$ give a pair $ac$ of
owners. Write $a\le c$ in a fixed order on~$B$. We allow $a=c$.
A pair can occur several times at one tree and at several trees.
A single tree can give rise to $\Theta(b^2)$ distinct pairs, although
we can afford to store only $O(b)$ words with the tree. To respect
this bound, we mark at most $b$ pairs at each tree. We will use
these marks to decide where to store the multiplicities.

\stephead{Marking the pairs.}
Process the trees without a center in a fixed order. At a tree $T$,
list in lexicographic order the \emph{distinct} owner pairs occurring
there. Skip the pairs already marked. Mark the first $b$ remaining
pairs at $T$, or all of them if fewer remain. If we make $b$ marks
at $T$, give $T$ a center.

Call a tree with a center \emph{special} and any other tree
\emph{ordinary}. We have two useful properties.
\begin{enumerate}
\item Every pair occurring at an ordinary tree has exactly one mark
      somewhere. Indeed, when processing an ordinary tree we marked
      every pair there that still needed a mark. A mark made earlier
      may be at a special tree.
\item Every center given in this step accounts for $b$ distinct
      pairs. Since no pair is marked twice, the total number of
      special trees, including those with two or more attachments
      to $S$, is at most
      \[
          |S|+\frac{1}{b}\binom{|B|+1}{2}=O(b^5).
      \]
\end{enumerate}

\subsubsection{Storing the multiplicities and the tree records}\label{sec:joint-records}

In a second scan count, for each $ac$, the unordered pairs of
distinct attachments with owners $a,c$ at the same \emph{ordinary}
tree, summed over all ordinary trees. Denote this number by
$\mu_{ac}$. For example, three attachments to $a$ at one ordinary
tree contribute three to $\mu_{aa}$.

Put $P=\{ac:\mu_{ac}>0\}$. At the unique mark of each $ac\in P$
store the triple $(a,c,\mu_{ac})$. Discard the other marks and
keep all centers already chosen. Thus we count occurrences only
at ordinary trees, whereas a triple may be stored at either kind
of tree. Each scan enumerates $O(k^2b)$ pairs of occurrences,
since each attachment has at most $b$ partners. In particular,
every multiplicity fits in a word.

Give each tree one header with its name and type. List its internal
edges, attachments, and stored triples, with the entry type and
tree name on every entry. For the edges use the entering-edge
convention of Section~\ref{sec:blocks}. This time all the edges
of a tree and all its attachments stay together. The head of each
directed record declares one private vertex. We need no separate
list of vertices. We use the same constant number of words for
every entry, including the header, padding shorter entries with
zeros. Thus the positions of the entries in a block are fixed.
The recorded length of a returned block tells us which positions
are used. With at most $b$ triples per tree, a tree record
takes $O(b)$ words. There is one header per tree, one entry per
listed edge and one triple per pair in $P$, giving $O(k^2)$ words
in all.

Give each special tree a block of its own. An ordinary tree has
either no attachment to $S$ or exactly one. Make one list for each
possible owner $s\in S$ of this attachment and one more list for
trees with no such attachment. Within a list, add whole records to a
block until its length reaches at least $b$ words. Then start a new
block. The last record adds only $O(b)$ words. Each list has at most
one short final block. Hence the total number of blocks is
\[
        O(b^5)+O(k^2/b)+O(|S|+1)=O(b^5).
\]
These blocks form the tree table. Give each block a request bit.
We call the block \emph{open} if its bit is one and \emph{closed}
otherwise. The type of a block and its common owner in $S$, if
any, are known when we construct the kernel.

%% file: appendices/C/03-counting-pairs.tex
\subsection{Counting pairs and their occurrences}
\label{sec:joint-count}

We allow at most $5k$ open blocks. For each open block we read its
contents using Lemma~\ref{lem:joint-table} and copy all its trees.
Let $\mathcal M$ be the family of copied trees. Choose at most $t$
vertices for deletion from $K$ and the copies together. The names in
the records identify a set $X$ of vertices of~$G$. Put
$U=B\setminus X$.

For every tree $T$ of $G-K$, let $r_T$ be the number of
\emph{original} attachments of $T$ to $U$. We count such an
attachment even when its endpoint in $T$ belongs to $X$. Thus,
once we know $U$, we know which attachments to count, irrespective
of the deletions inside the trees.

\subsubsection{Bounding the number of blocks we need to open}
\label{sec:joint-open}

Suppose $X$ is a feedback vertex set of $G$ of size at most~$t$.
Open the block of every tree that $X$ intersects and of every tree
disjoint from $X$ with $r_T\ge2$. Apply both rules to special
as well as ordinary trees.

$X$ intersects at most $t$ trees. Contract the trees of the second kind
in the forest $G-X$ and retain just their edges to~$U$. By the
observation in Section~\ref{sec:joint-cut}, there are at most
$|U|$ such trees. Thus the number of trees requiring us to open a
block, and hence also the number of blocks we open, is at most
\[
                     t+|U|\le5t\le5k.
\]
We copy all other trees in these blocks as well.

\stephead{Marks stored at special trees.}
A special tree may store the only mark of a pair that occurs at
an ordinary tree. This explains why we also open the block of a
special tree disjoint from $X$ with $r_T\ge2$. To see this,
suppose the first tree consists of one vertex adjacent to $b-1$
distinct owners in $B$, numbered from zero. The next tree has one
vertex adjacent to just $0$ and $1$. Neither has an attachment to
$S$. For $b\ge5$ the first tree receives $b$ marks, including the
pair $0,1$, and becomes special. The second is ordinary. Deleting
the second private vertex leaves a star on the first tree and
its owners. Opening only the tree that $X$ intersects would miss the
mark of $0,1$. The second rule opens the first tree as well.

In the reverse direction, we need to verify that every closed
ordinary tree has at most one attachment to~$U$. We now show how
to do so without reading the records of these trees.

\subsubsection{Accounting for all live pairs and their occurrences}
\label{sec:joint-counts}

Call $ac\in P$ \emph{live} if $a,c\in U$. Let $P_U$ be the set of
live pairs. Let $Q$ consist of the live pairs whose stored triples
occur in \emph{any} copied tree, including a special tree. Write
$\mathcal O$ for the set of ordinary trees. Check
\begin{equation}\label{eq:joint-open}
 \boxed{\quad |Q|=|P_U|
   \qquad\text{and}\qquad
   \sum_{T\in\mathcal M\cap\mathcal O}\binom{r_T}{2}
      =\sum_{ac\in Q}\mu_{ac}.\quad}
\end{equation}

\Needspace{8\baselineskip}
\stephead{Correctness of the two checks.}
Since $Q\subseteq P_U$ and each mark is unique, the first equality
gives $Q=P_U$. Count the pairs of distinct attachments to $U$ at
ordinary trees first by their owners and then by their tree.
Including pairs with the same owner, we get
\[
        \sum_{ac\in P_U}\mu_{ac}
               =\sum_{T\in\mathcal O}\binom{r_T}{2}.
\]
By the second equality in~\eqref{eq:joint-open}, the copied
ordinary trees already account for the entire sum. Each omitted
term is nonnegative, so $\binom{r_T}{2}=0$ for every closed
ordinary tree. Thus $r_T\le1$ for each such tree.

Conversely, each live mark is witnessed at its tree by two
attachments to $U$. Hence this tree has $r_T\ge2$, even if it is
special and even if a private endpoint is deleted. The openings
of Section~\ref{sec:joint-open} therefore include every live mark
and every positive binomial term. Both equalities follow.

\stephead{The need for both counts.}
The following example shows that neither equality alone suffices.
Let $T_1,T_2$ be the only ordinary trees, with lists of owners in
$B$ given by $a,a,c$ and $a,c$, respectively. Suppose only $T_2$
has an attachment to $S$, so the trees lie in different blocks.
Process $T_1$ first. It gets both marks, since $b>2$. Then
$\mu_{aa}=1$ and $\mu_{ac}=3$. Suppose both $a$ and $c$ survive.
\begin{itemize}
\item If we copy neither tree, both sums in the second equality
      are zero. The first equality detects the two missing marks.
\item If we copy only $T_1$, we see both marks, so the first
      equality holds. The second detects the missing occurrence,
      since $\binom32=3<1+3$.
\end{itemize}
If only $a$ survives, copying $T_1$ gives the one live mark and
its one occurrence. Both equalities hold. We still have to check
for cycles.

\subsubsection{Counting the live pairs}
\label{sec:joint-pair}

We know $P$ in advance and learn $U$ from the deletions. In a
$B\times B$ bit table put a one at $(a,c)$ if and only if $a\le c$
and $ac\in P$. Splitting each row into blocks of $b$ bits and
padding with zeros gives $O(|B|^2/b+|B|)=O(b^5)$ blocks.

Let $\delta_a$ indicate the deletion of $a\in B$. For a block $I$
in row $a$ with request bit $q_I$, compute $g_I=\delta_a\lor q_I$
once. For each one in column $c$ of this block, require
\begin{equation}\label{eq:joint-pair}
                             g_I\lor\delta_c.
\end{equation}
If both owners survive, the block must be requested, including
when $a=c$. Recover each returned block's row and column range
from its index and count just the ones with both owners in~$U$.
By Lemma~\ref{lem:joint-table} each requested block occurs once,
so the count is $|P_U|$ even if we request extra blocks.

For a solution, each live mark is on one of the at most $5k$ trees
that require an opening in Section~\ref{sec:joint-open}. Each of
these trees has at most $b$ marks. Thus $|P_U|\le5kb$, and it
suffices to request just the blocks containing a live one.

%% file: appendices/C/04-checking-for-cycles.tex
\subsection{The graph in which we check for cycles}\label{sec:joint-cycle}

A closed ordinary tree has at most one attachment to $U$, but
it may still have an attachment to $S$.

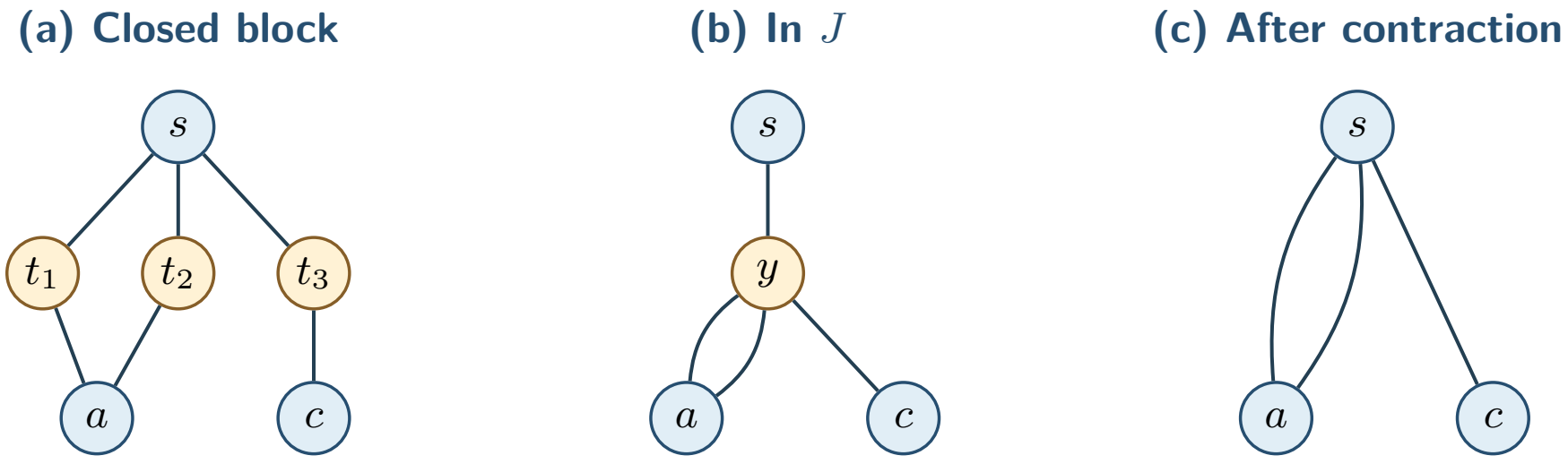
\begin{figure}[!htbp]
\centering
\begin{tikzpicture}[x=1cm,y=1cm]
  \begin{scope}
    \node[panel title] at (0,2.85) {(a) Closed block};
    \node[core] (s) at (0,2.15) {$s$};
    \node[private] (t1) at (-1,1.07) {$t_1$};
    \node[private] (t2) at (0,1.07) {$t_2$};
    \node[private] (t3) at (1,1.07) {$t_3$};
    \node[core] (a) at (-.6,0) {$a$};
    \node[core] (c) at (1,0) {$c$};
    \draw[edge line] (s)--(t1)--(a)--(t2)--(s)--(t3)--(c);
  \end{scope}
  \begin{scope}[xshift=4.35cm]
    \node[panel title] at (0,2.85) {(b) In $J$};
    \node[core] (s1) at (0,2.15) {$s$};
    \node[private] (y) at (0,1.07) {$y$};
    \node[core] (a1) at (-.6,0) {$a$};
    \node[core] (c1) at (1,0) {$c$};
    \draw[edge line] (s1)--(y)--(c1);
    \draw[edge line] (y) to[bend left=24] (a1);
    \draw[edge line] (y) to[bend right=24] (a1);
  \end{scope}
  \begin{scope}[xshift=8.7cm]
    \node[panel title] at (0,2.85) {(c) After contraction};
    \node[core] (s2) at (0,2.15) {$s$};
    \node[core] (a2) at (-.6,0) {$a$};
    \node[core] (c2) at (1,0) {$c$};
    \draw[edge line] (s2)--(c2);
    \draw[edge line] (s2) to[bend left=20] (a2);
    \draw[edge line] (s2) to[bend right=20] (a2);
  \end{scope}
\end{tikzpicture}
\caption{Three ordinary trees, each consisting of one vertex, have
the same owner $s\in S$. Only surviving attachments are shown.
Contracting the three edges at $s$ in (a) or the edge $sy$ in (b)
gives (c). The two edges to $a$ preserve the cycle through $t_1$
and $t_2$.}\label{fig:joint-contract}
\end{figure}

Start $J$ with the subgraph of $G-X$ induced by the surviving
vertices of $K$ and of all copied trees. For each closed block
proceed as follows.
\begin{enumerate}
\item For a special tree, join its center to the surviving owner
      of each attachment, once per occurrence.
\item For an ordinary block with no surviving owner in $S$, add
      nothing.
\item If the common owner $s\in S$ of an ordinary block survives,
      add a vertex $y$ and the edge $sy$. For each attachment to
      $U$, join $y$ to its owner, once per occurrence.
\end{enumerate}
As Figure~\ref{fig:joint-contract} shows, different trees in the
third case can have the same owner in~$U$.

\Needspace{5\baselineskip}
\stephead{Claim.}
For choices satisfying~\eqref{eq:joint-open}, the graph $J$ is a
forest if and only if $G-X$ is a forest.
\begin{proof}
No vertex of a closed tree is deleted. We compare the operations
above with operations on $G-X$, using the quantity $\rho$ defined
in Section~\ref{sec:preliminaries}.

In the first case, contract the edges of the special tree. Its
remaining attachments give exactly the incidences of its center
in $J$. In the second case, each tree of the block has at most
one surviving attachment by~\eqref{eq:joint-open}. We can remove
it by successively deleting leaves and isolated vertices. Deleting
a leaf removes one vertex and one edge. Deleting an isolated vertex
decreases the numbers of vertices and components by one each.
Hence these operations, like the contractions, preserve $\rho$.

In the third case, contract each tree in the block together with
its unique edge to~$s$. Each attachment to $U$ now gives an edge
from $s$ to its owner. We get precisely these edges by contracting
$sy$ in $J$. If two attachments give parallel edges, we keep both
occurrences in the comparison. These operations agree on $K$ and
can be performed for all closed blocks. Thus $\rho(J)=\rho(G-X)$,
proving the claim.
\end{proof}

\stephead{From a solution to passing choices.}
Let $X$ be a feedback vertex set of $G$ of size at most~$t$. Open
the blocks specified in Section~\ref{sec:joint-open} and request the
pair blocks specified in Section~\ref{sec:joint-pair}. Both request
bounds hold. By Lemma~\ref{lem:joint-table} we can obtain all these
records. Delete the vertices of $X$ at their positions in $K$ and
the copies. Both equalities in~\eqref{eq:joint-open} hold by
Section~\ref{sec:joint-counts}, and the claim implies that $J$ is
a forest.

\stephead{From passing choices to a solution.}
Read the chosen deletions. All copies have distinct original vertex
names and all closed trees are intact. We obtain a set $X$ of at
most $t$ vertices. Lemma~\ref{lem:joint-table} and
\eqref{eq:joint-pair} give the correct value of $|P_U|$. The
copied records give $Q$, its multiplicities and the binomial terms
of the copied ordinary trees. Thus~\eqref{eq:joint-open} holds for
the recovered set $X$. Since the test requires $J$ to be a forest,
the claim gives that $G-X$ is a forest.

%% file: appendices/C/05-constructing-the-graph.tex
\subsection{From the tests to one simple graph}\label{sec:joint-graph}

We now implement the tests described so far. Two issues arise.
Some edges of $J$ have endpoints whose names we learn only after
reading a table. Also, we must check that the vertices declared
present induce a forest. We explain how to deal with both issues
while paying only a constant number of edges for each binary clause.

For the lookups and the realization of a permutation by disjoint
paths, we follow Koana and Kumabe~\cite[Lemma~6]{koanakumabe}.
Here we route both entries of an edge even if an endpoint is deleted.

\subsubsection{Sorting records and looking up names}\label{sec:joint-sort}

Recall the switch network of Section~\ref{sec:sorting}. For $n\ge 2$
records we can realize any permutation with $O(n\log n)$ switches.
One bit controls all fields of both records at a switch. To sort,
choose the switch bits and check the output order on consecutive
records. The switches ensure that every input record occurs exactly
once at the output, even when several keys coincide.

We use a validity bit to place unused positions last. To
\emph{compact} a list into $q$ positions, put valid records first
and check that at most $q$ are valid. Keep the first $q$ positions,
with invalid padding as needed. Thus compaction cannot discard a
valid record.

To look up several names, sort the value records and the queries
together by name, placing a value before the queries for its name.
Check that each queried name has exactly one value and pass that
value to every query in the group. Now run the switches backward
with the same settings. Since each switch is its own inverse, each
query receives its answer in its original position, even when many
queries have the same name. We ignore invalid records throughout.
A scan of a sorted list also allows us to sum entries with the same
tree name. For records of a constant number of words, a switch or a
comparison costs $O(\log k)$ gates, and ordinary arithmetic on a
constant number of words costs $\log^{O(1)} k$ gates.

\subsubsection{Fixed edges and edges specified by names}
\label{sec:joint-routing}

\stephead{Fixed endpoints.}
Give each vertex of $K$ its survival bit. A special center is
present precisely when its block is closed. A vertex $y$ in the
third case of Section~\ref{sec:joint-cycle} is present precisely
when its block is closed and its owner $s$ survives. All possible
edges inside $K$ and at these centers and vertices $y$ have fixed
endpoints. Place them between the corresponding vertices. The
presence bits of their endpoints determine which edges remain.

If two or more fixed edges have the same endpoints, forbid
simultaneous presence of the endpoints by one binary clause and
omit all these parallel edges. This is valid since two parallel
edges already form a cycle. A loop would forbid its endpoint.

\stephead{Endpoints given by names.}
Consider a copied edge, possibly an attachment. If one of its
endpoints is deleted, we can let that end of the edge become a
leaf. This avoids looking up two survival bits before placing
each edge. We describe how to do this for all copied edges at once.

Give each vertex of $K$ a permanent entry declaring its name and
its deletion bit, the complement of its survival bit. Reserve two
entries for each possible edge position in the returned blocks.
A listed edge gives two valid entries, one for each endpoint,
even if one or both endpoints are deleted. Both entries of an
unused position are invalid.

It remains to specify the declaration of each copied vertex.
Since we copy its tree in full, exactly one of the copied edges
enters the vertex. Use the entry for the head of this edge as its
declaration and specify its deletion bit there. Charge each
deletion once, at its valid declaration, and require the sum
to be at most~$t$. Sort the valid entries by name, with
declarations first within a name.
Require exactly one declaration per name and pass its deletion
bit to all entries with that name.

\stephead{Following a record through the switches.}
We realize the permutation of the entries by disjoint paths.
Give each switch four distinct vertices, two inputs and two
outputs, all always present. Join each input to each output
through a fresh middle vertex. Use the \emph{same bit} that
permutes the records to make either the two straight middle
vertices or the two crossed middle vertices present. Connect
successive switches along the wires. Even on a wire with no
switch, use distinct input and output vertices joined by an edge.

Make the following joins.
\begin{enumerate}
\item At the input add an edge between the two entries of each
      edge position, even if the position is unused.
\item At the input join the permanent entry of each vertex of $K$
      to its fixed representative. This edge remains precisely
      when the representative is present.
\item At the output join two consecutive entries through a fresh
      middle vertex. Make it present precisely when both entries
      are valid, have the same name, and the vertex survives.
\end{enumerate}

\stephead{Preserving acyclicity.}
First set aside the edges of the first kind and the fixed graph
edges. For each surviving name, the output joins link its disjoint
paths in a chain. For a vertex of $K$ the permanent entry also
attaches the chain to its representative. Thus the occurrences
of each surviving vertex form a tree. Contract that tree, keeping
the representative if there is one.

Put back the fixed edges and consider each edge of the first kind.
If both endpoints survive, it joins the two intended vertices.
If just one endpoint is deleted, its incidence has no output join,
so we have only added a pendant path. If both are deleted, the
two paths and their join form a separate tree. The same holds
for an unused position. A deleted vertex of $K$ also leaves a
separate path for its permanent entry.

Removing these separate trees and pendant paths leaves precisely
$J$ up to subdivision, subject to the fixed-edge restrictions.
Distinct edge occurrences remain distinct, even when two listed
edges are parallel or one is parallel to a fixed edge. The
contractions and removals preserve acyclicity in both directions.
We have used $O(|K|+kb)$ list positions, counting all unused
positions in the returned blocks.

\subsubsection{Making a vertex present or absent}\label{sec:joint-presence}

Use the groups of Section~\ref{sec:pairs} for bits and Boolean
gates. A binary clause forbids one pair of values. A clause on a
single bit is a unary restriction or a tautology.

\stephead{The presence bit of a vertex.}
Give each possible graph vertex its own \emph{presence bit} $p$.
Fix $p=1$ for an unconditional vertex. Otherwise require $p$ to
equal the bit specifying when the vertex is present. We can
enforce equality by forbidding the two unequal assignments. Even
vertices with identical conditions have separate presence bits.
Apply all unary restrictions and return a fixed \NO-instance if
any group becomes empty.

Apply Lemma~\ref{lem:pairs} to the resulting $r$ groups with
$D$ alternatives in total. Keep the budget $k'=2(D-r)$. For each
graph vertex use the first copy of its alternative $p=1$ as its
representative. If that alternative has been removed, omit the
representative and its incident edges. Add each prescribed graph
edge once between the corresponding representatives. Recall that
we have already dealt with parallel fixed edges in
Section~\ref{sec:joint-routing}.

\stephead{From passing choices to a solution.}
For each group keep the two copies of the chosen alternative and
the helper. This uses exactly $k'$ deletions. No edge for a
forbidden pair remains. The representatives that remain induce
the prescribed forest. Within its own group each such
representative has a path of length two attached to it, through
the helper to the other copy. Every other group gives a separate
path. Hence the entire graph that remains is a forest.

\stephead{From a solution to passing choices.}
A solution within budget leaves a forest even if we ignore the
prescribed graph edges. By Lemma~\ref{lem:pairs}, each group
retains exactly three vertices, including a unique complete pair.
These pairs give legal choices. In particular, whenever the chosen
value of $p$ is one, its representative survives. Thus the graph
on the vertices declared present is a subgraph of the surviving
forest. This holds even if the third survivor of a group is a copy
of another alternative. All the tests pass, so
Section~\ref{sec:joint-cycle} gives a solution of the reduced
instance.

\subsubsection{Counting the vertices and edges separately}
\label{sec:joint-size}

There are $O(b^5)$ vertices in $K$ and at most one possible center
or vertex $y$ per block. By the two request bounds we read
\[
   O(kb)=O(b^4)\text{ words of tree records}\qquad\text{and}\qquad
   O(kb^2)=O(b^5)\text{ bits of pair records}.
\]
For~\eqref{eq:joint-open}, look up the owners' survival bits.
For each live triple in \emph{any} copied tree, count one mark
and add its stored multiplicity. These give $|Q|$ and
$\sum_{ac\in Q}\mu_{ac}$. Count the live ones in the pair table
to obtain $|P_U|$. Finally, group the copied attachments of
ordinary trees by tree name. Count those with owner in $U$ even
if their private endpoints are deleted. These counts give the
terms $\binom{r_T}{2}$ on the left of the second equality.

The counts fit in a word, since there are $O(k^2b)$ occurrences
in all. A constant number of sorts and scans of $O(b^5)$ records
suffices. These operations and the routing of copied edges use
$\softO(b^5)$ vertices and edges.

By Lemma~\ref{lem:joint-table}, the two tables use $\softO(b^5)$
bits and gates. Every group has bounded size and each possible
vertex needs only a constant number of groups. Thus
$|V(G')|=\softO(b^5)$.
We count the edges in three parts.
\begin{enumerate}
\item The fixed graph edges number $O(k^2)$, by the number of
      original incidences and blocks.
\item The clauses in~\eqref{eq:joint-pair}, the restrictions for
      fixed parallel edges, and the additional binary clauses of
      Lemma~\ref{lem:joint-table} number $O(b^6)$ in total. Each
      forbidden pair adds at most two edges.
\item All other edges, including those for gates and switches,
      number $\softO(b^5)=o(b^6)$, since every fixed power of
      $\log b$ is $o(b)$.
\end{enumerate}
Consequently, $|E(G')|=O(b^6)$ and
$0\le k'=2(D-r)\le 2D+r=|V(G')|$. It remains to prove the table lemma and the
preprocessing lemma.

%% file: appendices/C/06-one-clause-per-digit.tex
\subsection{One clause for a digit}\label{sec:joint-digit}

We now prove Lemma~\ref{lem:joint-table}. The table is fixed, but
we do not know which blocks a solution will request. Our first goal
is to answer many requests in one pass.

A \emph{digit} is a string of $x$ bits. There are $u=2^x$ possible
digits. Write the blocks side by side, one block per column and one
digit per row. In each row provide some shared positions, which we
call \emph{boxes}. Assign each column one box in that row. Several
columns may use the same box.

A box $y$ holds a list of allowed digits, with one bit $\ell_{y,c}$
for each possible digit $c$. Here the name $y$ includes the row.
Let $z_i$ indicate whether we answer column $i$ in this pass.
If the fixed digit in the current row of column $i$ is $c$ and its
box is $y$, write the single binary clause
\begin{equation}\label{eq:joint-store}
                         \neg z_i\lor\ell_{y,c}.
\end{equation}
For example, the digit $101$ selects bit number five, numbering the
bits from zero. Thus the choice of one endpoint of a clause stores
the entire digit.

\stephead{Reading a digit from a box.}
If we answer column $i$, its true digit must belong to the list.
A singleton list therefore gives the true digit. An extra entry
can hide a digit, but it cannot give an incorrect singleton. Treat
every list of size other than one as a missing digit. Scan the $u$
bits once per box and make a short record containing the unique
digit or a question mark.

\stephead{Recovering a missing digit.}
Suppose we store two bits $p,q$ and their sum $p\oplus q$ modulo
two. If the first bit is missing, then $p=q\oplus(p\oplus q)$.
Consider two selected columns $101$ and $011$. They share a box
in the first and third rows and use different boxes in the second
row. Put just the contributed digits in each list.
\begin{center}
\begin{tabular}{@{}lcccc@{}}
\toprule
 & First column & Second column & Lists in the row & Readable digits\\
\midrule
$p$          & $1$ & $0$ & $\{0,1\}$        & $?,\,?$\\
$q$          & $0$ & $1$ & $\{0\},\ \{1\}$ & $0,\,1$\\
$p\oplus q$  & $1$ & $1$ & $\{1\}$          & $1,\,1$\\
\bottomrule
\end{tabular}
\end{center}
The first box hides both digits. The last box is also shared but
loses no information. The other two rows recover both first digits.

We want most of the requested columns to have few shared boxes.
We also want any two different proposed answers to differ in
enough rows that a readable row distinguishes them. We first give
a rule for assigning boxes. We then use the same rule to decide
which digits to combine by XOR, that is, by bitwise addition
modulo two.

%% file: appendices/C/07-choosing-boxes.tex
\subsection{Choosing the boxes by a greedy rule}\label{sec:joint-greedy}

We first choose binary labels for the boxes. A \emph{mask} is a
subset of the bit positions, written as its indicator string.

\subsubsection{Giving more weight to a repeated answer}
\label{sec:joint-labels}

Consider an array with $D$ rows and $\log_2 R$ columns. Each entry
is a label of $\log_2 H$ bits. For each nonempty set $A$ of columns,
let $n_{A,c}$ count the rows in which the XOR of the labels in $A$
is $c$. We want to keep all these counts small.

\Needspace{8\baselineskip}
\begin{lemma}[Choosing labels]\label{lem:joint-label}
Let $H,R$ be powers of two. Suppose $0<\epsilon\le 1/2$,
$1/\epsilon$ is an integer and
\begin{equation}\label{eq:joint-rows}
                    D\ge 8H\epsilon^{-2}\log_2(2HR).
\end{equation}
We can fill the array deterministically in time polynomial in $D,H,R$
so that $n_{A,c}\le(1+\epsilon)D/H$ for every nonempty $A$ and every $c$.
\end{lemma}
\begin{proof}
We use a multiplicative weights argument
(see the survey of Arora, Hazan, and Kale~\cite{ahk}).
Give each pair $(A,c)$ weight one. Fix a multiplier $\lambda>1$.
At the end of a row, for each $A$, multiply the weight of the
pair corresponding to its answer by $\lambda$. Thus an answer
that has occurred often is expensive to use again.

Fill a row from left to right. At column $p$ consider only the
sets $A$ whose last column is $p$. For example, at column three
we decide the answers for $\{3\},\{1,3\},\{2,3\}$ and $\{1,2,3\}$.
Try all $H$ labels and choose one minimizing the sum of the weights
of the answers for these sets, breaking ties in a fixed order.

For each such $A$ the XOR at the earlier columns is fixed. Thus
each of the $H$ possible answers occurs once among the trials.
The minimum is at most the average, which is $1/H$ of the weight
of all pairs for these sets. Each nonempty $A$ has just one last
column. Adding over the columns, we see that at most $1/H$ of the
total weight is multiplied by $\lambda$ at the end of the row.

Initially the total weight is $(R-1)H$. In a row it grows by a
factor of at most $1+(\lambda-1)/H$. The final weight of each
pair is at most the total. Hence for \emph{any} number of rows,
\begin{equation}\label{eq:joint-weight}
       \lambda^{n_{A,c}}\le HR\left(1+\frac{\lambda-1}{H}\right)^D.
\end{equation}
We will use this inequality again in Section~\ref{sec:joint-check}.
For the present lemma put $a=\epsilon/2$ and $\lambda=1+a$.
Using $y/(1+y)\le\ln(1+y)\le y$ for $y\ge0$, we obtain
\[
 n_{A,c}\le (1+a)\frac DH+\frac{1+a}{a}\ln(HR)
          \le (1+\epsilon)\frac DH .
\]
Indeed, $(1+a)/a\le4/\epsilon$ and~\eqref{eq:joint-rows} gives
$(4/\epsilon)\ln(HR)\le\epsilon D/(2H)$.

For exact arithmetic, put $t=1/a$ and start every weight at $t^D$.
After $i$ multiplications the weight is $(t+1)^i t^{D-i}$.
By~\eqref{eq:joint-rows}, $t=O(\sqrt D)$. Thus even the sum of
all weights has polynomial bit length. There are fewer than $HR$
pairs, so all trials take polynomial time. If $R=1$ there are no
nonempty sets of columns.
\end{proof}

\subsubsection{Assigning the boxes}\label{sec:joint-boxes}

Use the parameters of Lemma~\ref{lem:joint-label}. Divide $HR$
indices into $H$ classes of $R$ each. In each of $D$ rows assign
each index one of $R$ boxes. For a selection of indices, a placement
is \emph{shared} if another selected index uses the same box in
that row.

\stephead{Claim.}
We can arrange that each class uses every box once per row and
that, for every set of $j\le\epsilon R$ distinct indices, at most
$2\epsilon Dj$ of its $Dj$ placements are shared.

Use the array of Lemma~\ref{lem:joint-label}.

\stephead{Numbering a box.}
Write an index as $(g,v)$, with class $0\le g<H$ and position
$0\le v<R$. Start with the bits of $v$. If $c_p$ is the label
in column $p$ of this row, flip bit $p$ when $g$ and $c_p$ have
an odd number of common ones. The resulting string is the box
number. For labels $10,11$, for instance, class $01$ flips just
the second bit, sending $11$ to $10$. Within a class the flips
are identical, so every box is used exactly once.

When a test needs the box number of an index given in bits, the
\emph{row is fixed}. Its labels are constants of the construction.
Pad the index on the left with zeros to $\log_2(HR)$ bits. Its
first $\log_2 H$ bits give the class and the last $\log_2 R$ give
the position. The specified parities cost $O(\log^2(2HR))$ gates.
No lookup of a variable row is needed.

\stephead{A useful way to count equal strings.}
Given a list of binary strings of the same length, choose a mask
uniformly among all subsets of their bit positions. Let $Z$ be
the number of strings of even parity on the mask minus the number
of odd parity. We claim that
\begin{equation}\label{eq:joint-squares}
    \mathbb E Z^2 =
    \text{the number of ordered pairs of equal strings in the list}.
\end{equation}
Here each position is paired with itself. For example, for
$00,01,01,11$ the signed counts are $4,2,-2,0$ in some order.
The average of their squares is $6=1^2+2^2+1^2$.

To prove~\eqref{eq:joint-squares}, expand the square. Each ordered
pair contributes $+1$ when its two parities agree and $-1$ otherwise.
Equal strings always contribute $+1$. For unequal strings toggle
a position where they differ. This pairs the masks giving opposite
contributions, so the average contribution is zero.

\stephead{Counting shared placements.}
Fix $j$ distinct indices. Let $Q$ count ordered pairs of
\emph{different} selected indices in the same box, summed over
all rows. Choose a row and a mask $A$ on the box numbers,
independently and uniformly. Apply~\eqref{eq:joint-squares} to the
$j$ box numbers in that row. Averaging over the rows gives
\[
                          \mathbb E Z^2=j+Q/D.
\]
The term $j$ counts the self-pairs. We next bound the same average
using the original indices.

The empty mask occurs with probability $1/R$ and gives $Z^2=j^2$.
For $A\ne\emptyset$, let $c$ be the XOR of the labels at the
positions in $A$ in the chosen row. The parity of the box number
on $A$ equals the parity of the original index $(g,v)$ on the
combined mask $(c,A)$. Indeed, a bit of $g$ contributes to the
parity precisely when an odd number of those labels contain it.

For fixed $A\ne\emptyset$ and $c$, Lemma~\ref{lem:joint-label}
bounds the probability of this combined mask by
\[
               \frac1R\frac{n_{A,c}}D\le\frac{1+\epsilon}{HR}.
\]
Since all squares are nonnegative, the contribution from these
masks is at most $1+\epsilon$ times the uniform average over
\emph{all} $HR$ masks on the input indices. This average equals
$j$ by~\eqref{eq:joint-squares}, since the inputs are distinct.
Consequently,
\[
   j+\frac QD\le\frac{j^2}{R}+(1+\epsilon)j,
   \qquad Q\le D(j^2/R+\epsilon j)\le2\epsilon Dj,
\]
where we used $j\le\epsilon R$. A box with $a\ge2$ selected indices
accounts for $a$ shared placements and $a(a-1)\ge a$ ordered pairs.
This proves the claim. The averages were used only in the proof.
The assignment of boxes is deterministic.\hfill\qedsymbol

%% file: appendices/C/08-missing-digits.tex
\subsection{Checking an answer with missing digits}\label{sec:joint-check}

Suppose we are given a proposed answer and can read only some of
its test digits. To verify that the answer is correct, it suffices
to ensure that any two distinct answers differ in more test
positions than we are allowed to miss.

Here is the idea. Divide the answer into short parts. Within each
part, spread a change in even one digit over many check digits.
If many parts change, we are done. If few parts change, we use
the boxes of Section~\ref{sec:joint-boxes} to carry a change to
a list one quarter as long. We can now repeat the argument.
The idea of using check bits as the input to a shorter encoding
also occurs in the recursive construction of
Spielman~\cite{spielman}. Here we only need to distinguish two
proposed answers when some positions are missing.

Put $L=\log_2 b$. Let $h$ be the least power of two at least
$2^{18}L$, and put $\delta=1/h$. The choice of the constant
will follow from two inequalities in the proof.

\Needspace{10\baselineskip}
\begin{lemma}[Checking a block]\label{lem:joint-check}
Let $W=mh$, where $m$ is a power of two and $b\le m\le b^4$.
For a list $w$ of $W$ digits of $x$ bits each, we can compute
a list $C(w)$ of $D=4W$ test digits such that
\begin{equation}\label{eq:joint-distance}
  w\ne w' \quad\Longrightarrow\quad
  \bigl|\{p:C(w)_p\ne C(w')_p\}\bigr|>\delta D.
\end{equation}
We can construct the computation deterministically in polynomial
time. It uses $O(Whx)$ Boolean gates.
\end{lemma}

\stephead{Proof of Lemma~\ref{lem:joint-check}.}
We first give the construction within a part. We then describe
how to shorten the list and how many positions to reserve for
the checks at each level.

\subsubsection{A change within one part}\label{sec:joint-local}

For each part of $h$ digits we compute $2h$ check digits. Use
the greedy rule of Section~\ref{sec:joint-labels} with
\[
              H=2,\qquad R=2^h,\qquad D_0=2h,\qquad \lambda=4.
\]
This gives an array of bits with $2h$ rows and $h$ columns.
In each row take the XOR of the digits whose columns contain a
one, using zero for an empty XOR. Use the same array for every
part. Here we need only~\eqref{eq:joint-weight}, which holds
without the lower bound on the number of rows.

Consider two different parts. Fix a bit position at which they
differ and let $A$ be the nonempty set of columns differing at
that bit. The bit of the check digit changes exactly in the rows
with an odd number of ones in $A$. If $z$ rows have an even
number, then~\eqref{eq:joint-weight} with $c=0$ gives
\[
  4^z\le 2^{h+1}(5/2)^{2h}
     <2^{1+11h/3}\le 2^{15h/4}=4^{15h/8}.
\]
Here $(5/2)^3<16$ and $h\ge12$. Hence more than
$2h-15h/8=h/8$ check digits change.

\subsubsection{Carrying a change to a shorter list}\label{sec:joint-many}

At level $i$, starting with $i=0$, we have $m_i=m/4^i$ parts,
each of length $h$. Put $W_i=hm_i$. Keep the $2W_i$ check digits
of these parts. If $m_i<8$, stop. Otherwise apply
Section~\ref{sec:joint-boxes} to the $m_i$ parts with
\[
       H=8,\qquad R=m_i/8,\qquad D_0=2h,\qquad \epsilon=1/32.
\]
The required number of rows is available, since
\[
    8\cdot 8\cdot 32^2\log_2(2m_i)
        \le 2^{16}(1+4L)\le 2h.
\]
In row $p$ send check digit $p$ of each part to its assigned box.
Each box receives one digit from each of eight classes. Take the
XOR of these eight digits. Reading the boxes in order, row by row,
gives a list of
\[
                   2h\cdot\frac{m_i}{8}=\frac{W_i}{4}
\]
digits. Split it into consecutive parts of length $h$ for the
next level. For instance, starting with $32$ parts gives $8$
parts at the second level and $2$ at the last.

\stephead{Preserving a difference in the shorter list.}
Compare the lists obtained from two distinct inputs. Suppose the
current lists differ in $j$ parts, where
$1\le j\le m_i/256=\epsilon R$. More than $hj/8$ check digits
change. Among these $j$ parts at most
\[
                         2\epsilon D_0j=hj/8
\]
placements are shared. Hence some changed digit goes to a box
whose other seven digits come from unchanged parts. Its change
survives the XOR. Thus the two shorter lists still differ.

It follows that at some level more than $m_i/256$ parts differ.
Indeed, as long as this fails the difference persists, and at
the last level even one differing part exceeds the threshold.
At the level so obtained, more than
\[
                \frac{h}{8}\cdot\frac{m_i}{256}=\frac{W_i}{2048}
\]
check digits differ.

\subsubsection{The number of positions assigned to each level}
\label{sec:joint-repeat}

A late level may be very short. To give it enough positions, we
repeat its check digits. There are at most $T=2L+1$ levels since
$m\le b^4$. Include the check list of level $i$ exactly
\[
                   r_i=\left\lceil\frac{W}{2TW_i}\right\rceil
\]
times. Each level now occupies at least $W/T$ positions. Together
they occupy at most
\[
         \sum_i 2W_i r_i\le\sum_i 2W_i+W
                          \le 8W/3+W<4W
\]
positions. Pad with zeros to length $D=4W$. The level found above
contributes more than
\[
    \frac{r_i W_i}{2048}\ \ge\ \frac{W}{4096T}
                          \ \ge\ \frac{4W}{h}=\delta D
\]
differences, where $h\ge 2^{14}T$. This proves~\eqref{eq:joint-distance}.

\stephead{Construction time and number of gates.}
The local array has $2^h=b^{O(1)}$ possible column sets, and the
integer weights have $O(h)$ bits. The box assignments also take
deterministic polynomial time by Lemma~\ref{lem:joint-label}.
The algorithm constructing the kernel fixes all these choices.
At level $i$ the checks within parts use $O(W_i h x)$ gates, and
the sums in the boxes use $O(W_i x)$ gates. Repeated positions
reuse the digits already computed. Summing the geometric series
gives $O(Whx)$ gates, as claimed.\hfill\qedsymbol

\stephead{Verifying a proposed answer.}
Propose the $W$ digits of the answer itself and compute its test
digits. If at most $\lfloor D/h\rfloor$ digits are missing and
all readable digits agree, the answer is forced by
\eqref{eq:joint-distance}. We do not need to recover any of the
missing digits first.

\stephead{A faster construction of the local array (optional).}
We can reduce the time for this array alone to
$2^{O(\sqrt{\log b})}$. Take $h$ to be the least power of two at
least $2^{36}L$. Let $r$ be the smallest positive multiple of four
with $(3r/4)^2\ge h$. Thus $r=O(\sqrt L)$ and $r^2\le 2h$ for
large $b$. Pad the $h$ digits with zeros to a square of side
$3r/4$. Replace each row by $r$ check digits and then each resulting
column by $r$ check digits, using the same rule. For a line use
$H=2$, $R=2^{3r/4}$, $D_0=r$, and $\lambda=16$. Fix a bit at which
two lines differ. For the set of columns that differ at this bit,
the number $z$ of even rows satisfies
\[
       16^z\le 2^{1+3r/4}(17/2)^r
            <2^{1+31r/8}\le 2^{63r/16},
\]
since $(17/2)^8<2^{25}$ and $r\ge16$. Hence a change affects
more than $r/64$ outputs of a line. One changed row gives more
than $r/64$ changed columns, each with more than $r/64$ changes.
Even after padding to $2h$ outputs, more than $h/4096$ differ.

Use $\epsilon=2^{-14}$ for the eight classes in
Section~\ref{sec:joint-many}. We have $2h\ge 2^{34}(1+4L)$,
as required by~\eqref{eq:joint-rows}. If $j\le m_i/2^{17}$,
at most $hj/4096$ placements are shared. The same argument gives
a level with more than $W_i/2^{29}$ changes and, after repetition,
more than $W/(2^{30}T)\ge4W/h$ differences. The gate bound is
unchanged. The local array has only $3r/4$ columns and can now
be constructed in time $2^{O(r)}$.

%% file: appendices/C/09-reading-requested-blocks.tex
\subsection{Reading exactly the requested blocks}\label{sec:joint-passes}

We finish the proof of Lemma~\ref{lem:joint-table}. We read
several consecutive blocks together and call them a \emph{group}.
Since different passes may read the same block, we need to ensure
that we return each requested block exactly once.

\stephead{Assigning a block to a pass.}
Number the blocks from zero. Let $q_i$ be the request bit of block
$i$. Check the request bound of Lemma~\ref{lem:joint-table}.
For each block $i$ and pass $p$, choose a bit $a_{i,p}$ and require
\begin{equation}\label{eq:joint-flags}
                           \sum_p a_{i,p}=q_i.
\end{equation}
Thus a requested block has exactly one pass responsible for
returning it, and an unrequested block has none. We can check
this by the same scan as in Lemma~\ref{lem:reading}, requiring
the final flag to equal $q_i$.

For example, suppose one pass reads blocks $0,1$ together and a
later pass reads $0,1,2,3$ together. If we want blocks $1,3$, we
can assign block $1$ to the first pass and block $3$ to the second.
Both passes read block $1$, but only the first returns it.

\subsubsection{What one pass does}\label{sec:joint-onepass}

Suppose a pass $p$ has $N$ groups of $g$ consecutive blocks each.
The concatenation of one group has $W$ digits of $x$ bits each.
Let $u=2^x$ and let $s$ be the number of groups we can select in
this pass. The selection bit for group $v$, $0\le v<N$, is
\[
                         z_v=\bigvee_{j=0}^{g-1}a_{vg+j,p}.
\]
Thus we select exactly the groups containing a block assigned
to this pass.

\stephead{Storing the groups.}
For each group compute the $D=4W$ test digits of its fixed
contents by Lemma~\ref{lem:joint-check}. Recall that
$\delta=1/h$. Put
\[
             \epsilon=\frac{\delta}{4u},\qquad R=s/\epsilon .
\]
We choose $H$ with $HR\ge N$ in Section~\ref{sec:joint-schedule}.
Give the groups the first $N$ indices of
Section~\ref{sec:joint-boxes}. In each row write the one
clause~\eqref{eq:joint-store} for each group, using its selection
bit and its fixed test digit. Each pass has its own box lists.

\stephead{Checking the selected groups.}
Compact the selected indices into $\sigma=\min\{N,s\}$ positions,
rejecting if more groups were selected. With each index $v$ carry
its $g$ assignment bits through the \emph{same} switches. We
reserve space for the contents of a group only at the $\sigma$
compacted positions.

At each valid position propose just the $W$ digits of the group
and compute the $D$ test digits by Lemma~\ref{lem:joint-check}.
For each fixed row compute the box number from the group index
and look up the record by row and box number. Allow at most
$\lfloor\delta D\rfloor$ question marks and require agreement
elsewhere. Invalid positions issue no queries and return no blocks.

\stephead{From passing choices to correct answers.}
For every selected group, clause~\eqref{eq:joint-store} forces its
true test digit into the box in every row. An extra list entry
can hide this digit, but every singleton answer is correct. Thus
the proposed and fixed contents differ in at most
$\lfloor\delta D\rfloor$ test positions. By~\eqref{eq:joint-distance}
the proposed contents are correct.

Split the $W$ digits, viewed as a bit string, into the $g$ original
blocks. Return block $vg+j$ exactly when its assignment
bit is one. Use its recorded length to discard padding. Even an
empty requested block returns its index and length. By
\eqref{eq:joint-flags} every requested block is returned exactly
once. Reading an unrequested tree block inside a group never opens
that block. After all passes, compact the returned blocks into one
row per allowed request, marking unused rows invalid.

\stephead{Bounding the number of groups left pending.}
Conversely, we show how to choose the assignment bits so that
all the checks pass. Call a group \emph{pending} if it contains
a requested block that has not yet been assigned to a pass.
Suppose $j\le s=\epsilon R$ groups are pending. Count shared
placements among \emph{all} these groups before selecting any
of them. Take every pending group with at most
$\lfloor\delta D\rfloor$ shared placements. In each such group
assign all its remaining requests to this pass. Each group taken
has at least one such request, so these are exactly the groups
selected by the OR above.

Use their true contents. In each box list just the distinct
digits contributed by the selected groups. Every placement private
among the pending groups is readable when its group is selected.
All selected groups therefore pass. Each group left pending had
more than $\delta D$ shared placements. By
Section~\ref{sec:joint-boxes}, at most
\[
                        \frac{2\epsilon Dj}{\delta D}=\frac{j}{2u}
\]
groups remain pending. We use this selection rule only to show
that suitable assignment bits exist.

\subsubsection{One schedule for both tables}\label{sec:joint-schedule}

Recall that $b$ is a power of 32 and $L=\log_2 b$. Choose the
initial digit width $x_0$ as follows.
\begin{center}
\begin{tabular}{@{}lcc@{}}
\toprule
Table & $x_0$ & Initial capacity $b^4/2^{5x_0}$\\
\midrule
Pairs & $1$   & $b^4/32\ge 5kb$\\
Trees & $L/5$ & $b^3\ge 5k$\\
\bottomrule
\end{tabular}
\end{center}
Both inequalities use $b^3\ge256k$. A word of the tree table takes
a constant number of initial digits. Thus either table has $O(b^5)$
blocks of $O(b)$ initial digits each.

\stephead{Padding the table once.}
Include in each block a field of $O(\log b)$ bits giving its
original length in bits. Fix a power of two $A$, independent of
$b$, large enough that either table can be padded to $A b^5$
blocks of exactly $A b$ initial digits each. Give the dummy blocks
request bit zero. This keeps each original block intact in every
pass.

\stephead{Choosing the sizes.}
The two costs to keep in mind are the $ND$ storage clauses and
the $RDu$ bits for the box lists. Grouping more blocks together
decreases $N$ in the same proportion as it increases $D$. Hence
we can afford longer groups when this helps us assign the boxes.
Since $R=4hsu$, we aim for $sDu^2$ of order $b^5$ up to powers
of $\log b$. We also need $HR\ge N$. The following choice meets
both requirements and leaves enough rows for the greedy rule.

Start with $x=x_0$. While $u=2^x$ satisfies $u^5\le b^4$, use
\begin{equation}\label{eq:joint-schedule}
 \begin{aligned}
   s&=b^4/u^5,           & g&=hu^3(x/x_0), & W&=A b h u^3,\\
   \epsilon&=1/(4hu),    & R&=4hsu,        & H&=A b u/h^2 .
 \end{aligned}
\end{equation}
Group $g$ consecutive blocks together starting at index zero.
There are $N=A b^5/g$ groups. Each group has exactly $W$ digits
of $x$ bits since $g A b x_0=Wx$. Perform five passes with this
grouping. This is one stage. Then double $x$ and repeat.

\stephead{From requests to passing choices.}
Initially the number of pending groups is at most the number of
requests, which is within the first capacity. Suppose a stage
starts with at most $s$ pending groups. Apply the selection rule
of Section~\ref{sec:joint-onepass} to the current pending groups
in each of its five passes. The number of groups left pending
is at most
\[
             \frac{s}{(2u)^5}=\frac{b^4}{32u^{10}}
                             \le\frac{b^4}{u^{10}} .
\]
Doubling $x$ squares $u$ and multiplies $g$ by $2u^3$. Each new
group is a union of old groups, so regrouping cannot increase the
number pending. The right-hand side is the next capacity if a
further stage is needed. Otherwise $u^{10}>b^4$, so it is less
than one. Thus every request is assigned. Each pass selects at
most its capacity and all selected groups pass the checks. Setting
all other assignment bits to zero gives~\eqref{eq:joint-flags}.

\stephead{Checking the hypotheses.}
We have $u\le b^{4/5}$, $x=O(L)$, and $x/x_0$ a power of two.
Thus $g=O(b^{12/5}L^2)$ is a power of two dividing $A b^5$ for
all sufficiently large $b$. In Lemma~\ref{lem:joint-check} we have
$m=W/h=A b u^3$, a power of two between $b$ and $A b^{17/5}\le b^4$.
Also $h^2$ divides $b$ for sufficiently large $b$, since both are
powers of two and $h^2=O(L^2)$. Hence $s,H,R$ are powers of two,
and $1/\epsilon$ is an integer. Direct substitution gives
\[
        HR=\frac{4A b^5}{h u^3}\ge N,\qquad
        \frac DH=4h^3u^2 .
\]
Since $\epsilon^{-2}=16h^2u^2$, the row requirement
\eqref{eq:joint-rows} reduces to $h\ge32\log_2(2HR)$.
This holds for all sufficiently large $b$, since
$\log_2(2HR)\le 3+\log_2 A+5L$ and $A$ is fixed.

\subsubsection{The two size bounds}\label{sec:joint-table-size}

\stephead{Storage clauses.}
We use one clause~\eqref{eq:joint-store} per group per row.
Including all padding, the number in a pass is exactly
\[
           ND=\frac{A b^5}{hu^3(x/x_0)}\,4A b h u^3
              =4A^2 b^6\frac{x_0}{x}.
\]
This count halves at every new stage. With five passes per stage
we use fewer than $20A^2 b^6\sum_{i\ge0}2^{-i}=40A^2 b^6$ clauses
per table. This is why the edge bound has no logarithmic factor.

\stephead{All other costs.}
Three counts suffice. Substituting~\eqref{eq:joint-schedule} gives
\[
    Ng=A b^5,\qquad RDu=16A b^5h^2,\qquad sD=4A b^5h/u^2.
\]
We explain what they count, including unused positions.
\begin{enumerate}
\item The $Ng$ assignment bits give the checks in
      \eqref{eq:joint-flags} and the group ORs. To compact the
      selected indices we switch $N$ records of $g+O(L)$ bits
      each. This costs $O(N(g+L)\log(2N))$ gates.
\item The $RD$ boxes have $u$ list bits each. Scanning them for
      singleton answers takes $O(RDux)$ gates and produces
      $RD$ records of $O(L)$ bits each.
\item We reserve at most $sD$ test positions after compaction.
      The algorithm constructing the kernel computes all $ND$
      fixed addresses, but the output tests compute at most $sD$
      addresses, each with its row fixed. The proposed groups
      occupy at most $sWx$ bits and computing their test digits
      takes $O(sWhx)$ gates.
\end{enumerate}
Each of these costs is $\softO(b^5)$ since $h,x=O(L)$ and
$D=4W$. Sorting the box records and queries, checking the
answers, and compacting the returned blocks add only powers
of $L$. In particular, each block has at least $A b$ bits before
removing padding, so its index and validity bit fit within the
same bound. There are five passes per stage and $O(\log L)$
stages. The total outside the storage clauses is therefore
$\softO(b^5)=o(b^6)$ bits and gates.

All label assignments and computations of fixed digits take
deterministic polynomial time. This proves
Lemma~\ref{lem:joint-table}.\hfill\qedsymbol

%% file: appendices/C/10-small-feedback-vertex-set.tex
\Needspace{21\baselineskip}
\subsection{Obtaining a small feedback vertex set}\label{sec:joint-prep}

It remains to justify the preprocessing in Section~\ref{sec:joint-cut}.
Becker and Geiger~\cite{beckergeiger} and Bafna, Berman, and
Fujito~\cite{bafna} gave polynomial-time $2$-approximation algorithms
for \FVS. Here a factor of four suffices. For a vertex of current
degree $d$, Becker and Geiger use a weight update proportional to $d$.
We award $d-1$ points, using the coefficient in the algorithm of
Bafna, Berman, and Fujito~\cite[Figure~3.1]{bafna}. See also
Chudak et al.~\cite[Sections~3 and~5]{chudak} for a comparison of
the two algorithms. We give a self-contained proof for the loopless
multigraphs that arise in our construction.

\begin{lemma}\label{lem:joint-prep}
In deterministic polynomial time we can either decide the input
instance of \FVS\ or return an equivalent instance on a loopless
multigraph $G$, a budget $0\le t\le k$, and a feedback vertex set
$B$ of $G$ satisfying
\[
                  |B|\le4t,\qquad |V(G)|+|E(G)|=O(k^2).
\]
Every solution within the remaining budget lifts in polynomial
time to a solution within the original budget.
\end{lemma}

\begin{proof}
Iwata's reduction in Section~\ref{sec:prepare} either decides the
instance or gives $G$, $t$ and the lifting procedure with the stated
guarantees. We show how to find a feedback vertex set of size at
most four times the optimum.

\stephead{The algorithm.}
Put $M=|E(G)|$. If $M=0$, return $B=\emptyset$. Otherwise
give every vertex zero points and start with an empty removal
list. Record every removal, including those in the first step.
\begin{enumerate}
\item Repeatedly remove vertices of degree zero or one. If the
      remaining graph $F$ is empty, go to Step~3.
\item Give each vertex $v$ of $F$ exactly $d_F(v)-1$ points,
      where $d_F(v)$ is its degree in $F$. Remove all vertices
      whose totals have reached at least $3M$, in a fixed order.
      Return to Step~1, keeping the points of the remaining
      vertices.
\item Process the list in reverse order, starting with the empty
      graph. Restore a vertex with all its edges to the vertices
      already restored if this preserves acyclicity. Otherwise
      leave it out. Let $Y$ be the set of vertices left out.
\end{enumerate}

The restored graph is a forest, so $Y$ is a feedback vertex set.
Every vertex removed in Step~1 can be restored, since it has at
most one edge to the vertices already restored. Thus each vertex
of $Y$ earned at least $3M$ points. No vertex earned more than
$4M$ points, since it had fewer than $3M$ before its last award
and a round adds at most $M$ points.

\stephead{Comparing the points in one round.}
Fix the graph $F$ at the start of Step~2. For $A\subseteq V(F)$,
write $w_F(A)=\sum_{v\in A}(d_F(v)-1)$ for the number of points
awarded to $A$ in this round. Put
\[
       Y_F=Y\cap V(F),\qquad
       \rho(F)=|E(F)|-|V(F)|+c(F),
\]
where $c(F)$ is the number of components of $F$.

We first show that $Y_F$ is an inclusion-minimal feedback vertex
set of $F$. Clearly $F-Y_F$ is a forest. For each $y\in Y_F$,
the attempt to restore $y$ created a cycle through $y$. Its other
vertices were removed later than $y$ and were already restored.
They belong to $F$ and remain restored. Hence this cycle meets
$Y_F$ only at $y$. This argument also covers several vertices
removed in the same round, since we reverse their recorded order.

Next, for any feedback vertex set $Z_F$ of $F$, we show that
\[
                     |Y_F|\le\rho(F)\le w_F(Z_F).
\]
For the first inequality delete $Y_F$ in any order. Each vertex
is still on its witness cycle when we delete it. Removing one
incident edge of the cycle decreases $\rho$ by one, and further
deletions cannot increase $\rho$. For the second inequality delete
$Z_F$ in any order. Removing a vertex of current degree $d>0$
decreases $\rho$ by at most $d-1$, since its component leaves at
least one component. Removing an isolated vertex does not change
$\rho$. In either case the decrease is at most $d_F(v)-1$, since
$F$ had minimum degree at least two. The final forest has $\rho=0$,
which proves the second inequality.

Every vertex outside $Y_F$ has degree at least two in $F$. By
summing degrees we obtain
\begin{align*}
 w_F(Y_F)
 &\le 2|E(F)|-2\bigl(|V(F)|-|Y_F|\bigr)-|Y_F|\\
 &=2\bigl(|E(F)|-|V(F)|\bigr)+|Y_F|\\
 &\le 3\rho(F)\le 3w_F(Z_F).
\end{align*}

\Needspace{22\baselineskip}
\stephead{Summing the rounds.}
Fix any feedback vertex set $Z$ of $G$. Its restriction
$Z_F=Z\cap V(F)$ is a feedback vertex set in every round. Summing
over all rounds, including repeated rounds on the same graph,
gives
\[
       3M|Y|\le\sum_F w_F(Y_F)\le3\sum_F w_F(Z_F)\le12M|Z|.
\]
Thus $|Y|\le4|Z|$. If $|Y|>4t$, then $\tau(G)>t$ and we return
\NO. Otherwise set $B=Y$.

\stephead{Running time.}
Every round awards at least one point to each remaining vertex.
We can also perform consecutive rounds on the same graph together.
If the current totals are $p(v)$, the first removal occurs after
\[
        \min_{v\in V(F)}
          \left\lceil\frac{3M-p(v)}{d_F(v)-1}\right\rceil
\]
rounds. Each such batch removes at least one vertex. Both the number of batches and the number of restoration
tests are at most $|V(G)|$, and each takes polynomial time.
\end{proof}

\Needspace{10\baselineskip}
\stephead{Completing the proof of Theorem~\ref{thm:simultaneous}.}
Apply Lemma~\ref{lem:joint-prep} and construct the tests of
Sections~\ref{sec:joint-cut}--\ref{sec:joint-graph}, using
Lemma~\ref{lem:joint-table} for the two tables. The equivalences in
Sections~\ref{sec:joint-cycle} and~\ref{sec:joint-presence} give an
equivalent simple graph. By Section~\ref{sec:joint-size} and
$b=\Theta(k^{1/3})$, we have
\[
 |V(G')|=\softO(b^5)=\softO(k^{5/3}),\qquad
 |E(G')|=O(b^6)=O(k^2).
\]
All steps take deterministic polynomial time. From a solution
within budget $k'$ we read the unique complete pair in each
group, recover the deletions, and lift them to a solution of
the input instance within budget $k$.\hfill\qedsymbol